\documentclass[conference]{IEEEtran}

\usepackage{cite}
\usepackage{amsmath,amssymb,amsfonts}
\usepackage{algorithmic}
\usepackage{algorithm}
\usepackage{tabularx}
\usepackage{multirow}
\usepackage{makecell}
\usepackage{threeparttable}
\usepackage{booktabs}
\usepackage{xurl}
\usepackage[caption=false,font=footnotesize]{subfig}
\usepackage{graphicx}
\usepackage{textcomp}
\usepackage{xcolor}
\def\BibTeX{{\rm B\kern-.05em{\sc i\kern-.025em b}\kern-.08em
    T\kern-.1667em\lower.7ex\hbox{E}\kern-.125emX}}
\begin{document}

\title{STLQ++: Efficient Index Construction and Search with Topological Linkage Vector Quantization}

\author{
\IEEEauthorblockN{Kuizhi Liu}
\IEEEauthorblockA{\textit{School of Cyber Engineering} \\
\textit{Xidian University}\\
Xi'an, China \\
ighxiy@163.com}
\and
\IEEEauthorblockN{Xindi Ma}
\IEEEauthorblockA{\textit{School of Cyber Engineering} \\
\textit{Xidian University}\\
Xi'an, China \\
xdma1989@gmail.com}
\and
\IEEEauthorblockN{Xiangyu Wang}
\IEEEauthorblockA{\textit{School of Cyber Engineering} \\
\textit{Xidian University}\\
Xi'an, China \\
xywang\_xidian@163.com}
\and
\IEEEauthorblockN{Keyong Hong}
\IEEEauthorblockA{\textit{School of Cyber Engineering} \\
\textit{Xidian University}\\
Xi'an, China \\
reichenbach@stu.xidian.edu.cn}
\and
\IEEEauthorblockN{Junying Zhang}
\IEEEauthorblockA{\textit{School of Cyber Engineering} \\
\textit{Xidian University}\\
Xi'an, China \\
jyzhang1990@gmail.com}
\and
\IEEEauthorblockN{Qi Jiang}
\IEEEauthorblockA{\textit{School of Cyber Engineering} \\
\textit{Xidian University}\\
Xi'an, China \\
jiangqixdu@gmail.com}
\and
\IEEEauthorblockN{Chen Gong}
\IEEEauthorblockA{\textit{School of Cyber Engineering} \\
\textit{Xidian University}\\
Xi'an, China \\
cgong\_11@stu.xidian.edu.cn}
\and
\IEEEauthorblockN{Jianfeng Ma}
\IEEEauthorblockA{\textit{School of Cyber Engineering} \\
\textit{Xidian University}\\
Xi'an, China \\
jfma@mail.xidian.edu.cn}
}

\maketitle

\begin{abstract}
Multi-codebook quantization (MCQ) is widely used for approximate nearest neighbor search, enabling compact storage and fast asymmetric distance computation (ADC). However, conventional methods encode database vectors independently, ignoring spatial redundancy among nearby vectors and limiting accuracy under constrained bit budgets. 
Our previous method, Spatio-Topological Linkage Quantization (STLQ), exploits such cross-vector redundancy through a compact directed forest, but incurs heavy construction costs and introduces sequential traversal dependencies during retrieval. To address these limitations, we propose STLQ++, an efficient shallow MCQ method that improves accuracy while accelerating both index construction and retrieval.
For index construction, STLQ++ introduces a ranked single-deviation encoder that improves code initialization while reducing costly refinements. An alternating full-replay training pipeline further amortizes the repeated construction overhead of the directed forest. 
For retrieval, we design a SIMD-accelerated scanning scheme over an optimized memory layout, resolving traversal dependencies by decoupling parallel codeword scoring from sequential parent-score accumulation. Moreover, a lightweight ADC calibration reuses existing norm labels to compensate for norm distortion with no extra per-vector storage. Experiments on million- and billion-scale datasets demonstrate that STLQ++ generally achieves lower reconstruction error and favorable recall-throughput trade-offs than existing methods, while substantially reducing construction cost relative to STLQ.
\end{abstract}


\section{Introduction}
The $k$-nearest neighbor (kNN) search is a fundamental operation in large-scale vector retrieval applications, such as  retrieval-augmented generation \cite{xu2023nearest} \cite{liu2025webanns}, vector databases \cite{zhao2026approximate}, and recommendation systems \cite{zheng2024adapting}. However, exact search on large-scale and high dimensional data incurs substantial computational and memory overhead due to the curse of dimensionality \cite{yang2025effective}. To address these problems, approximate nearest neighbor search (ANNS) methods trade accuracy for query efficiency through various paradigms, including tree \cite{ram2019revisiting}, hashing \cite{wei2024det}, graph \cite{wang2025accelerating}, and vector quantization (VQ) \cite{jegou2010product}. Notably, VQ is widely adopted because it balances the query throughput, accuracy, and computation and memory overhead.

Within IVF-based ANNS, VQ supports both compressed-domain search and candidate selection for reranking. Existing approaches broadly fall into two paradigms: multi-codebook quantization (MCQ) and dimension-wise quantization. Established by Product Quantization (PQ) \cite{jegou2010product}, MCQ uses discrete codes to select codewords from shared codebooks, enabling accurate asymmetric distance computation (ADC) \cite{jegou2010product} under tight bit budgets but incurring higher construction costs. In contrast, dimension-wise quantization leverages the Johnson-Lindenstrauss transform (JLT) \cite{johnson1984extensions} or data projections for fast training and scanning, but often requires higher bit rates or extensive reranking to achieve comparable accuracy.

\textbf{Observations.}
MCQ has consistently advanced retrieval accuracy through improved encoding strategy. PQ quantizes disjoint subspaces independently, while additive quantization (AQ) \cite{babenko2014additive} adds full-dimensional codewords to improve code assignment, at the cost of solving an NP-hard Markov Random Field (MRF) energy minimization problem. Local search quantization (LSQ) \cite{martinez2016revisiting} makes additive encoding practical through iterated local search (ILS) \cite{lourencco2003iterated} and iterated conditional mode (ICM) \cite{besag1986statistical}, with the aid of a single GPU. Neural methods such as QINCo \cite{huijben2024residual} and QINCo2 \cite{ICLR2025_d470d6e0} further exploit dependencies among previously selected codewords within a vector, achieving higher accuracy. However, heavy training costs and expensive neural decoding compromise their query throughput. 
Therefore, can we further improve the expressive capacity of shallow MCQ methods by exploiting index structure, without sacrificing scalability or throughput?

\textbf{Motivations.}
Previous methods primarily exploit codeword interactions within individual vectors, neglecting cross-vector correlations. Moreover, vectors farther from the inverted file (IVF) centroid generally exhibit larger quantization errors measured by mean squared error (MSE). 
To address these issues, our previous work, Spatio-Topological Linkage Quantization (STLQ) \cite{liu2026stlq}, organizes vectors into a directed forest via basic and linked encoding phases. This topological structure allows vectors to reuse reconstructed parent vectors rather than only IVF centroids, and encode their relative residuals using codes and scaling coefficients. 
Consequently, it substantially expands the expressive capacity of shallow MCQ while preserving linear-time ADC search via lookup tables (LUTs).

While STLQ demonstrates the advantages of topological linkage structure, its practical utility faces several critical challenges. First, its index construction is highly compute-intensive, taking 3.9--10.1x the building time of LSQ++ \cite{martinez2018lsq++}. Second, its static bit allocation between codewords and coefficients proves suboptimal across broader datasets. Third, at the retrieval stage, the sequential dependency within the directed forest obscures substantial parallel opportunities that modern hardware could exploit. Last, we observe that the Euclidean ($\ell_2$) norms of quantized vectors are systematically smaller than those of the original vectors, suggesting that distance calibration is feasible. These insights motivate our joint optimization of encoding quality, training and retrieval efficiency, rate allocation, and distance calibration.

\textbf{Solutions.}
To improve accuracy and efficiency in IVF search with or without reranking, we propose STLQ++, which retains STLQ's directed forest while resolving its bottlenecks across encoding, training, retrieval, and distance estimation.

\textbf{S1. Encoding.}
The global greedy encoder in STLQ provides a lightweight initial code assignment for linked encoding, but relies on extensive costly ILS and ICM refinements to achieve high accuracy. To address this encoding bottleneck, we develop a $k$-ranked single-deviation (RSD($k$)) encoder that generalizes the global greedy search, i.e., RSD(1). By exploring bounded deviations at each quantization layer, RSD($k$) directly achieves high-quality code assignments with less refinement overhead. 
We further optimize the rate allocation between code count and coefficient precision, as more codebooks improve representation capacity but reduce the bits available for coefficients.

\textbf{S2. Efficiency.}
For offline construction, STLQ++ applies RSD($k$) as a unified encoder across both basic and linked phases to replace STLQ's beam and RSD(1) encoders. Furthermore, an alternating training pipeline amortizes the cost of topology construction, where full-rounds reconstruct the topology while lightweight replay-rounds reuse it. We also replace Hierarchical Navigable Small World (HNSW) \cite{malkov2018efficient} with structural exact kNN for parent-candidate preparation, eliminating HNSW's large constant overheads that are difficult to amortize across clusters.
For online retrieval, we accelerate linked-ADC through single-instruction-multiple-data (SIMD) instructions and cache-friendly memory layouts, computing codeword contributions in parallel while accumulating parent scores in topological order to achieve high query throughput despite forest dependencies.

\textbf{S3. Calibration.}
To improve ADC distance estimation, we introduce a lightweight calibration that addresses $\ell_2$ norm distortions. By reusing existing one-byte norm labels in the additive quantizer, we learn shared scale and bias parameters to refine ADC scores without additional per-vector storage. Although this correction cannot recover directional errors, it is beneficial when reconstruction directions remain reliable but vector magnitudes are distorted. Thus, its effectiveness depends on the geometric characteristics of the dataset.

\begin{figure}[htbp]
\centerline{\includegraphics[width=1\linewidth]{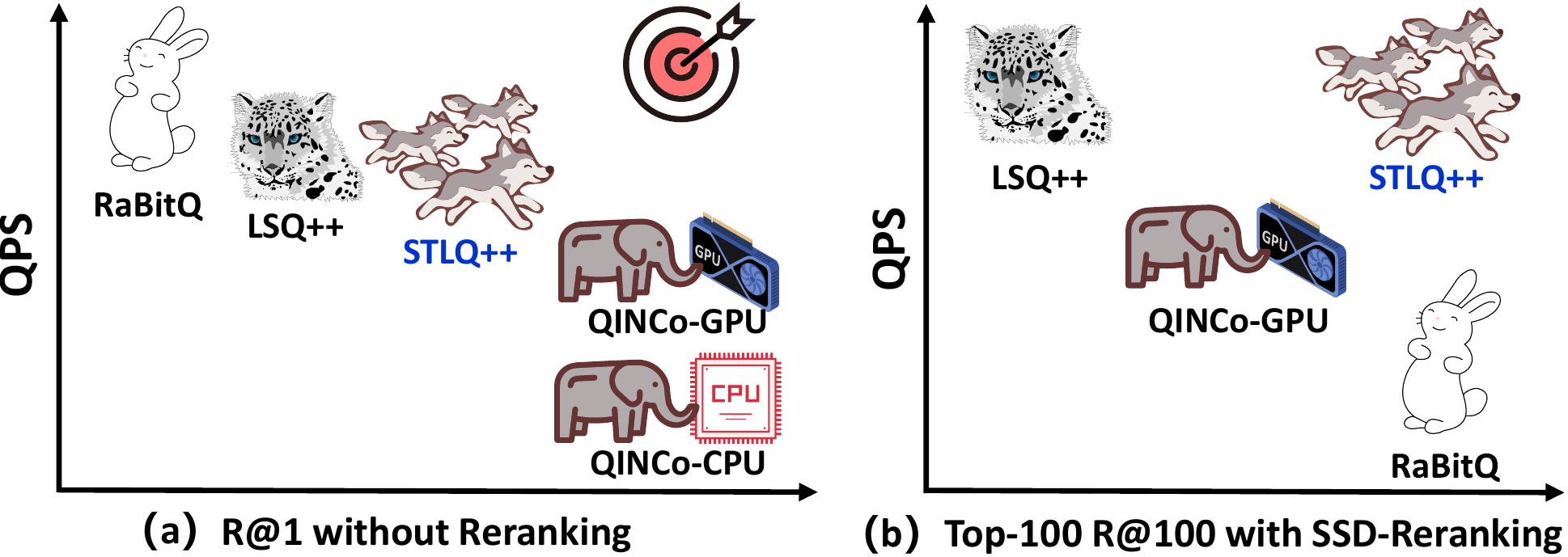}}
\caption{Quantizer landscape on BigANN by Sections~\ref{lab_recall_qps} and \ref{lab_more_baselines}. Upper-right corner is better. (a) IVF search without reranking. (b) IVF search with reranking. Metaphors: rabbit (RaBitQ, fast train/scan, theoretical error bound); snow leopard (LSQ++, efficient shallow MCQ); wolf pack (STLQ++, cross-vector linkage); elephant (QINCo, high accuracy with costly neural train/scan).}
\label{fig_where_is_stlqpp}
\end{figure}

Fig.~\ref{fig_where_is_stlqpp} previews BigANN recall-throughput to show where STLQ++ stands.
In summary, our contributions are as follows:

$\bullet$ Efficient and accurate encoding: 
We develop a unified RSD encoder that improves code initialization via bounded single-deviation, reducing costly refinements in both basic and linked encoding and making STLQ++ more practical.

$\bullet$ Efficient index construction and search: 
We reduce repeated topology discovery via alternating full-replay training and enable SIMD-accelerated linked-ADC by separating parallel codeword scoring from sequential parent accumulation.

$\bullet$ Lightweight distance calibration: 
We introduce a query-independent ADC calibration that jointly represents reconstruction scale and distance bias through existing norm labels in additive quantizer. This mechanism can improve ADC-based ranking when reconstruction directions remain reliable.

Code is available at \url{https://github.com/ighxiy/STLQpp}.

\section{Related Work}
\label{lab_related_work}
\subsection{Shallow MCQ}
\subsubsection{Cartesian Product Structure}
PQ \cite{jegou2010product} established the MCQ paradigm and LUT-based ADC retrieval for large-scale ANNS. It adopts Cartesian product codebooks based on an independent-subspace assumption. This structure decomposes the vector space, enabling high query throughput at the cost of accuracy. Optimized Product Quantization (OPQ) \cite{ge2013optimized} alleviates this problem by learning an orthogonal rotation matrix through the orthogonal Procrustes problem (OPP), which balances variance across subspaces. Locally Optimized Product Quantization (LOPQ) \cite{kalantidis2014locally} further introduces cluster-specific rotation matrices and codebooks. PQ-based methods are attractive for large-scale retrieval because of their speed of training and retrieval. Further optimization and hardware acceleration of PQ have also been studied \cite{johnson2019billion,liu2024juno}.

\subsubsection{Additive Structure}
Residual Vector Quantization (RVQ) \cite{chen2010approximate} sequentially quantizes the remaining residuals at each layer with full-dimensional additive codewords. Later, Additive Quantization (AQ) \cite{babenko2014additive} uses parallel codebooks with globally optimized discrete code assignments to improve accuracy. However, solving this fully connected MRF problem is NP-hard, making the global beam search expensive. This problem is alleviated in Optimized Tree Quantization (OTQ) \cite{babenko2015tree}. Composite Quantization (CQ) \cite{zhang2014composite} constrains the sum of cross-codebook inner-products to be constant, speeding up the retrieval. Competitive Quantization (CompQ) \cite{ozan2016competitive} jointly optimizes sequential additive codebooks by stochastic gradient descent (SGD). However, the large number of sequential SGD epochs make training slow and not scalable. LSQ \cite{martinez2016revisiting} and LSQ++ \cite{martinez2018lsq++} improve AQ with ILS \cite{lourencco2003iterated} and ICM \cite{besag1986statistical}, which provide practical methods for optimizing code assignments.

\subsubsection{Linked Additive Structure}
STLQ \cite{liu2026stlq} extends conventional additive MCQ by exploiting cross-vector dependencies. Within each IVF cluster, STLQ uses basic and linked encoding phases to organize vectors into a directed forest, which further enhances the expressive capacity of shallow MCQ. However, such linked structure incurs a high construction cost. In this work, STLQ++ refines the entire pipeline of STLQ, improving the accuracy while reducing construction costs. 

\subsection{Deep MCQ} Deep MCQ methods increase expressive capacity by using learned nonlinear encoders, decoders, or adaptive codewords. Unsupervised Neural Quantization (UNQ) \cite{morozov2019unsupervised} learns a neural compact representation, while DR-UNQ \cite{noh2023disentangled} further improves the accuracy by introducing IVF priors to both the encoder and decoder. Quantization with Implicit Neural Codebooks (QINCo) \cite{huijben2024residual} uses neural networks to generate implicit codebooks, where the codeword at each stage is conditioned on previously selected codes, producing adaptive codewords and improving the accuracy a lot. However, it incurs substantial training and retrieval costs. QINCo2 \cite{ICLR2025_d470d6e0} further improves this design through stronger implicit codebooks, with a trade-off between encoding and decoding speed. Residual Quantization via Mixture of Experts (RQ-MoE) \cite{zhong2026rqmoeresidualquantizationmixture} combines a hierarchical MoE with dual-stream residual quantization to generate input-dependent codebooks while enabling parallel decoding, alleviating the sequential dependencies of neural quantization.

\subsection{Dimension-wise Quantization}
Different from MCQ, dimension-wise quantization represents vectors by a few bits at each coordinate, typically following JLT \cite{johnson1984extensions, jacques2015quantized} or data-aware projection such as PCA. RaBitQ \cite{gao2024rabitq, gao2025practical} and TurboQuant \cite{ICLR2026_5c802ef3} study random rotations with theoretical error bounds. Johnson-Lindenstrauss Enhanced Hierarchical Quantization (JHQ) \cite{han2026jhq} leverages the JLT for efficient quantization and hierarchical candidate refinement. SAQ \cite{li2025saq} introduces dimension segmentation for optimal bit allocation and code adjustment. Minimized Residual Quantization (MRQ) \cite{yang2026quantization} combines projection with dimension-wise quantization to achieve flexible compression rates while keeping efficient distance estimation. 

These methods emphasize efficient construction and SIMD-friendly distance estimation, but their coarse estimates need extensive reranking for high accuracy. STLQ++ instead optimizes codebooks and cross-vector relationships under a fixed bit budget for higher fidelity, enabling accurate compressed-domain IVF retrieval without reranking, and reducing reranking candidates and I/O costs when reranking is employed.
\section{Preliminaries and Challenges}
\subsection{Problem Formulation}
STLQ++ learns quantization codebooks and orthogonal rotation matrix through several rounds of iterative training on train-set, followed by quantizing the database into discrete codes with quantized scaling coefficients. Let $\mathcal{X} = \{\mathbf{x}_i\}_{i=1}^{N} \subset \mathbb{R}^d$ denote a database of $N$ vectors, and let $\hat{\mathbf{x}}_i$ be a quantized representation of $\mathbf{x}_i$. Given a query $\mathbf{q} \in \mathbb{R}^d$ after rotation, STLQ++ for ANNS aims to retrieve the $k$ approximate nearest results $\widehat{\mathcal{R}}_k(\mathbf{q})$ by squared $\ell_2$ distance $\tilde{d}_i(\mathbf{q})$ via ADC equation:
\begin{align}
    &\tilde{d}_i(\mathbf{q})  = \|\mathbf{q}\|^2 -2\mathbf{q}^{\mathrm{T}}\hat{\mathbf{x}}_i + \tilde{\nu}_i,\nonumber\\
    &\widehat{\mathcal{R}}_k(\mathbf{q})
    = \underset{\substack{\mathcal{S}\subseteq\{1,\ldots,N\},\\
    |\mathcal{S}|=k}}
    {\arg\min}\sum_{i\in\mathcal{S}}
    \tilde{d}_i(\mathbf{q}),
    \label{fun_adc_expression}
\end{align}
where the original $\mathbf{x}_i$ is replaced by its reconstruction $\hat{\mathbf{x}}_i$, and its $\ell_2$ norm is quantized into $\tilde{\nu}_i$ using a one-byte index.

Define top-$k'$ ground truth as $\mathcal{R}_{k'}(\mathbf{q})$. We measure retrieval accuracy by top-$k'$ recall@$k$ (R@$k$) metric:
\begin{equation}
    \text{top-}k'\enspace \text{R}@k 
    = \frac{1}{k'} |\mathcal{R}_{k'}(\mathbf{q}) \cap \widehat{\mathcal{R}}_k(\mathbf{q})|.
\end{equation}

STLQ++ aims to improve recall without reranking while enabling efficient encoding and retrieval at a total information bit budget $\beta_t$ comprising codes, quantized scaling coefficients, IVF index, norm index, virtual nodes, and forest topology:
\begin{equation}
    \beta_t = \beta_{\mathbf{b}} + \beta_{\hat{\alpha}} + \beta_{IVF} + \beta_{norm} + \beta_{virtual} + \beta_{forest}.
    \label{fun_bit_enumeration}
\end{equation}

\subsection{Representation of Linkage Structure}
\begin{figure}[htbp]
\centerline{\includegraphics[width=1\linewidth]{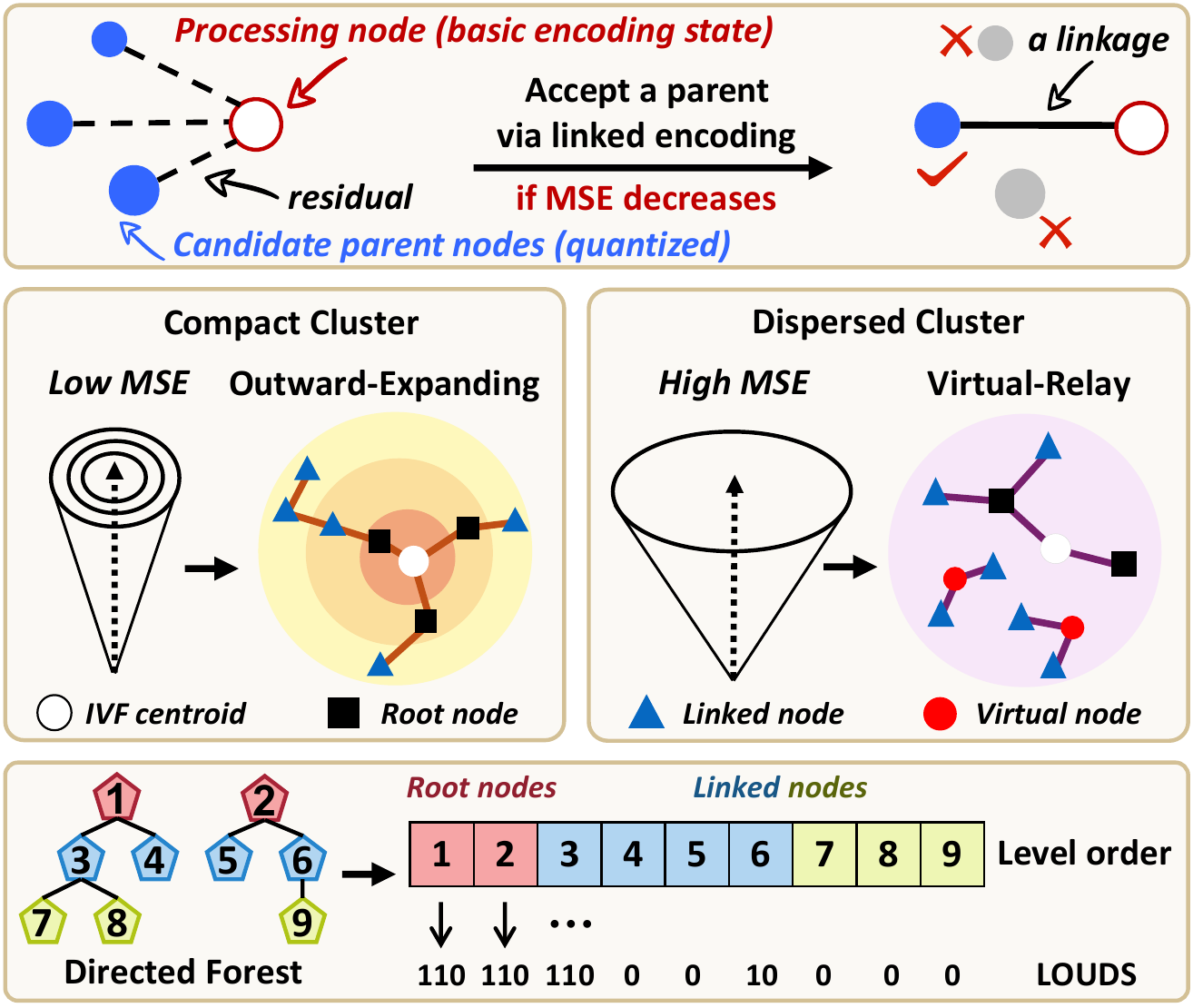}}
\caption{Terms and linkage representation of STLQ++. (1) Top: parent selection in linked encoding. (2) Middle: outward-expanding and virtual-relay topologies for compact and dispersed clusters, respectively. (3) Bottom: directed forest representation and LOUDS compression}
\label{fig_stlqpp_term}
\end{figure}

We first introduce the essential terms of STLQ++ with Fig.~\ref{fig_stlqpp_term} and symbol definitions in Table~\ref{tab_symbol}. STLQ++ allows a vector to reuse the reconstruction of another vector within the same IVF cluster as its encoding reference. However, the nearest neighbors alone do not guarantee an effective reference, since the residuals are also quantized. Parent selection thus depends on residual quantization quality, while the residuals themselves depend on the selected parents. To address this coupling, STLQ++ adopts a two-phase encoding framework with two sets of codebooks. \textbf{Basic Encoding} independently represents each vector using the \textbf{Root Codebooks} $\mathbf{C}^r=\{\mathbf{C}_1^r,\mathbf{C}_2^r,\ldots,\mathbf{C}_M^r \mid \mathbf{C}_1^r \in \mathbb{R}^{d\times h_1^r}, \mathbf{C}_i^r \in \mathbb{R}^{d\times h}, i\neq 1\}$, where $h$ is 256 and the first root codebook containing $h_1^r$ codewords also serves as the integrated IVF partitions. \textbf{Linked Encoding} then constructs parent-dependent linkage using the \textbf{Residual Codebooks} $\mathbf{C}^l=\{\mathbf{C}_1^l,\mathbf{C}_2^l,\ldots,\mathbf{C}_M^l \mid \mathbf{C}_i^l \in \mathbb{R}^{d\times h}\}$.

As shown in the bottom row of Fig.~\ref{fig_stlqpp_term}, each vector acts as a node in the directed forest. A node without a parent is termed a \textbf{Root Node}, otherwise, it is a \textbf{Linked Node}. Let $p(i)$ denote the parent of node $i$, and $D_i$ denote its depth in the forest. Thus, $D_i=0$ indicates a root node. The recursive reconstruction of node $i$ can be written as:
\begin{equation}
\hat{\mathbf{x}}_{i} =
    \begin{cases}
      \sum\limits_{m=1}^{M}
      \hat{\alpha}_{i,m}\mathbf{C}_{m}^{r}\mathbf{b}_{i,m},& D_i=0,
      \\
      \hat{\mathbf{x}}_{p(i)} + \sum\limits_{m=1}^{M} \hat{\alpha}_{i,m}\mathbf{C}_{m}^{l}\mathbf{b}_{i,m},& D_i \ge 1,
    \end{cases}
\label{fun_x_reconstruction}
\end{equation}
where $\mathbf{b}_{i,m}$ is a one-hot index that selects the codeword $\mathbf{c}_{i,m}$, and $\hat{\alpha}_{i,m}$ is the quantized coefficient.

Linked encoding represents the \textbf{Relative Residual} $\mathbf{x}_i-\hat{\mathbf{x}}_{p(i)}$ rather than the original $\mathbf{x}_i$ (top Fig.~\ref{fig_stlqpp_term}). A parent-child linkage is accepted only when linked $\hat{\mathbf{x}}_{i}$ yields lower MSE than its independent baseline, otherwise, the node remains a root. The resulting dependencies form a \textbf{Directed Forest}, in which each node has at most one parent and cycles are prohibited. The forest topology is compressed to bitvectors using Level-Order Unary Degree Sequence (LOUDS) \cite{jacobson1989space} to reduce storage.

STLQ++ relies on reconstructed parents as references. Since nodes near the IVF centroid typically have lower MSE than outer nodes, constructing the forest from inner to outer is natural. However, some IVF clusters exhibit high MSE even in their inner regions, making this intuition unreliable. STLQ++ therefore adopts two topologies based on cluster-wise MSE (middle of Fig.~\ref{fig_stlqpp_term}). Compact clusters adopt an \textbf{Outward-Expanding} topology, where parent dependencies extend from inner to outer layers. Each compact cluster is divided into $\mathcal{L}$ layers, and a node may search its current layer and $z$ inner layer-window for its parent. Dispersed clusters adopt a \textbf{Virtual-Relay} topology, which has no layers but introduces $n_v$ auxiliary \textbf{Virtual Nodes} as additional node references. Virtual nodes will be excluded in retrieval results. Let $\kappa$ be the adaptive parent-search budget. For compact clusters, $\kappa$ is the per-layer budget, and a node evaluates up to $\min\{n-1,(z+1)\kappa\}$ parent nodes. For dispersed clusters, a node evaluates up to $\kappa$ real nodes and $\kappa$ virtual nodes, i.e., $\min\{n+n_v-1,2\kappa\}$.

Based on these conceptions, \eqref{fun_bit_enumeration} can be detailed as follows:
\begin{align}
   \beta_t &= [8(1-\gamma_l)(M-1) + 8M\gamma_l + 8\gamma_v(M-1)] + M\hat{\alpha}_b \nonumber\\
   &+ \log_2(h_1^r) + 8 + \frac{1}{N}\sum_{i=1}^{h_1^r}(2n_i+1),
   \label{fun_total_bit_budget}
\end{align}
where $\hat{\alpha}_b$ is the average bit cost per quantized coefficient after Huffman coding, normalized by $NM$ and including virtual coefficients, and $\gamma_l$ is the number of linked nodes over $N$. 

\begin{table}[htbp]
\centering
\caption{Frequently used symbols of STLQ++}
\label{tab_symbol}
\begin{tabular}{l l}
\toprule
\textbf{Symbols} & \textbf{Description} \\
\midrule
$\{\mathbf{x}\}_{i=1}^{N}$; $\{\hat{\mathbf{x}}\}_{i=1}^{N}$& $N$ database vectors $\mathbf{x} \in \mathbb{R}^{d}$; Quantized $\mathbf{x}$\\

$n$ & Number of vectors within an IVF cluster\\

$M$; $m$ & $M$ codebooks form a set, each is indexed by $m$\\

$\mathbf{C}^r$; $\mathbf{C}^l$ & A set of root codebooks, and residual codebooks\\

$h_1^r$& Codeword size in $\mathbf{C}_1^r$ as IVF size, can be large\\

$\mathbf{b}_i;\mathbf{B}$ & Codeword indices of $\mathbf{x}_i$; Index matrix for $\{\hat{\mathbf{x}}\}_n$ \\

$\alpha_i$; $\hat{\alpha}_i$ & Scaling coefficient per $\mathbf{b}_i$; Quantized $\alpha_i$\\

$\lambda[\cdot]$ & Adaptive bit width of $\hat{\alpha}_i$ \\ 

$\mathcal{L}$; $z$ & Topology layer number; Layer-window $z \leq \mathcal{L}$\\

$\kappa$ & Adaptive parent-search budget\\ 

$\gamma_d$ & Dispersed-cluster ratio, whose denominator is $h_1^r$\\

$\gamma_l$ & Linked-node ratio: number of linked nodes over $N$ \\

$\gamma_v$ & Virtual-node ratio: number of virtual nodes over $N$\\

$\beta_{t}$ & Total bit budget\\
\bottomrule
\end{tabular}
\end{table}

\subsection{Challenges}
Despite its flexible expressiveness, topological linkage introduces three fundamental challenges in balancing retrieval accuracy, storage overhead, and computational efficiency.

\textbf{Challenge 1: Rate-Constrained Encoding Quality.}
Linked encoding exploits spatial redundancy by reusing reconstructed parent vectors, allowing linked nodes to encode only their relative residuals. Under a fixed bit budget $\beta_t$, the overall representation capacity is constrained by rate allocation among codewords, scaling coefficients, and structural metadata. However, exploiting such redundancy does not necessarily reduce quantization error, as parent quantization quality affects the residual to be encoded. Moreover, naive greedy encoding may overlook better codeword combinations, while exhaustive parent exploration incurs substantial computational cost. The challenge is thus to improve encoding quality through effective codeword exploration while constraining search complexity.

\textbf{Challenge 2: Construction and Retrieval Efficiency.}
Unlike conventional MCQ methods that encode and scan vectors independently, topological linkage imposes sequential dependencies that hinder parallel execution. During index construction, each vector must evaluate multiple candidate parents through separate residual quantization passes, and parent vectors must be reconstructed before encoding their descendants. During retrieval, linked-ADC must accumulate parent contributions in topological order. Therefore, the challenge is to reduce candidate evaluations and enable parallelization without violating topological dependencies.

\noindent\textbf{Challenge 3: The Error of Distance Estimation.}
Let $d_i(\mathbf{q})$ and $\tilde{d}_i(\mathbf{q})$ denote the exact and ADC $\ell_2$ distance, respectively. The ADC estimation error is:
\begin{equation}
    \tilde{d}_i(\mathbf{q})-d_i(\mathbf{q})
    =2\mathbf{q}^{\mathrm{T}}(\mathbf{x}_i-\hat{\mathbf{x}}_i) + \tilde{\nu}_i - \|\mathbf{x}_i\|^2.
\label{fun_single_adc_error}
\end{equation}
This error arises from both the inner-product term and $\ell_2$ norm distortion. Specifically, a reconstructed vector may preserve an appropriate direction while having an inaccurate magnitude. For ANNS, such estimation errors can reverse the ranking of candidates with similar true distances. However, storing precise $\ell_2$ norms or per-vector calibration requires additional storage. The challenge is therefore to improve distance estimation accuracy with minimal storage and runtime overhead.

\begin{figure*}[htbp]
\centerline{\includegraphics[width=1\textwidth]{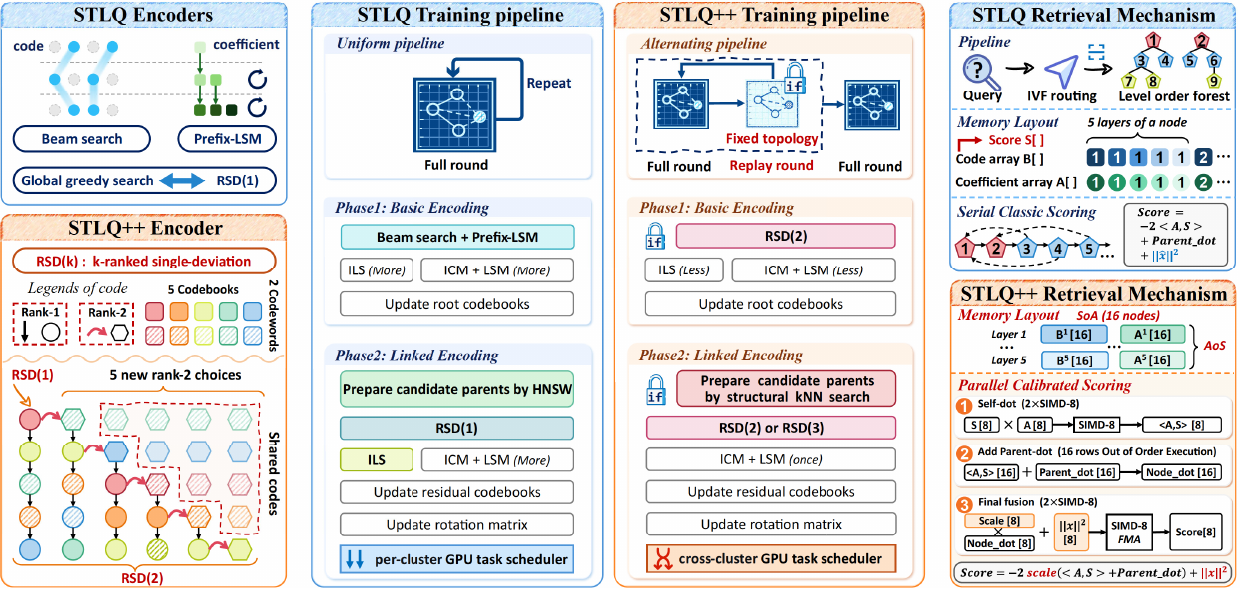}}
\caption{Technical evolution from STLQ to STLQ++, taking codebook number $M=5$ and RSD(2) as examples. (1) Left: beam encoder and global greedy search encoder are unified to $k$-ranked single-deviation encoder, exploring $1+(k-1)M$ paths. (2) Middle: the uniform training pipeline is replaced with an alternating pipeline to save cost, with structural kNN-based parent selection, reduced encoding refinements, and improved GPU scheduler. (3) Right: decouple the ADC retrieval to enable parallel SIMD instruction, and refine the memory layout to accelerate retrieval, while applying the lightweight ADC calibration.}
\label{fig_evolution}
\end{figure*}

\section{Construction of STLQ++}
Fig.~\ref{fig_evolution} illustrates the evolution from STLQ to STLQ++. STLQ++ retains the foundational representation of STLQ, including the directed forest, orthogonal Procrustes rotation, UMAP-based virtual nodes (Uniform Manifold Approximation and Projection \cite{mcinnes2018umap}), quantized coefficient with Huffman coding, and LOUDS topology compression, but redesigns indexing and search pipelines.
For training, a unified RSD encoder uses bounded single-deviation search to improve greedy initialization with fewer refinements, and an alternating full-replay pipeline with structural exact kNN decouples topology discovery from codebook updates, avoiding repeated structural searches.
For retrieval, STLQ++ decouples parallel codeword scoring from sequential parent accumulation to 
enable SIMD acceleration across the forest, complemented by a lightweight ADC calibration that also generalizes to LSQ++ \cite{martinez2018lsq++}.

\subsection{$k$-Ranked Single-Deviation Encoder}
Codeword assignment in additive quantization is an NP-hard problem. Previous works employ various strategies, such as beam search in AQ \cite{babenko2014additive}, ILS-ICM refinement in LSQ \cite{martinez2016revisiting}, and the beam and global greedy encoders in STLQ \cite{liu2026stlq}. Combining initialization with refinement provides an effective optimization paradigm. A heavy initialization reduces the refinement cost, whereas a cheaper initialization shifts the burden to refinement. Thus, the trade-off between initialization quality and refinement overhead is critical. Our solution for STLQ++ is the RSD encoder, which efficiently explores alternative codeword combinations along shared greedy paths, as shown in Fig.~\ref{fig_evolution} (bottom-left).

RSD($k$) extends the global greedy initialization (RSD(1)) used in STLQ \cite{liu2026stlq}. RSD(1) constructs a greedy path by selecting the codeword with the highest absolute cosine similarity to the current residual across all unassigned codebooks. Its coefficient is obtained by projecting the residual onto the selected codeword. Given an RSD(1) path and $M$ codebooks, let $\mathbf{r}_t$ and $\mathbf{C}_{m,t}$ denote the residual and selected codebook at current selection step $t$, respectively. RSD($k$) explores top-$k$ ranked codewords $\mathbf{c}_j$ from $k$ deviations:
\begin{equation}
    \{\mathbf{c}_1,\ldots,\mathbf{c}_k\} =
    \underset{\mathcal{S}\subseteq\mathbf{C}_{m,t},\enspace|\mathcal{S}|=k}{\arg\max}
    \enspace\sum_{\mathbf{c}_j\in\mathcal{S}}\frac{|\mathbf{r}_t^{\mathrm{T}}\mathbf{c}_j|}{\|\mathbf{c}_j\|}.
\label{fun_rsd_decision}
\end{equation}
Each deviation preserves the original greedy prefix, and greedily completes the remaining selections. For basic encoding, we first fix the IVF assignment before RSD encoding, whereas linked encoding has no such constraint. Therefore, RSD($k$) generates at most $1+(k-1)M$ encoding paths. For each path, the coefficients are jointly optimized by least squares method (LSM). The path with the lowest MSE is selected for further refinement. Basic encoding uses RSD(2) with multiple ICM and ILS rounds, while linked encoding uses RSD(2) or RSD(3) with only one ICM round. This lower refinement requirement significantly reduces the overhead. Generally, RSD(3) slightly improves accuracy over RSD(2), so $k>3$ is unnecessary.

\subsection{Efficient Index Construction and Search}
\textbf{Alternating Training Pipeline.}
The training pipeline of STLQ repeatedly reconstructs the directed forest, incurring substantial overhead. Since the most expensive operation is the topology discovery, STLQ++ introduces an alternating pipeline consisting of full and replay-rounds, as illustrated in Fig.~\ref{fig_evolution} (top-middle). A full-round constructs the forest topology through linked encoding, whereas a replay-round freezes the topology to amortize construction cost, only updating codes, scaling coefficients, codebooks, and orthogonal rotations. The whole schedule is to alternate the full-round and replay-round, and to perform a final full-round. This design does not affect reconstruction quality or retrieval recall by experiments.

\textbf{Efficient Building Blocks.}
STLQ uses HNSW for candidate parent preparation, but its high constant-factor complexity makes it impractical for IVF-based STLQ. STLQ++ instead performs exact structural kNN search by directly computing pairwise distances. In the outward-expanding topology, restricting parent candidates to inner and preceding layers further reduces the computational cost.
Moreover, the original per-cluster GPU scheduler suffers from underutilization due to fine-grained linkage tasks. We therefore introduce a cross-cluster GPU task scheduler for STLQ++, improving GPU utilization while preserving sequential parent dependencies.

\textbf{Parallel ADC Scanning.}
Equations \eqref{fun_adc_expression} and \eqref{fun_x_reconstruction} show that although linkage introduces sequential dependencies, codeword contributions can still be evaluated independently. As shown in Fig.~\ref{fig_evolution} (bottom-right), STLQ++ uses a hybrid memory layout that organizes codes and coefficients into layer-wise Structure-of-Arrays (SoA) grouped into an Array-of-Structures (AoS). This facilitates AVX2-based SIMD computation of node-wise self-dot products using the query-codeword LUT, followed by topological accumulation of parent-dot contributions, leveraging CPU out-of-order execution. Finally, SIMD-FMA (Fused Multiply-Add) instruction aggregates these dot products with quantized $\ell_2$ norms and calibration terms to produce the final ADC scores for ranking.

\subsection{Lightweight Distance Calibration of ADC}
In ADC, the norm term deviates from the original $\ell_2$ norm due to both reconstruction distortion and subsequent one-byte norm quantization. Such error is especially significant when retrieval targets are neighbors. Therefore, STLQ++ introduces a lightweight and query-independent calibration that reuses the existing norm index to compensate for this distortion.

The intuition is to calibrate the magnitude of $\hat{\mathbf{x}}$ in $d_1$ to that of the original $\mathbf{x}$ in $d_2$ using a per-vector radial scale $s$:
\begin{equation}
    d_1 = -2\mathbf{q}^{\mathrm{T}}\hat{\mathbf{x}} + \|\hat{\mathbf{x}}\|^2;\enspace
    d_2= -2s\cdot\mathbf{q}^{\mathrm{T}}\hat{\mathbf{x}} + \|\mathbf{x}\|^2,
    s=\frac{\|\mathbf{x}\|}{\|\hat{\mathbf{x}}\|}.
\end{equation}
For each of the 256 quantized norm groups $G_l$, we approximate the per-vector correction terms in $d_2$ using a shared scale $\bar{s}_l$ from weighted LSM, and $\ell_2$ norm $\bar{\nu}_l$ from arithmetic mean:
\begin{align}
    &\bar{s}_l = \arg\min_{s}\sum_{i\in G_l}\|(s-s_i)\hat{\mathbf{x}}_i\|^2
    =\frac{\sum_{i\in G_l}\|\hat{\mathbf{x}}_i\|^2 s_i}{\sum_{i\in G_l}\|\hat{\mathbf{x}}_i\|^2},\nonumber\\
    &\bar{\nu}_l = \arg\min_{\nu}\sum_{i\in G_l}(\nu-\|\mathbf{x}_i\|^2)^2
    = \frac{\sum_{i\in G_l}\|\mathbf{x}_i\|^2}{|G_l|}.
\end{align}
Thus, the tuple $(\bar{\nu}_l,\bar{s}_l)$ substitutes the $\tilde{\nu}_l$ in \eqref{fun_adc_expression} to give the calibrated ADC score between rotated $\mathbf{q}$ and $\hat{\mathbf{x}}_i$:
\begin{equation}
\widehat{d}_i(\mathbf{q}) = -2\enspace\bar{s}_l\cdot\mathbf{q}^{\mathrm{T}}\hat{\mathbf{x}}_i + \bar{\nu}_l, \quad i\in G_l.
\end{equation}

Note that such calibration is not always beneficial. Its effectiveness depends on whether $\hat{\mathbf{x}}_i$ approximately preserves the direction of $\mathbf{x}_i$, otherwise, $\bar{s}_l$ may overcorrect the norm, largely increasing MSE and impacting the accuracy.

\subsection{Complexity Analysis}
We focus on the complexity changes in STLQ++, while the complexities of inherited operations are given in STLQ \cite{liu2026stlq}.

\textbf{RSD Encoder.}
Let $H$ denote the total number of codewords $\mathbf{c}\in\mathbb{R}^d$. A shared LUT between the relative residual and codewords is first constructed to accelerate search with $\mathcal{O}(dH)$ cost. A global greedy search path requires $\mathcal{O}(MH)$ search cost and $\mathcal{O}(M^3)$ LSM cost for coefficients, while RSD($k$) generates at most $P = 1+(k-1)M$ paths. Thus, the encoding complexity of RSD($k$) is:
\begin{equation}
    C_e = \mathcal{O}\left(dH+P(MH+M^3)\right).
\end{equation}
Compared with beam encoder in STLQ, RSD encoder avoids repeated prefix-LSM, and performs LSM for coefficient only on $P$ paths. Its improved initialization also reduces reliance on expensive ILS-ICM refinement, whose worst complexity includes an $\mathcal{O}(M^4)$ term.

\textbf{Index Construction.}
Following STLQ \cite{liu2026stlq}, we denote the unchanged costs of codebook updates, orthogonal rotation, and ILS-ICM refinement by $C_u$, $C_r$, and $C_i$, respectively. Let $n$ denote the number of nodes, and $K$ denote the total evaluated candidate parents per cluster. Although structural exact kNN requires at most $C_k=\mathcal{O}(dn^2)$ operations, it benefits from lower constant factor than HNSW, and the outward-expanding structure. The main complexities of full and replay-rounds are:
\begin{equation}
\begin{aligned}
    &\mathcal{O}_{full}= \mathcal{O}\left((n+K)(C_e+C_i)+C_k+C_r+C_u\right),\\
    &\mathcal{O}_{replay}= \mathcal{O}\left(2n(C_e+C_i)+C_r+C_u\right),
\end{aligned}
\end{equation}
where $K / n \sim 10^2$. The replay-round saves both kNN search and the $K$ amplification of residual encoding and refinement.
\begin{table*}[htbp]
\centering
\caption{Details of datasets (Dim.: dimension; $x$E$y$: $x\times10^y$.)}
\label{tab_datasets}
\begin{tabular}{llllll |l lll}
    \toprule
    \textbf{Dataset} & \textbf{Train}    & \textbf{Base}  & \textbf{Query} & \textbf{Dim.} & \textbf{Type} & $(M,\lambda^r,\lambda^l)_{88bits}$ & $(M,\lambda^r,\lambda^l)_{152bits}$ & $\mathcal{T}_{train},\mathcal{T}_{base}$ & $\gamma_d$\\
    \midrule
    DEEP & 5E5  & $10^6$     & $10^4$  & $96$ &$\ell_2$-Image & $(6,[7],[4])$&$(10,[6],[6])$ & (10,6,15),(12,11,40) & 0.4\\
    GloVe & 3E5  & $883,514$     & $10^4$  & $100$ &Angle-Text & $(6,[5],[4])$&$(12,[7],[3])$ & (12,10,15),(14,13,35) & 0.8\\
    SIFT  & $10^5$    & $10^6$      & $10^4$  & $128$ &$\ell_2$-Image & $(6,[6],[4])$&$(10,[6],[6^{(6)},5^{(4)}])$ & (10,6,10),(12,11,40) & 0.4\\
    BigANN  & 3E7 & $10^9$  & $10^4$  & $128$ &$\ell_2$-Image & $(6,[8],[4])$&$(10,[6],[6])$ & (10,6,15),(16,15,20) & 0.4\\
    MSong & 3E5  & $692,565$     & $10^3$  & $420$ &$\ell_2$-Audio & $(5,[7],[7^{(4)},6^{(1)}])$&$(10,[7],[7^{(4)},6^{(6)}])$ & (8,6,15),(12,11,35) & 0.4\\
    Contriever & 5E5  & $10^6$   & $10^4$  & $768$ &Angle-Text & $(6,[7],[4])$&$(12,[5^{(1)},4^{(11)}],[4])$ & (8,6,15),(12,11,40) & 0.7\\
    GIST  & 5E5    & $10^6$      & $10^3$   & $960$ &$\ell_2$-Image & $(5,[8],[7^{(2)},6^{(3)}])$&$(10,[7],[6])$ & (14,10,10),(16,15,30) & 0.4\\
    OpenAI-ArXiv & 5E5  & $1,821,096$  & 2E4  & $1536$ &Angle-Text & $(6,[6],[4])$&$(12,[6],[3])$ & (10,8,15),(12,11,30) & 0.9\\
    \bottomrule
\end{tabular}
\end{table*}

\textbf{Calibrated ADC Retrieval.}
Calibrated linked-ADC recursively accumulates parent contributions in breadth-first level order, requiring $M$ coefficient multiplications and one parent-dot addition per node. The tuple $(\bar{\nu}_l,\bar{s}_l)$ is indexed with a LUT to execute one multiplication and one addition. Thus, scanning $n$ nodes retains $\mathcal{O}(n(M+3))=\mathcal{O}(n)$ computational complexity. This calibration merely introduces a negligible storage overhead of 256 floats for $\bar{s}_l$.

\subsection{Discussions}
\textbf{Basic-Linked Balance.}
STLQ++ decouples the circular dependency between parent selection and residual encoding through two encoding phases. Since basic encoding quality affects the references and residuals in linked encoding, optimizing it alone may not optimize the overall rate-distortion, motivating a balance between basic and linked representations.

\textbf{Topological Flexibility vs. Spatial Locality.}
We also tried hierarchical IVF and subtree pruning to improve retrieval efficiency, but neither proved effective. A separate routing partition improved recall but substantially reduced query throughput because of a mismatch between routing and topology clusters. Constraining linkages within nested IVF partitions restored scanning locality but reduced recall. Similarly, subtree pruning could discard true near neighbors whose subtree roots were far from the query. Overall, these results suggest a trade-off between topological flexibility and spatial locality.

\section{Experiments}
\subsection{Experiment Settings}
\subsubsection{Baselines and datasets}
We compare STLQ++ with shallow MCQ methods: STLQ \cite{liu2026stlq}, LSQ++ \cite{martinez2018lsq++} and OPQ \cite{ge2013optimized}; deep MCQ methods: QINCo \cite{huijben2024residual}; dimension-wise methods: RaBitQ \cite{gao2024rabitq}, JHQ \cite{han2026jhq}, and SAQ \cite{li2025saq}. We evaluate quantization performance on a billion-scale dataset: BigANN \cite{jegou2011searching}, and seven million-scale datasets: DEEP \cite{babenko2016efficient}, GloVe (manually normalized) \cite{pennington2014glove} \cite{aumuller2020ann}, SIFT \cite{jegou2010product}, MSong (manually deduplicated) \cite{Bertin-MahieuxEWL11} \cite{gao2024rabitq}, Contriever \cite{izacard2021unsupervised} \cite{huijben2024residual}, GIST \cite{jegou2010product}, and OpenAI-ArXiv\footnote{\url{https://github.com/harsha-simhadri/big-ann-benchmarks}}. The details are listed in Table \ref{tab_datasets}, where all datasets are measured under $\ell_2$ ground truth.

\subsubsection{Implementation and Metrics}
Experiments were run on a Linux workstation with dual Intel Xeon Gold 6226R CPU @ 2.90GHz (16 cores with 32 threads each), 512 GB of DDR4 RAM at 2934 MT/s, and Ubuntu 20.04.5. An NVIDIA 4090 GPU is used in offline stages. Evaluation metrics include top-$k'$ R@$k$ ($k'\mathcal{R}k$), queries per second (QPS), MSE, total bits $\beta_t$, building time, and disk size including shared parameters.

We use 256 IVF centroids at $\beta_t=88$ and $152$ bits for million-scale datasets. For BigANN, we use 65,536 IVF centroids with HNSW to accelerate routing at $\beta_t=96$ and $160$ bits, and QINCo uses its pretrained $2^{20}$ IVF with HNSW.

To match bit budgets, dimension-wise methods are restricted to SIFT, BigANN, DEEP, and GloVe: RaBitQ uses 1-bit quantization; JHQ uses $(B, B_r) = [8,1]$, refinement factor $64$, and $(2,6,5)$ subspaces for SIFT, DEEP, and GloVe; SAQ uses PCA-based adaptive bit allocation with a 128-bit code.

For OPQ, we use padding mode with $M=10$ and $18$ codebooks from Faiss \cite{DouzeGDJSMLHJ26}, with most training performed on CPU.
For LSQ++, we use $M=9$ and $17$ codebooks. We reuse only the core algorithm from Faiss and build our own high-performance parallel retrieval and GPU pipelines to ensure a fair comparison with STLQ++.
Due to the prohibitive GPU training costs of QINCo and QINCo2, we evaluate QINCo on BigANN using its released pretrained models (IVF1M-QINCo-L4 and IVF1M-QINCo-L2) and base-sets.

\subsubsection{Parameter Settings of STLQ++}
\paragraph{Topology Search Parameters}
Topology search is controlled by three parameters $\mathcal{T}=(\mathcal{L},z,\kappa)$, which are the number of topology layers, the layer-window size for compact clusters, and the adaptive parent-search budget for the two cluster topologies, respectively. See Table~\ref{tab_datasets} for details.

\paragraph{Training Strength Parameters}
By default, we use $T=25$ training rounds and $(T_{icm},T_{ils})=(4,8)$ and $(4,16)$ for basic encoding on train-set and base-set, respectively. Each ILS round perturbs $3$ code indices. GIST and OpenAI-ArXiv use $T=15$ and half the ILS rounds. Contriever uses $T=15$. For linked encoding, we instead use $T_{icm}=1$ without ILS.

\paragraph{Rate Allocation Parameters}
STLQ++ uses dataset-specific parameters to balance quantization quality and storage, including the dispersed-cluster ratio $\gamma_d$, virtual-node ratio $\gamma_v=0.1\gamma_d$, number of codebooks $M$, and adaptive  coefficient bit-width arrays $\lambda^r$ and $\lambda^l$ ($\lambda[i]\leq 8$) for root and linked nodes, respectively. For $\lambda[i]$, a scalar bit width applies to all $M$ codebooks, while $b^{(k)}$ denotes $k$ repetitions of $b$.

\subsection{Quantization Quality and Offline Cost}
\subsubsection{Base-Set Quantization Quality}
Table~\ref{tab_mse_compare} compares the base-set reconstruction MSE of MCQ methods under matched $\beta_t$. STLQ++ achieves the lowest MSE in most settings, except on GloVe, where OPQ performs best. Although lower MSE does not guarantee higher recall, OPQ does outperform uncalibrated STLQ++ and LSQ++ in recall on GloVe. However, distance-calibrated STLQ++ reverses this result.

\begin{table}[htbp]
\centering
\caption{The base-set MSE of MCQ methods}
\label{tab_mse_compare}
\begin{tabular}{lc|cccc}
\toprule
\textbf{Dataset}-$\beta_t$ &\textbf{Scale} & \textbf{STLQ++} &\textbf{STLQ} &\textbf{LSQ++} & \textbf{OPQ}\\
\midrule
DEEP-88 & $10^{-1}$ & \textbf{1.433} & 1.455 & 1.484 & 1.761\\
GloVe-88 & $10^{-1}$ & 2.935 & 2.969 & 2.865 & \textbf{2.836}\\
SIFT-88 & $10^4$ & \textbf{1.335} & 1.376 & 1.505 & 1.907\\
BigANN-96 & $10^4$ & \textbf{1.153} & 1.180 & 1.400 & 1.685\\
Msong-88 & $10^2$ & \textbf{1.304} & 1.322 & 1.583 & 1.919\\
Contriever-88 & $10^0$ & 1.575 & \textbf{1.574} & 1.582 & 1.774\\
GIST-88 & $10^{-1}$ & \textbf{5.582} & 5.889 & 5.726 & 6.189\\
OpenAI-Ar$\ldots$-88 & $10^{-2}$ & \textbf{9.715} & 9.772 & 9.998 & 12.267\\
\midrule
DEEP-152 & $10^{-2}$ & \textbf{7.666} & 8.047 & 8.305 & 8.643\\
GloVe-152 & $10^{-1}$ & 1.499 & 1.551 & 1.498 & \textbf{1.355}\\
SIFT-152 & $10^3$ & \textbf{7.422} & 7.767 & 9.013 & 10.101\\
BigANN-160 & $10^3$ & \textbf{6.355} & 6.709 & 8.209 & 9.651\\
Msong-152 & $10^1$ & \textbf{8.202} & 8.473 & 11.264 & 13.417\\
Contriever-152 & $10^0$ & \textbf{1.327} & 1.329 & 1.335 & 1.633\\
GIST-152 & $10^{-1}$ & \textbf{4.455} & 4.502 & 4.471 & 4.805\\
OpenAI-Ar$\ldots$-152 & $10^{-2}$ & \textbf{7.428} & 7.501 & 7.752 & 10.428\\
\bottomrule
\end{tabular}
\end{table}

\subsubsection{Storage Cost}
\begin{figure}[htbp]
  \centering
  \begin{minipage}[b]{1.0\linewidth}
  \subfloat[Low rate]{\includegraphics[width=0.49\linewidth]{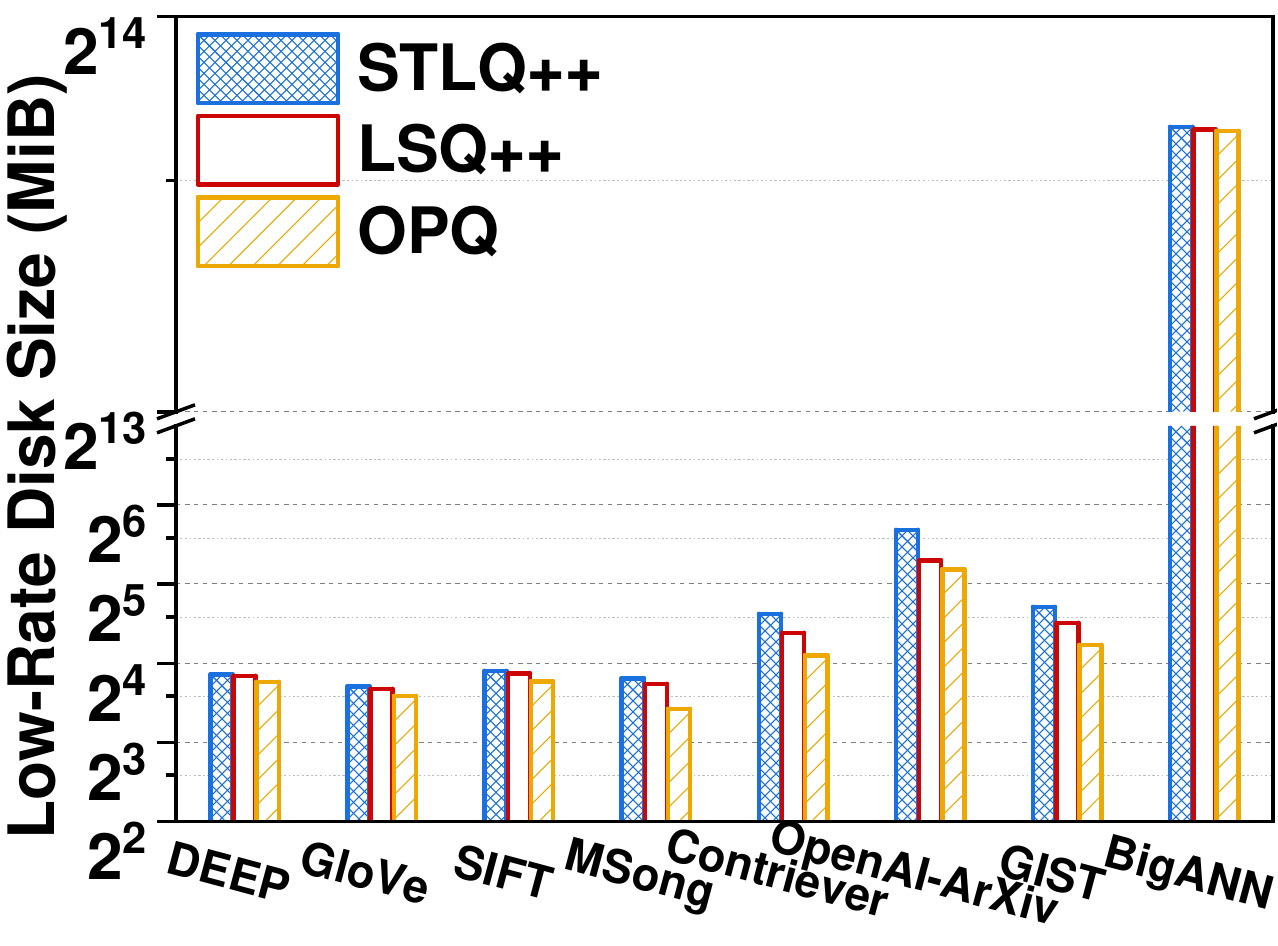}}
  \subfloat[High rate]{\includegraphics[width=0.49\linewidth]{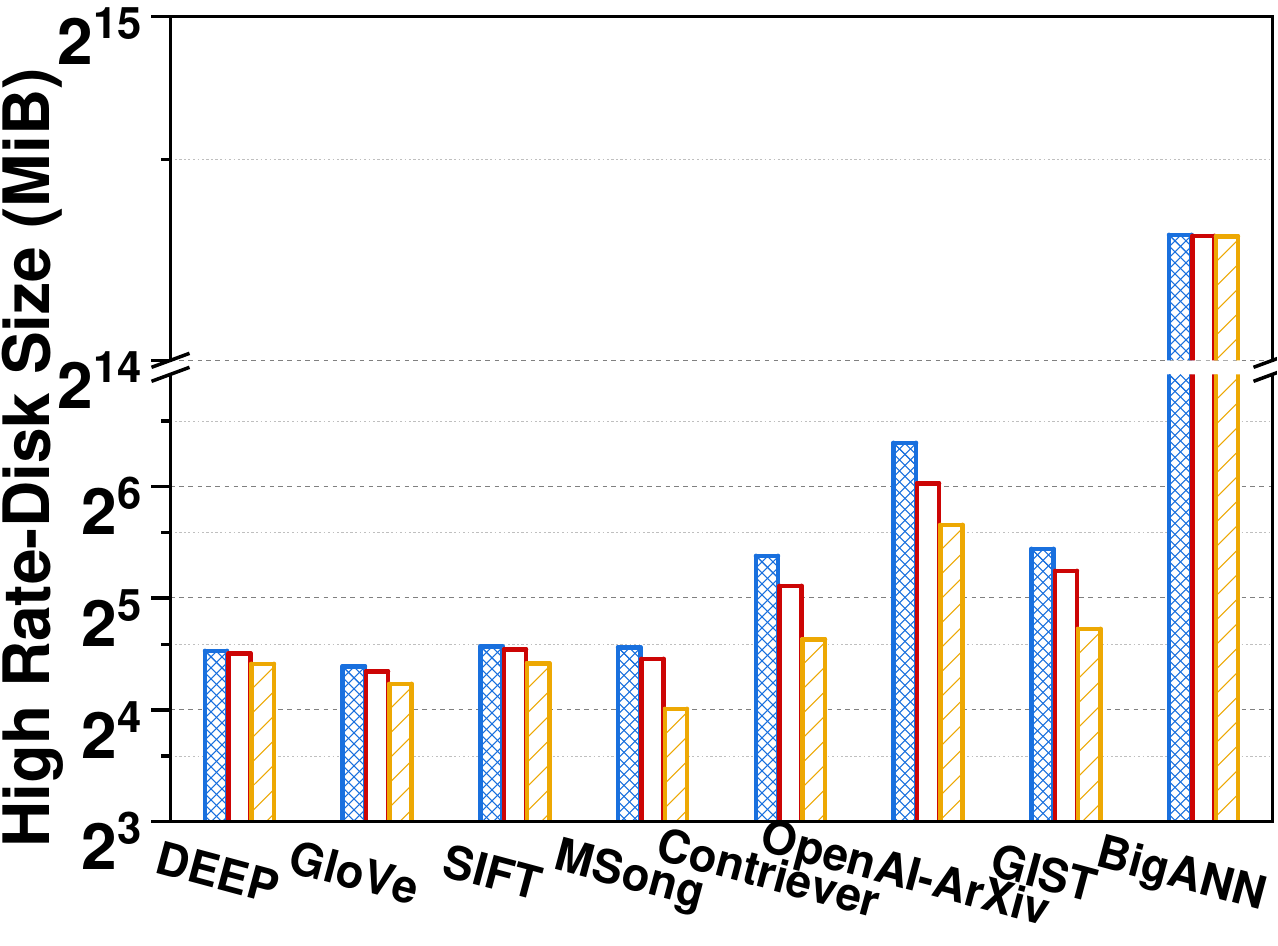}}
  \end{minipage}
  \caption{Disk size (MiB) of STLQ++, LSQ++ and OPQ.}
  \label{fig_storage_cost}
\end{figure}

Fig.~\ref{fig_storage_cost} shows the disk storage under matched $\beta_t$. OPQ requires less storage, particularly on high-dimensional
datasets, because it uses subspace codebooks instead of full-dimensional ones. STLQ++ uses notably more storage than LSQ++ on high-dimensional datasets (Contriever, GIST, and OpenAI-ArXiv) due to its dual codebooks and rotation matrix. For example, on OpenAI-ArXiv, STLQ++ uses two sets of 12 codebooks and a rotation matrix, while LSQ++ uses 17 codebooks and isolated IVF centroids. These additional shared parameters account for 18 MiB, largely explaining the 18.4 MiB storage gap at 152 bits. Nevertheless, the fixed overhead of codebooks and rotation matrix can be amortized over larger datasets with a matched $\beta_t$.

\subsubsection{Training and Encoding Time}
\begin{figure}[htbp]
  \centering
  \begin{minipage}[b]{1.0\linewidth}
  \subfloat[88 bits]{\includegraphics[width=0.49\linewidth]{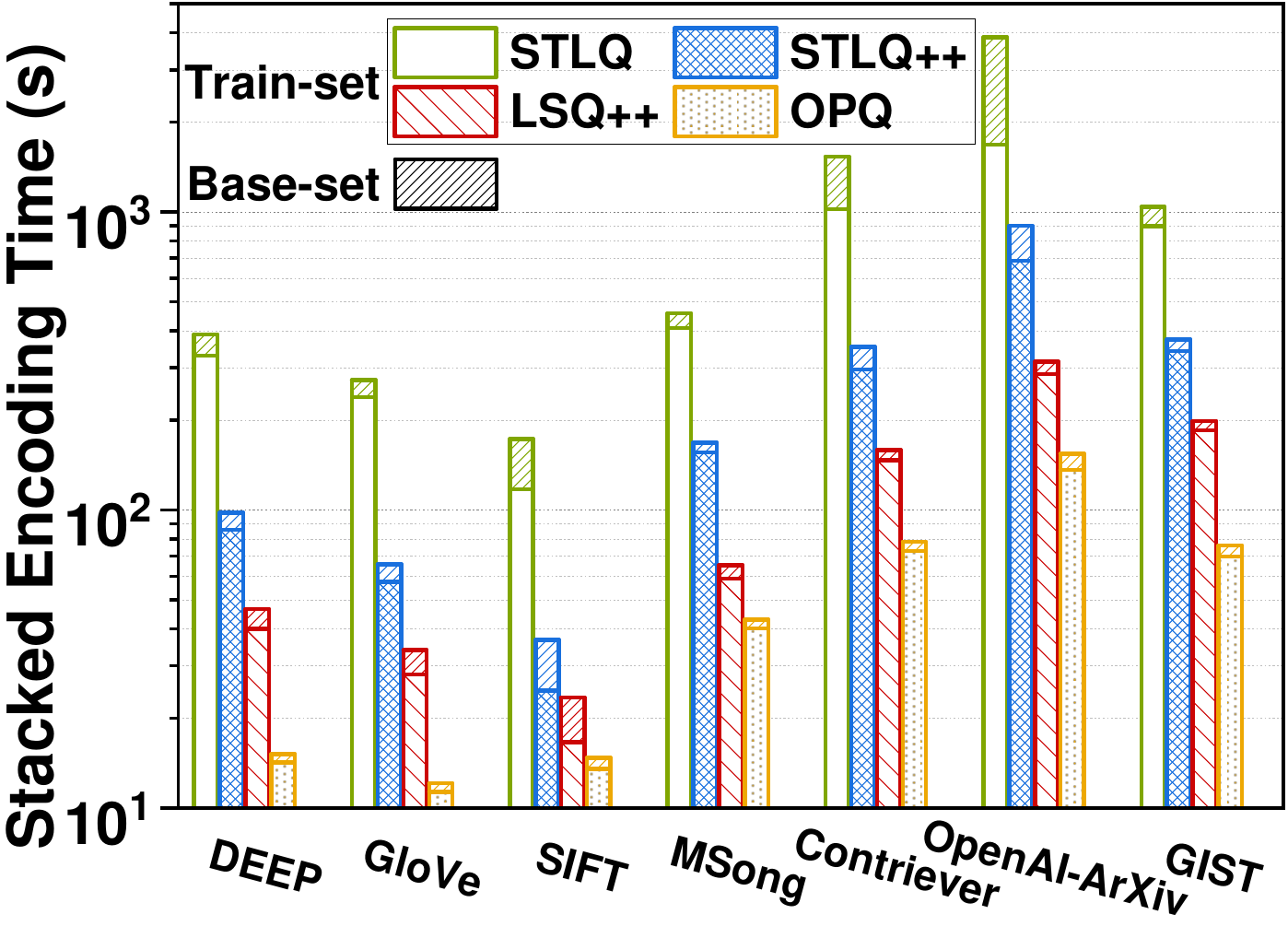}}
  \subfloat[152 bits]{\includegraphics[width=0.49\linewidth]{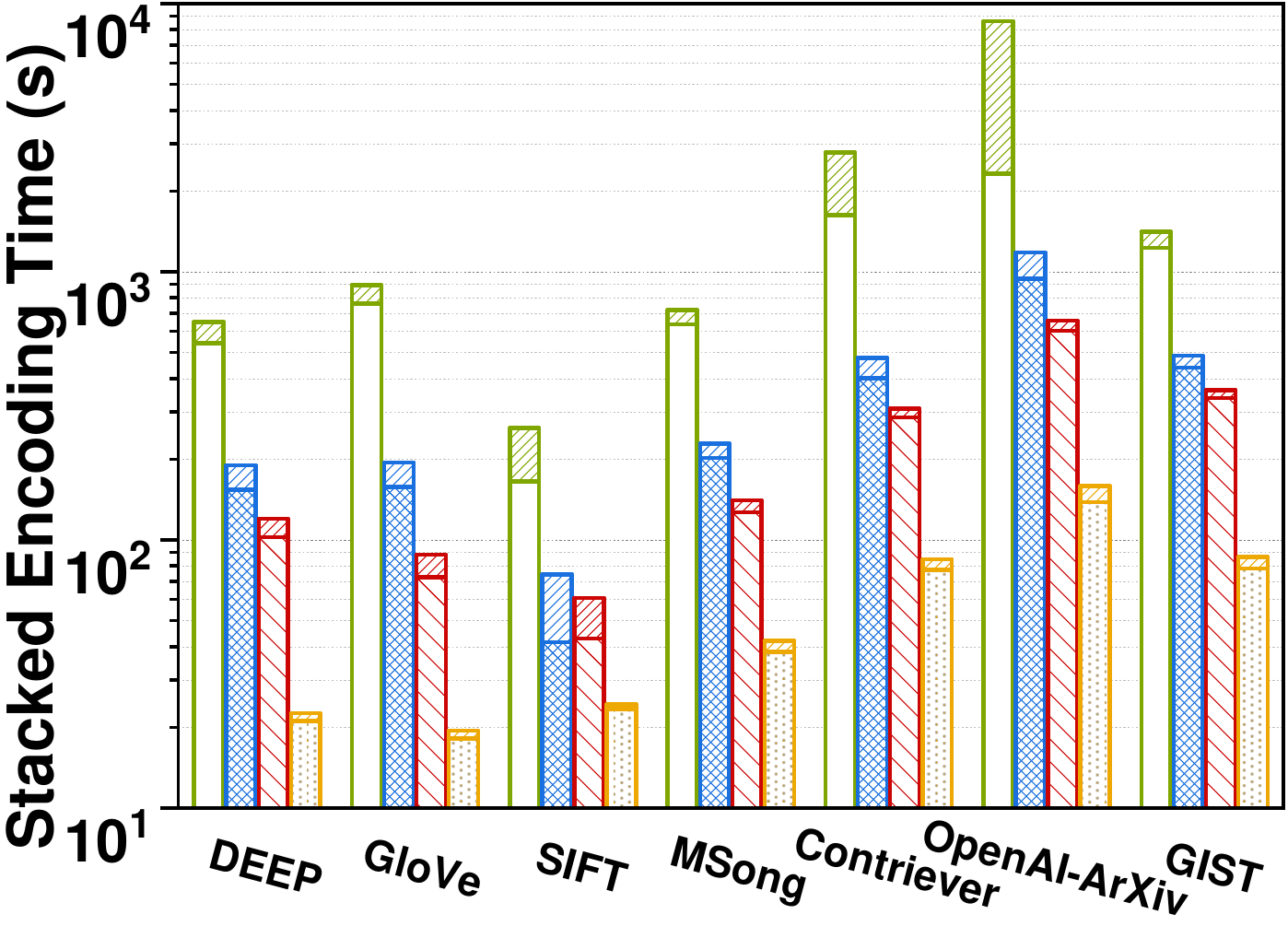}}
  \end{minipage}
  \caption{Building time (s) of million-scale datasets with base-set RSD(2).}
  \label{fig_time_cost}
\end{figure}

Fig.~\ref{fig_time_cost} compares the training and base-set encoding times on million-scale datasets under RSD(2). Compared to STLQ, STLQ++ speeds up encoding by 2.7--4.7x at 88 bits and 2.9--7.3x at 152 bits. Although LSQ++ remains 1.6--2.9x and 1.2--2.2x faster, respectively, STLQ++ has substantially narrowed the efficiency gap.

Table~\ref{tab_bigann_compare} further reports the encoding time and recall on BigANN. On this billion-scale base-set, STLQ++ with RSD(3) generally improves recall over RSD(2) at the cost of 14\% and 43\% longer encoding times under 96 and 160 bits, making RSD(2) the more practical choice. However, on million-scale datasets, RSD(3) remains feasible due to the lower absolute time cost. STLQ++ also substantially reduces encoding time compared with STLQ while improving recall. Finally, since calibration incurs negligible overhead for fitting scaling factors, the reported base-set encoding times remain unchanged.

For comparison, the deep method QINCo-L16 requires 284.88 hours of training on 8 Tesla V100 GPUs without IVF, with no reported base-set encoding time \cite{huijben2024residual} \cite{ICLR2025_d470d6e0}. Its released IVF1M-QINCo-L4 ($\beta_t=92$) and IVF1M-QINCo-L2 ($\beta_t=156$) achieve $(1\mathcal{R}1,1\mathcal{R}10,10\mathcal{R}10)$ of $(34.82,79.34,45.82)\%$ and $(58.58,95.20,66.80)\%$ with low QPS, respectively. 

\begin{table}[htbp]
\centering
\caption{Time ($h$) and max recall (\%) on BigANN. ($k'\mathcal{R}k$: top-$k'$ R@$k$; STLQ++($k$): base-set RSD($k$); C-STLQ++($k$): Calibrated version)}
\label{tab_bigann_compare}
\begin{tabular}{ll|ccccc}
\toprule
\textbf{bits}&\textbf{Method}&\textbf{Train} & \textbf{Base} &$1\mathcal{R}1$ & $1\mathcal{R}10$ & $10\mathcal{R}10$\\
\midrule
\multirow{7}{*}{96}
& OPQ   & 0.22 & 3.98 & 17.65 & 56.53 & 29.09\\
&LSQ++ & 0.56 & 1.80 & 20.57 & 60.32 & 31.63\\
&STLQ & 7.24 & 11.15 & 27.37 & 71.40 & 39.67\\
&STLQ++(2) & 1.76 & 3.10 & 28.43 & 72.35 & 40.41\\
&C-STLQ++(2) & 1.76 & 3.10 & 29.03 & \textbf{73.47} & 41.20\\
&STLQ++(3) & 1.76 & 3.53 & 28.95 & 71.97 & 40.63\\
&C-STLQ++(3) & 1.76 & 3.53 & \textbf{29.51} & 73.05 & \textbf{41.39}\\
\midrule
208 &RaBitQ & 0.10 & 0.32 & 24.87 & 67.18 & 36.29\\
\midrule
\multirow{7}{*}{160}
&OPQ & 0.22 & 4.42 & 36.89 & 84.29 & 48.92\\
&LSQ++ & 1.35 & 4.72 & 36.40 & 84.20 & 48.78\\
&STLQ & 10.59 & 18.46 & 46.95 & 91.29 & 58.70\\
&STLQ++(2) & 3.27 & 6.23 & 48.98 & 92.31 & 59.84\\
&C-STLQ++(2) & 3.27 & 6.23 & 49.30 & 92.75 & 60.50\\
&STLQ++(3) & 3.27 & 8.89 & 48.72 & 92.64 & 60.07\\
&C-STLQ++(3) & 3.27 & 8.89 & \textbf{49.57} & \textbf{93.10} & \textbf{60.68}\\
\bottomrule
\end{tabular}
\end{table}

\begin{figure*}[htbp]
\centering
\includegraphics[width=0.8\linewidth]{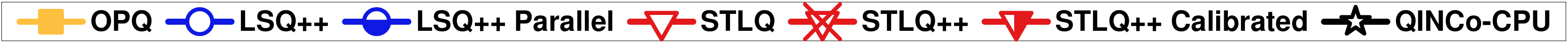}
\subfloat[DEEP 88 bits]{\includegraphics[width=0.25\linewidth]{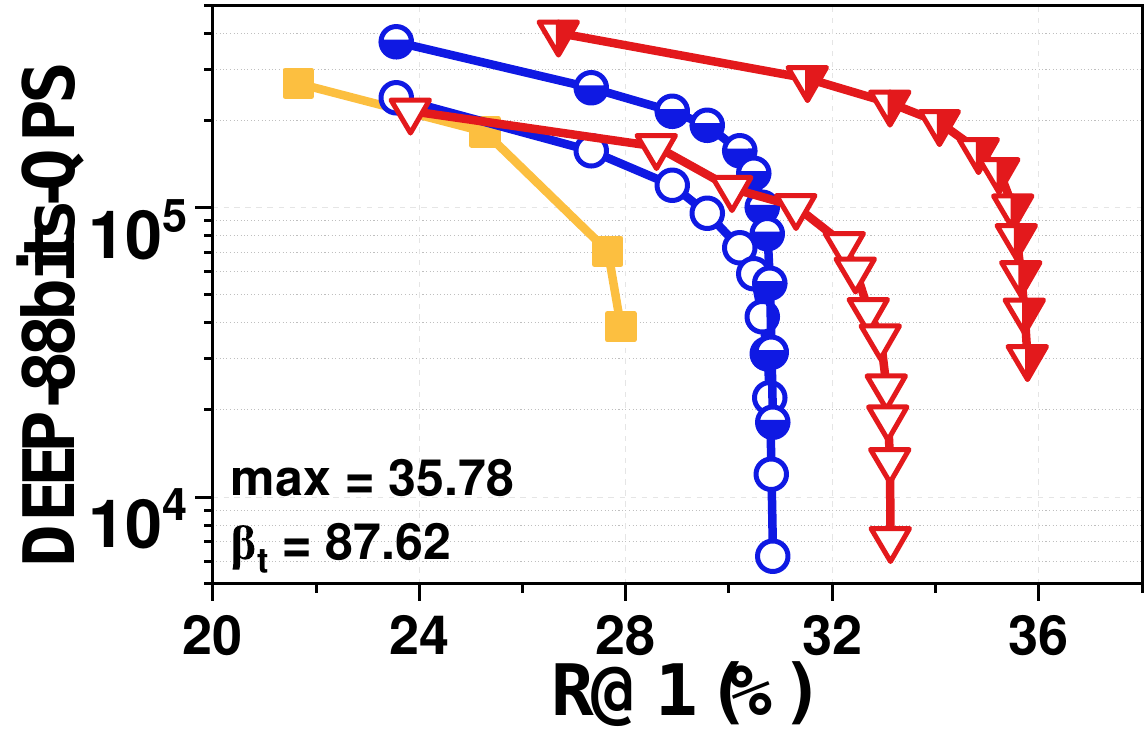}}
\subfloat[GloVe 88 bits]{\includegraphics[width=0.25\linewidth]{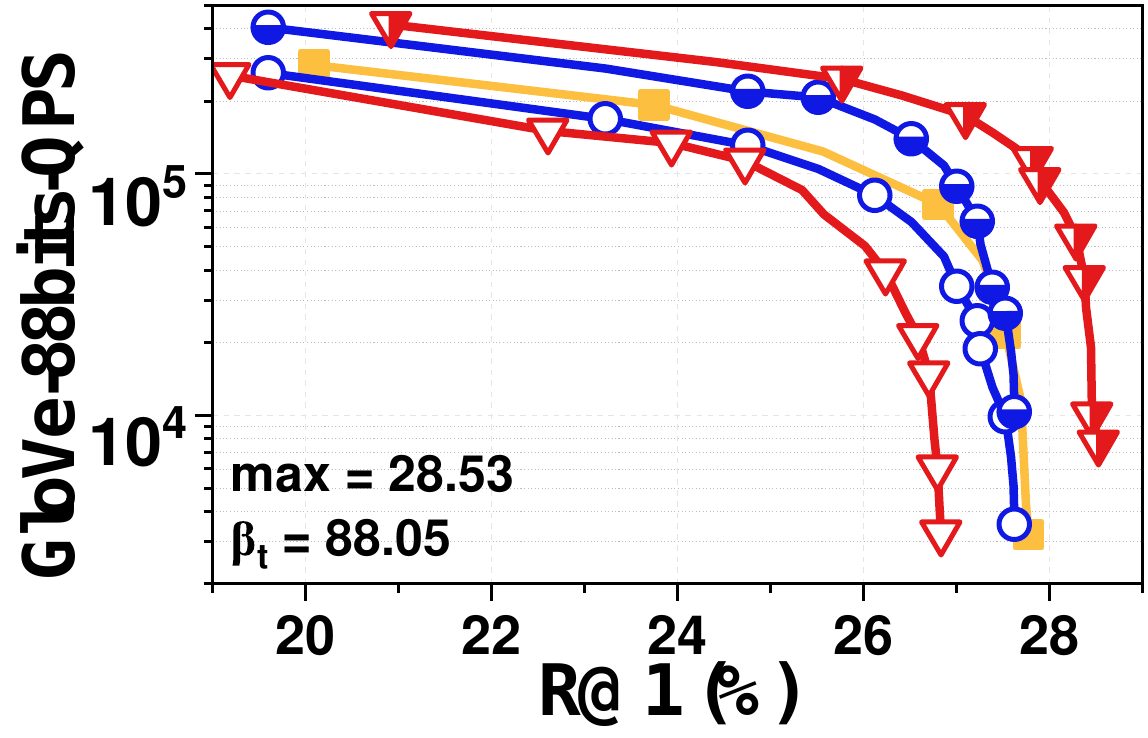}}
\subfloat[SIFT 88 bits]{\includegraphics[width=0.25\linewidth]{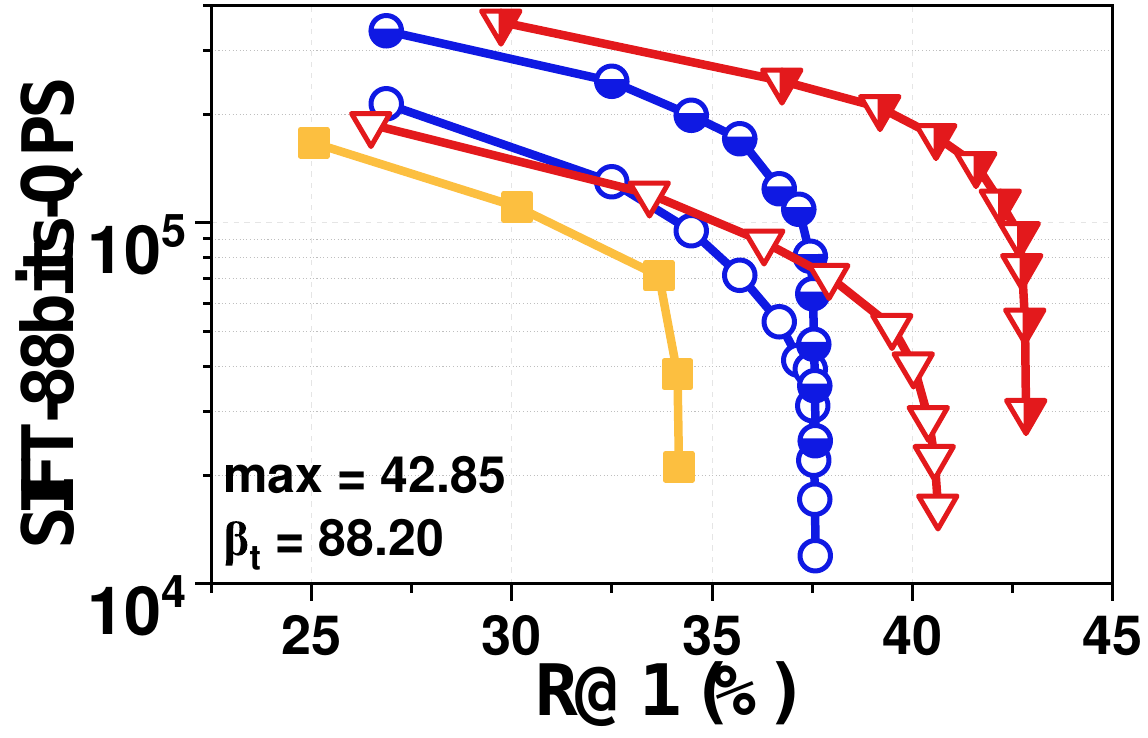}}
\subfloat[MSong 88 bits]{\includegraphics[width=0.25\linewidth]{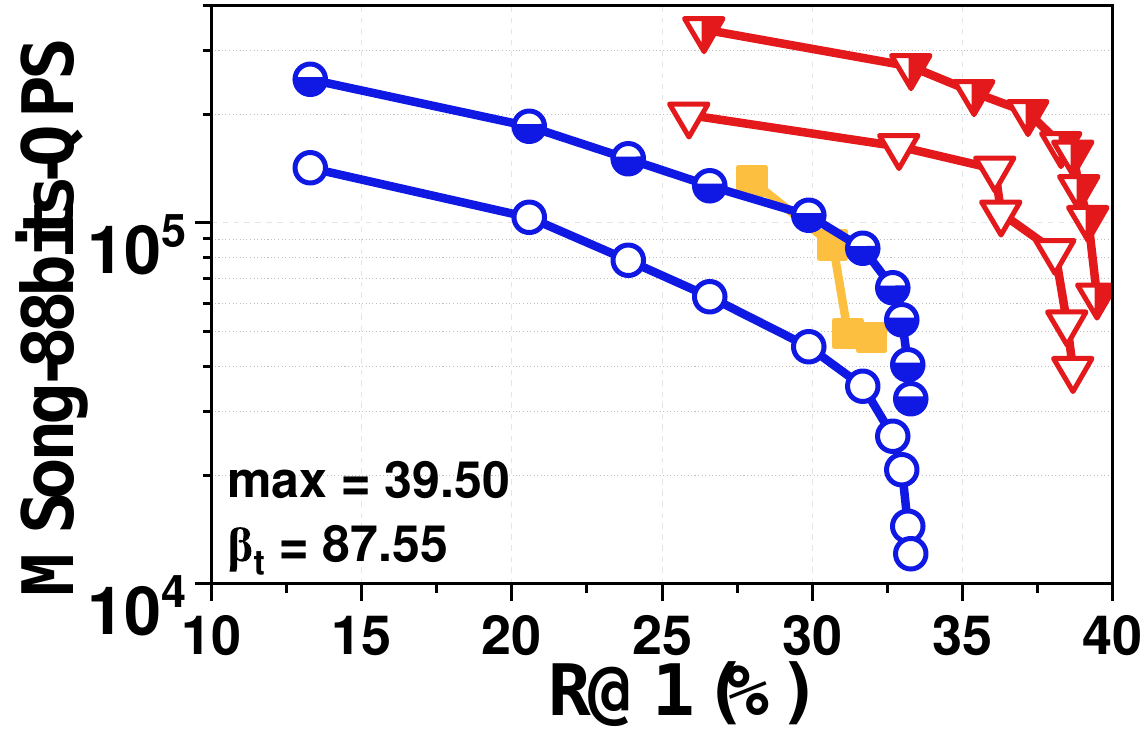}}
\\
\subfloat[Contriever 88 bits]{\includegraphics[width=0.25\linewidth]{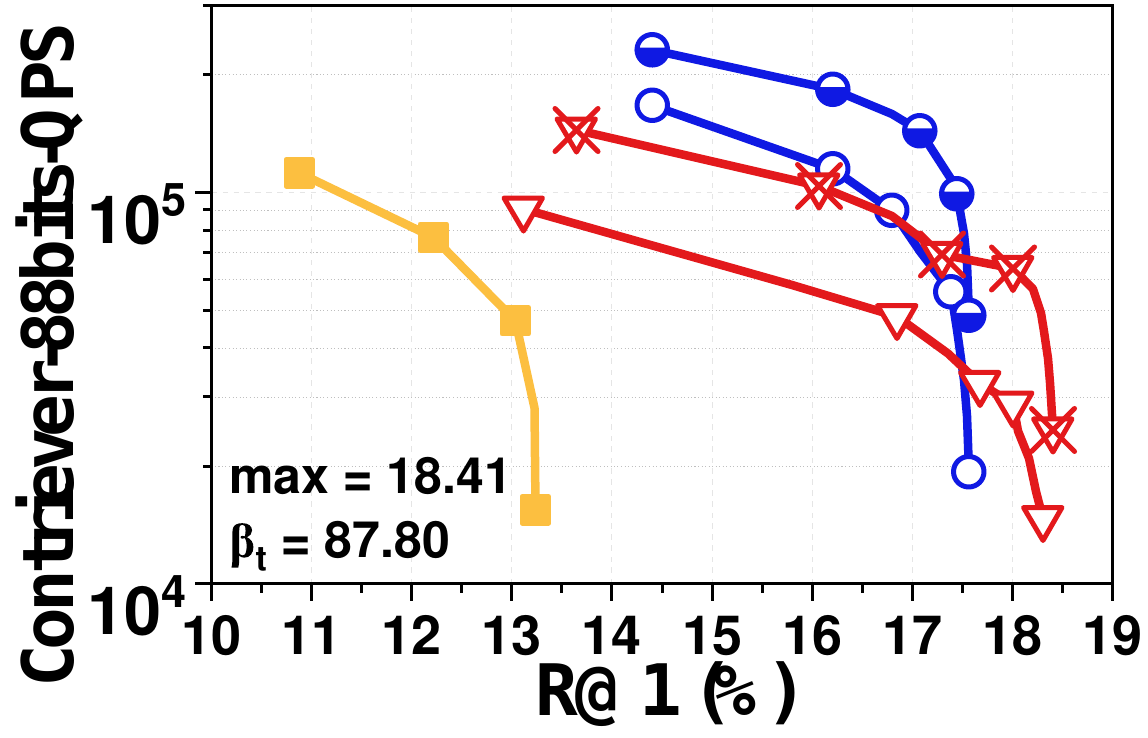}}
\subfloat[GIST 88 bits]{\includegraphics[width=0.25\linewidth]{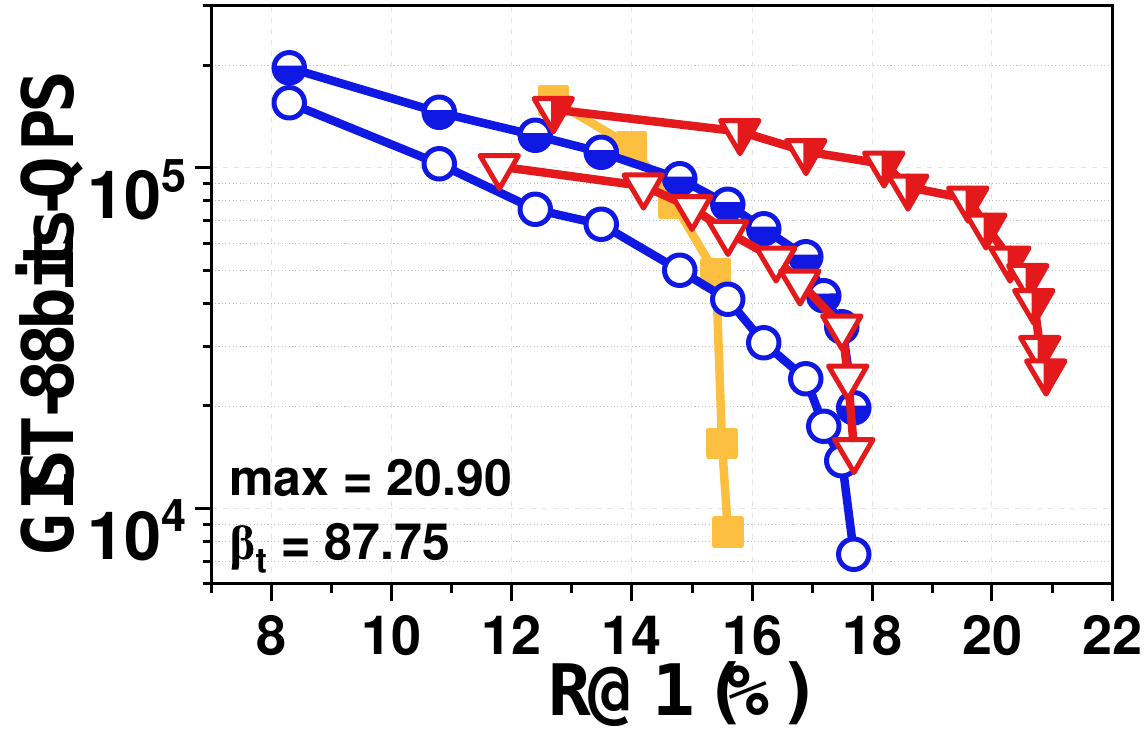}}
\subfloat[OpenAI-ArXiv 88 bits]{\includegraphics[width=0.25\linewidth]{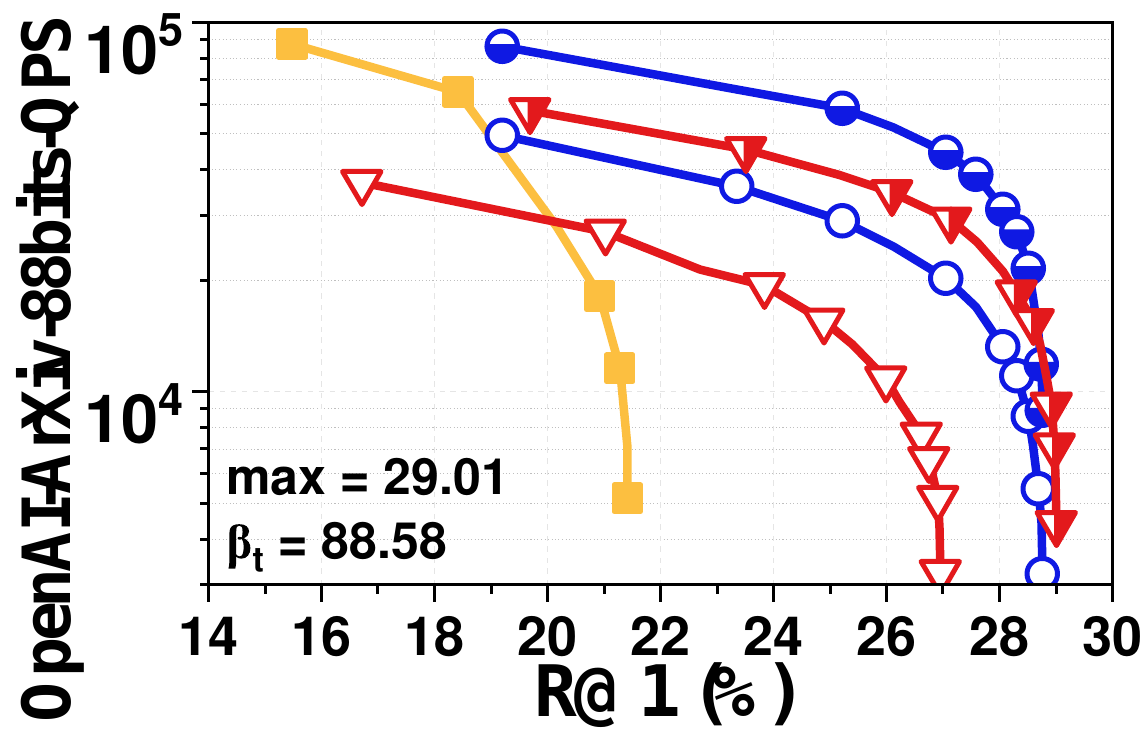}}
\subfloat[BigANN 96 bits]{\includegraphics[width=0.25\linewidth]{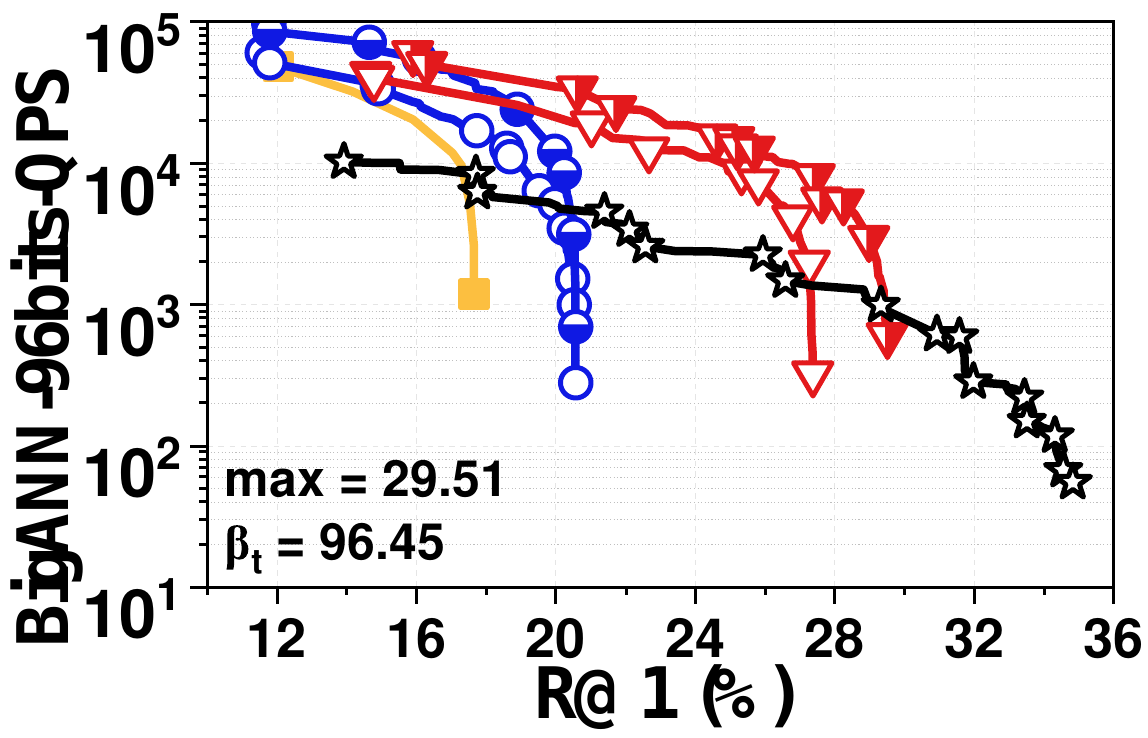}}
\\

\subfloat[DEEP 152 bits]{\includegraphics[width=0.25\linewidth]{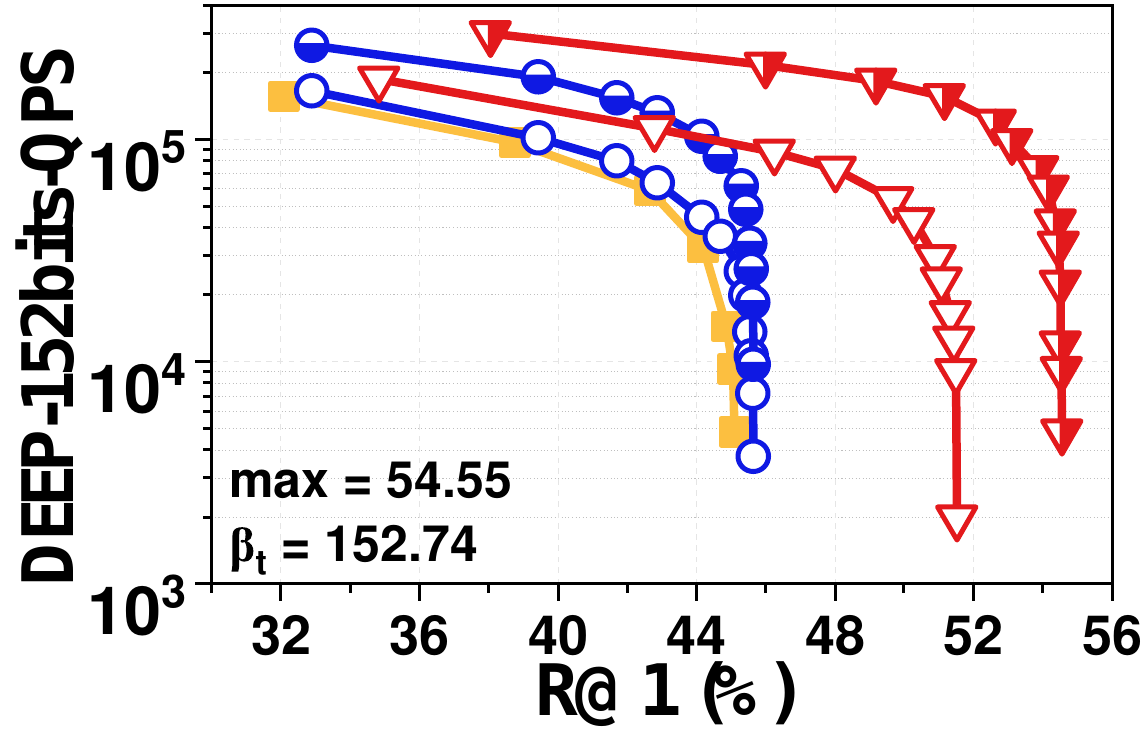}}
\subfloat[GloVe 152 bits]{\includegraphics[width=0.25\linewidth]{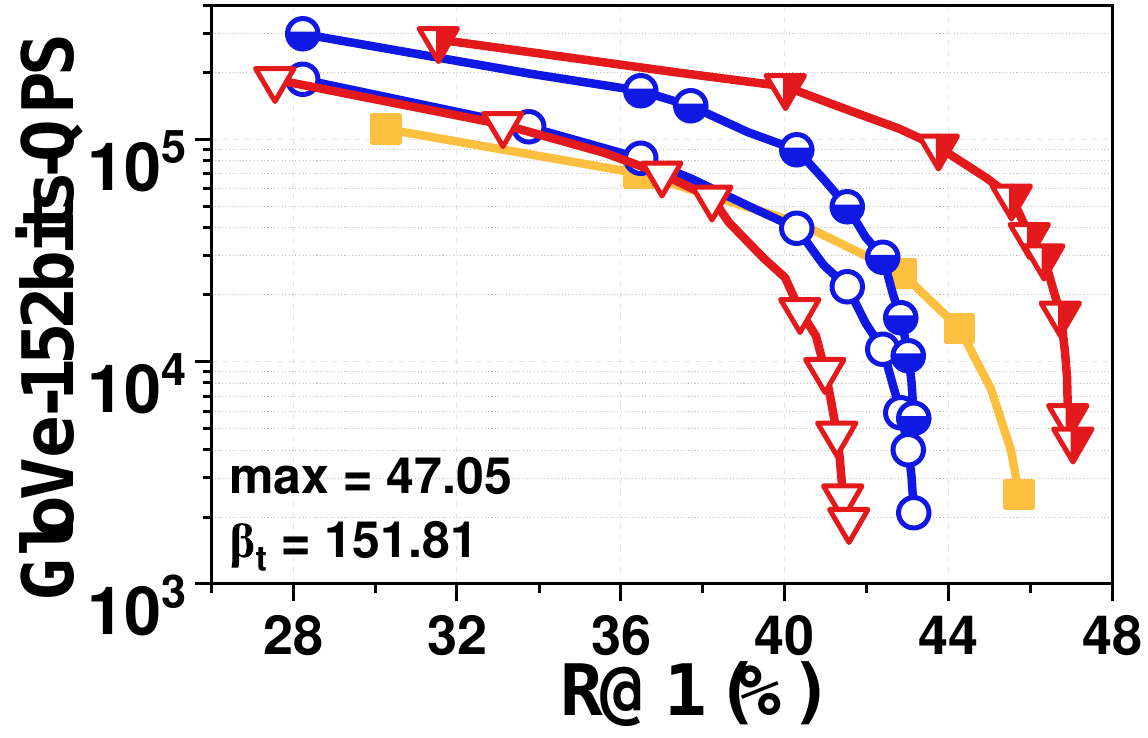}}
\subfloat[SIFT 152 bits]{\includegraphics[width=0.25\linewidth]{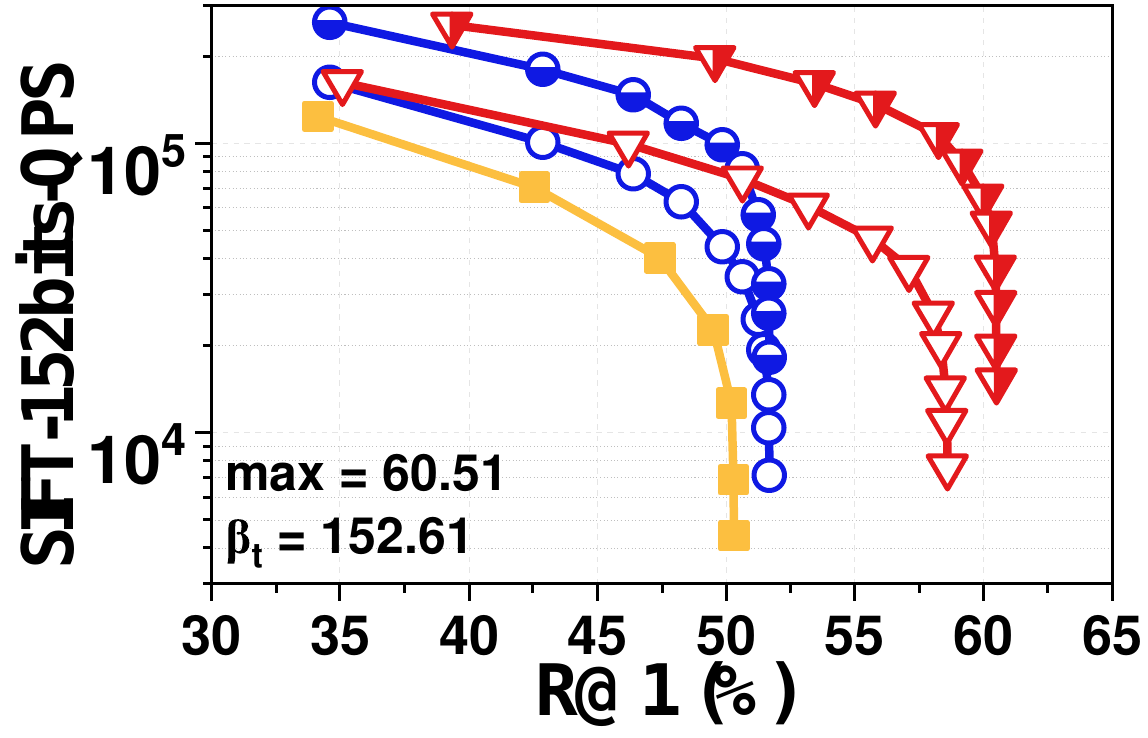}}
\subfloat[MSong 152 bits]{\includegraphics[width=0.25\linewidth]{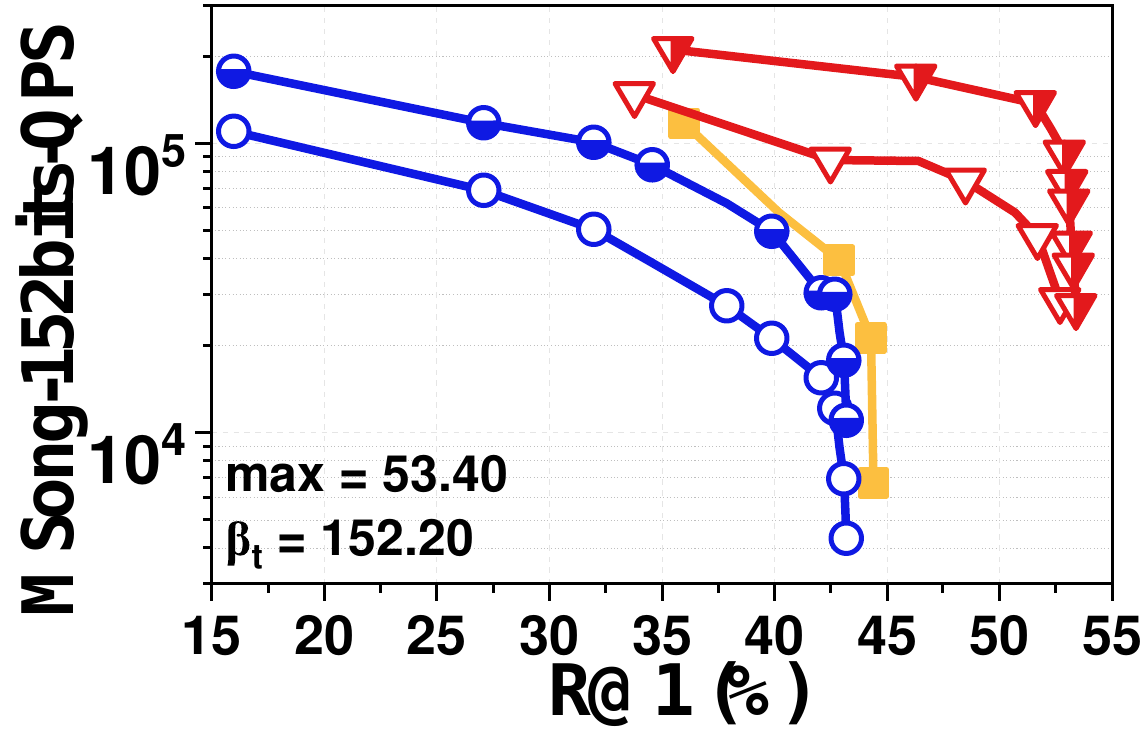}}
\\
\subfloat[Contriever 152 bits]{\includegraphics[width=0.25\linewidth]{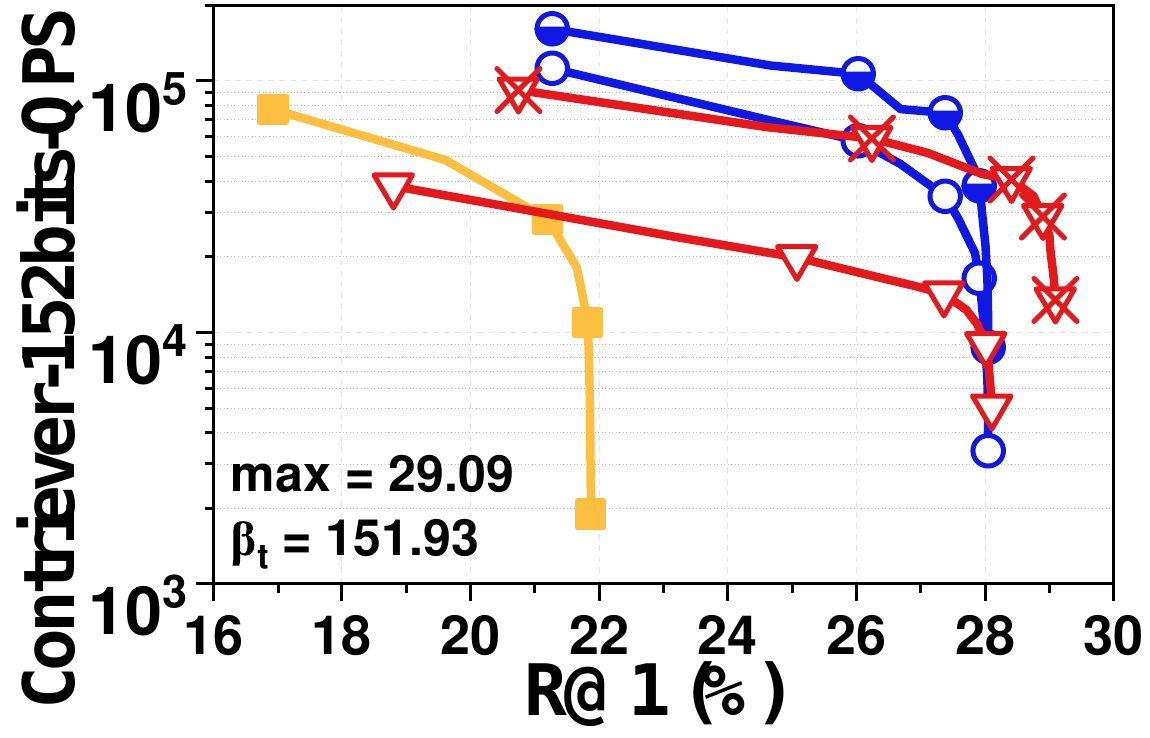}}
\subfloat[GIST 152 bits]{\includegraphics[width=0.25\linewidth]{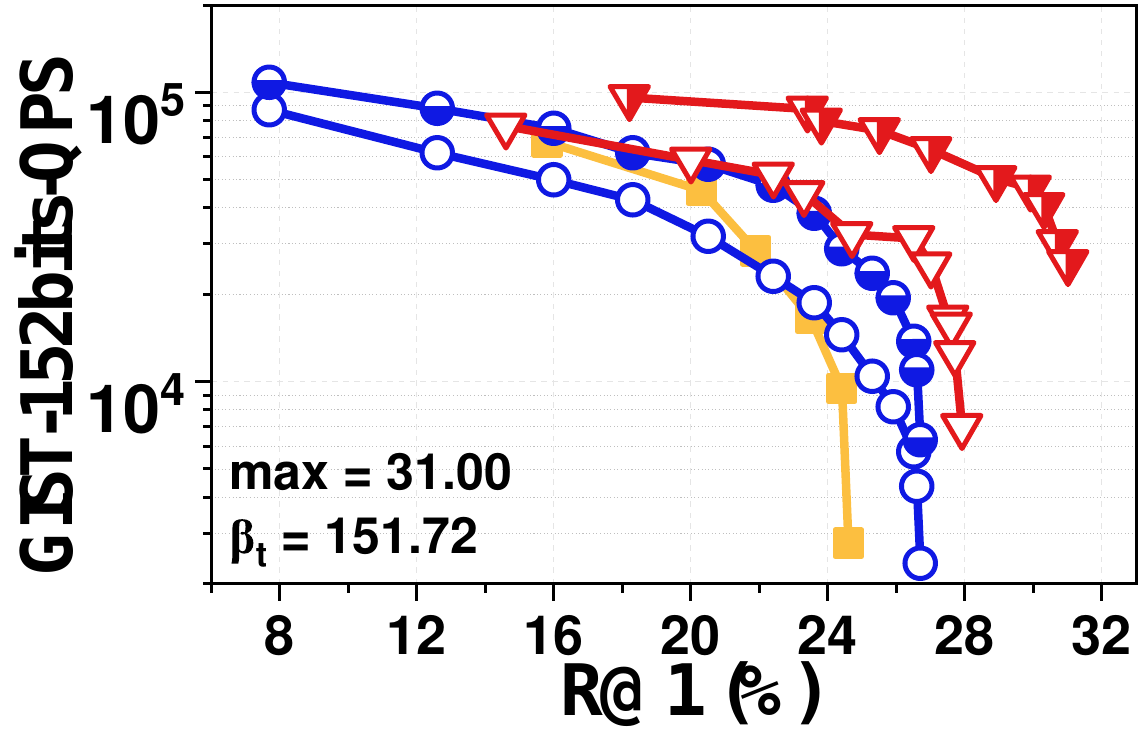}}
\subfloat[OpenAI-ArXiv 152 bits]{\includegraphics[width=0.25\linewidth]{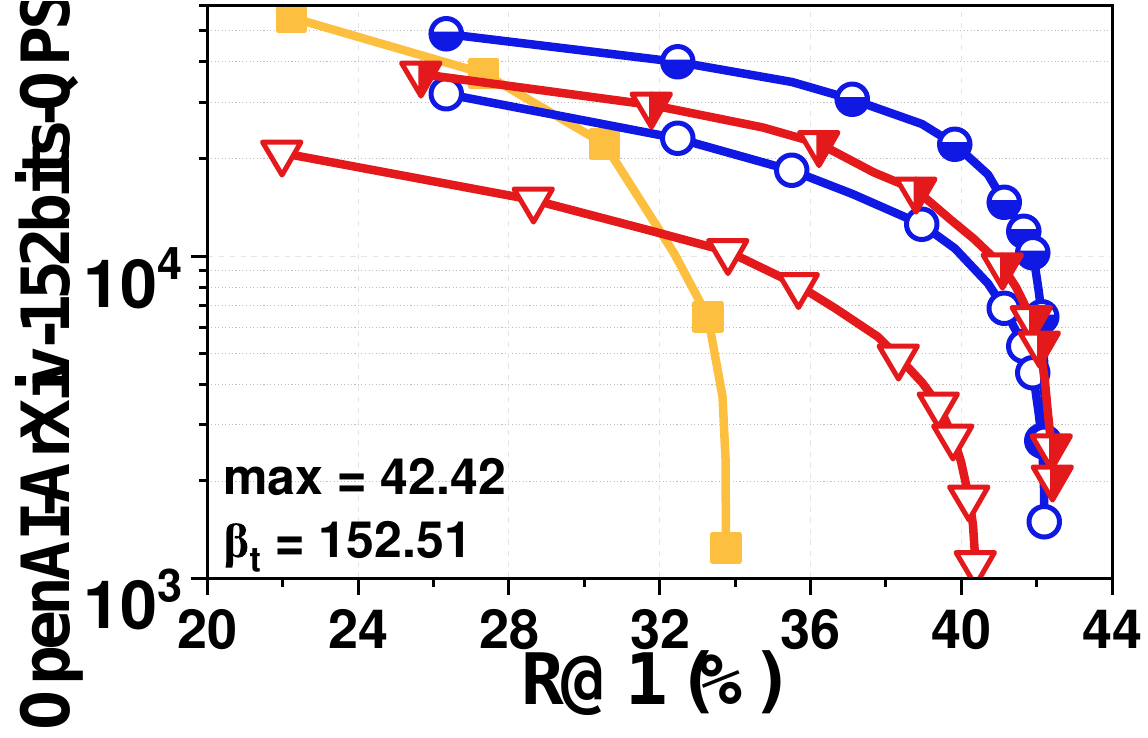}}
\subfloat[BigANN 160 bits]{\includegraphics[width=0.25\linewidth]{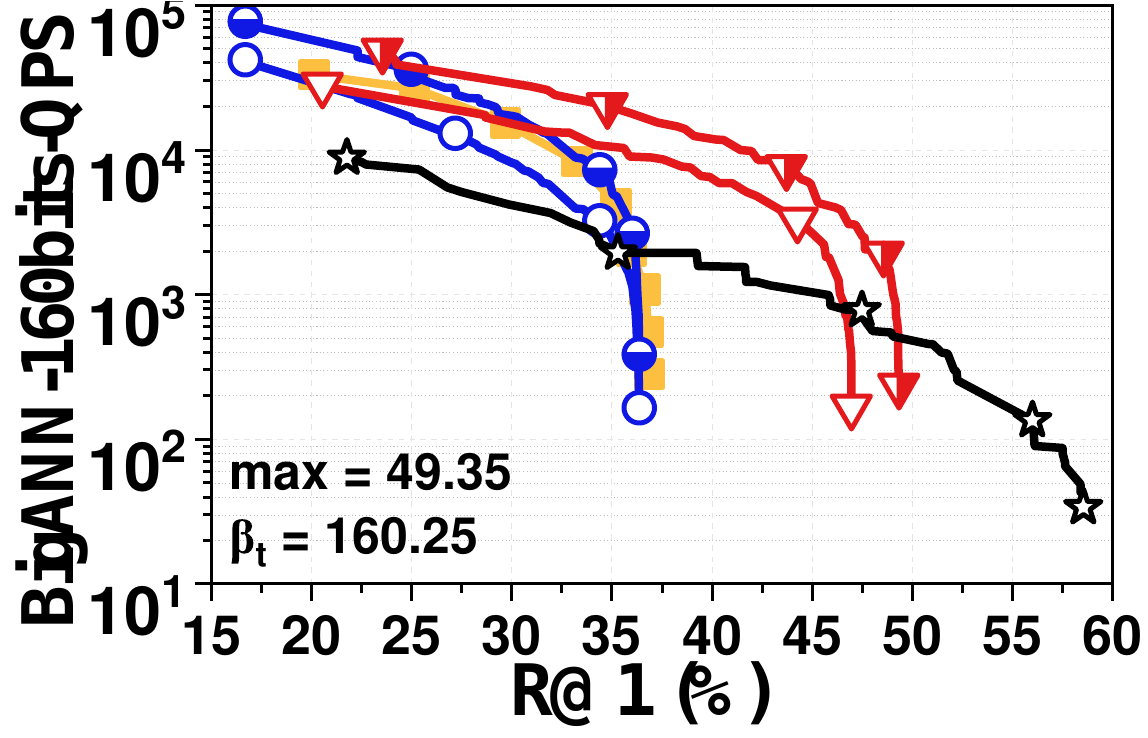}}

\caption{R@1-QPS curves under 32 CPU threads. The exact $\beta_t$ and max R@1 of STLQ++ are marked. For clarity, only a subset of curve markers are shown.}
\label{fig_recall_qps}
\end{figure*}

\subsection{Retrieval Performance}
\subsubsection{Recall-QPS Trade-off}
\label{lab_recall_qps}
Fig.~\ref{fig_recall_qps} illustrates the top-1 R@1-QPS curves using 32 CPU threads and two rates, where Contriever uses uncalibrated STLQ++ for higher recall. STLQ++ substantially improves both recall and QPS over STLQ. It remains competitive with our parallel implementation of LSQ++ on most datasets, and generally achieves a higher maximum recall. On BigANN, the deep baseline QINCo reaches a higher maximum recall, but at the cost of considerably lower QPS. Table~\ref{tab_query_time_breakdown} shows the query time breakdown for STLQ++ and LSQ++ at similar recall. STLQ++ achieves this with fewer probes, indicating higher quantization accuracy.
\begin{table}[!htb]
    \centering
    \caption{Average time breakdown ($/\mu s$) per query with 32 CPU threads on BigANN at 160 bits. STLQ++ uses 3 probes, LSQ++ uses 20}
    \label{tab_query_time_breakdown}
    \begin{tabular}{lcc|cccc}
    \toprule
    & \textbf{R@1}  & \textbf{QPS} 
    & \textbf{Route} & \textbf{Build LUT} & \textbf{Scan} & \textbf{Top-}$k$\\
    \midrule
    LSQ++
    &34.34 &7081 & 8.08 & 2.15  & 119.04  & 11.97\\
    STLQ++
    &34.79 &19684 & 2.62 & 0.97  & 41.32  & 5.90 \\
    \bottomrule
    \end{tabular}
\end{table}

\begin{figure}[htbp]
\centering
\subfloat[Contriever R@1]{\includegraphics[width=0.49\linewidth]{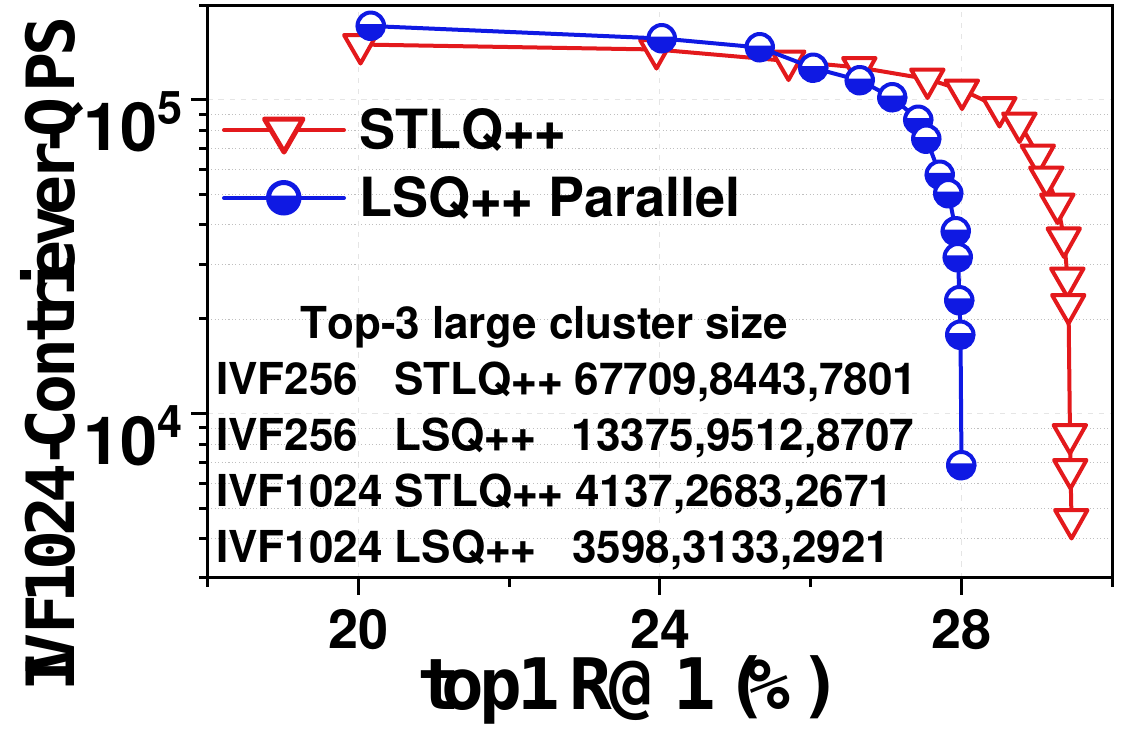}}
\subfloat[OpenAI-ArXiv R@1]{\includegraphics[width=0.49\linewidth]{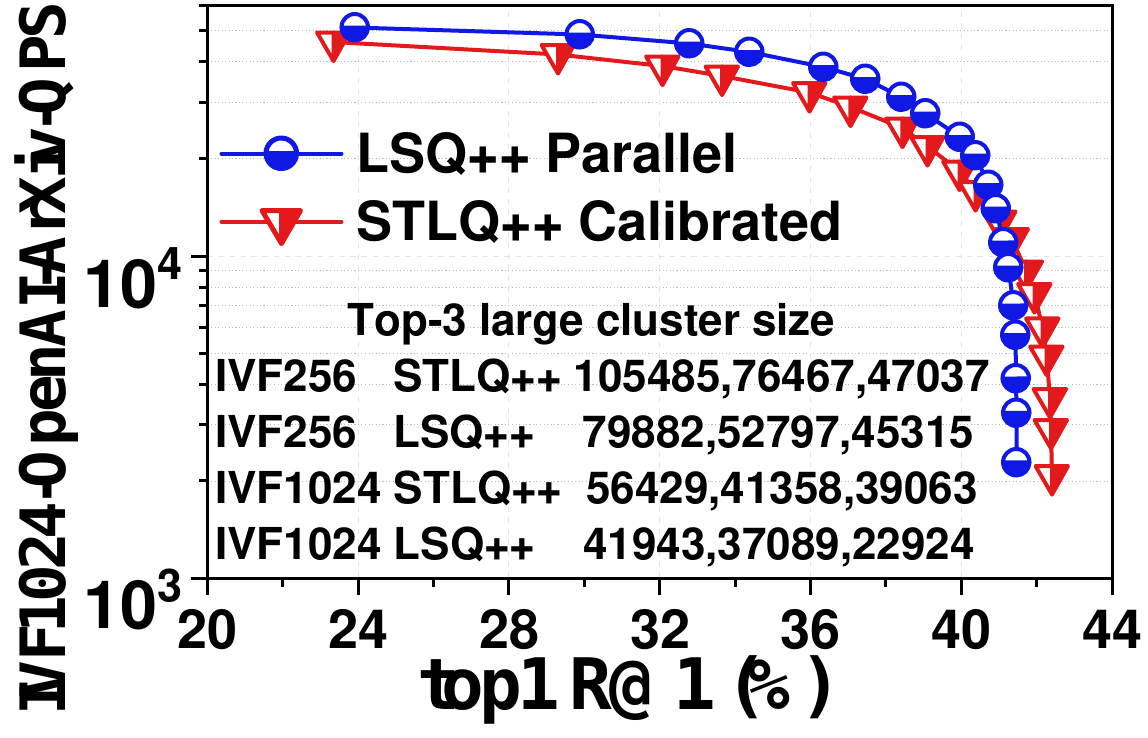}}
\caption{IVF1024 results on high rate of Contriever and OpenAI-ArXiv.}
\label{fig_ivf1024_contriever_openai}
\end{figure}

On Contriever and OpenAI-ArXiv, STLQ++ exhibits lower QPS at small probes due to highly imbalanced IVF cluster sizes. With 256 IVF clusters, the largest STLQ++ clusters contain 67,709 and 105,485 vectors, respectively, compared with 13,375 and 79,882 in LSQ++. As shown in Fig.~\ref{fig_ivf1024_contriever_openai}, increasing the IVF size to 1024 largely alleviates this imbalance (STLQ++: 4,137 and 56,429; LSQ++: 3,598 and 41,943).

Overall, STLQ++ is more effective on $\ell_2$ datasets than on angular ones. Table~\ref{tab_recon_angle_gain} reports the angular gaps between 256 IVF clusters (mean $\theta_{inter}-\theta_{intra}$ over random vector pairs), where angular datasets generally exhibit weaker separation. This suggests that the linkage prior becomes less reliable for the more dispersed high-dimensional angular datasets, even with the virtual-relay topology dedicated for this situation.

\subsubsection{LOUDS, Dimension-Wise, and Deep Baselines}
\label{lab_more_baselines}
\begin{figure}[htbp]
\centering
\includegraphics[width=0.99\linewidth]{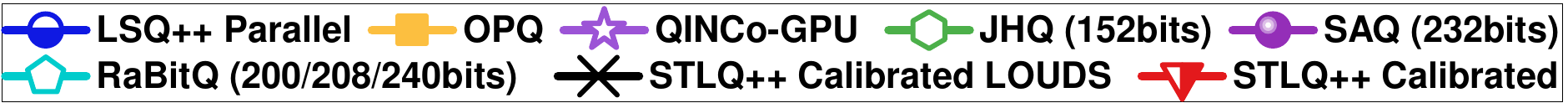}\\
\subfloat[SIFT R@1]{\includegraphics[width=0.33\linewidth]{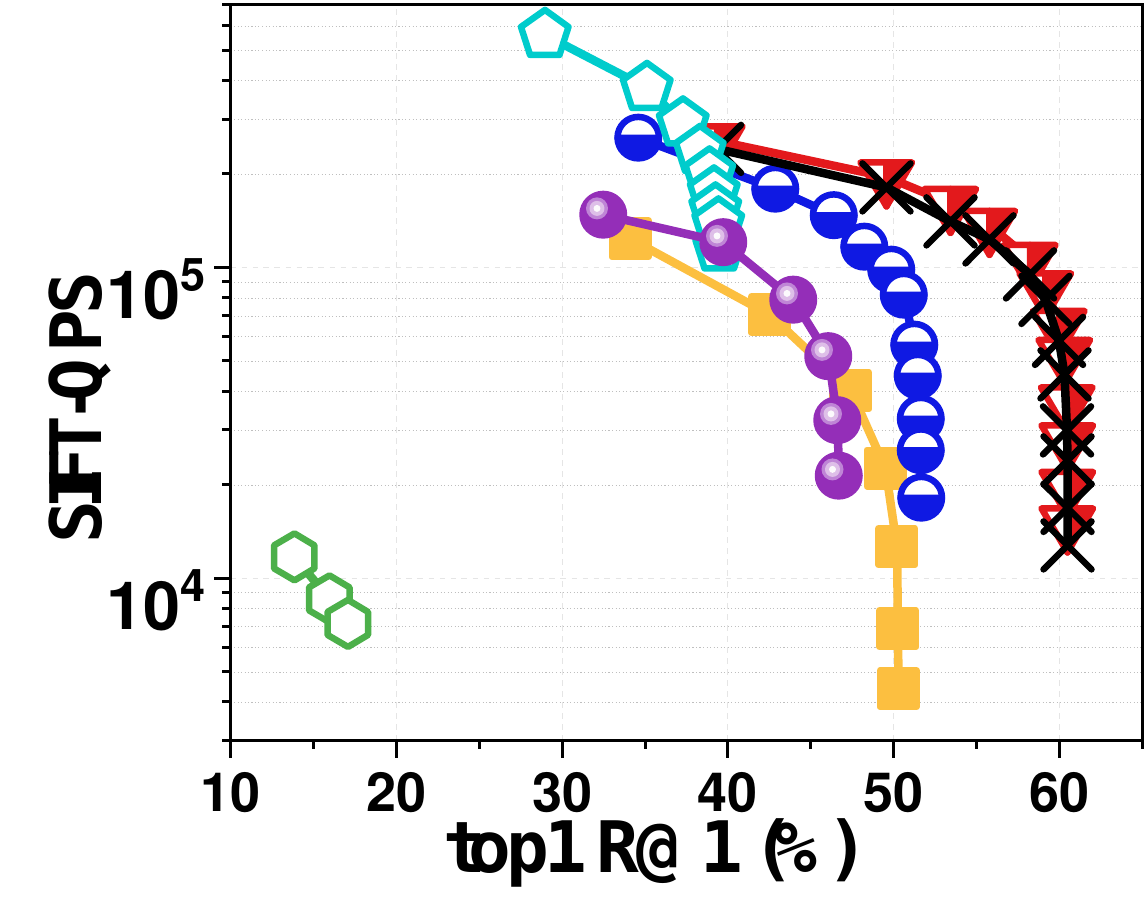}}
\subfloat[DEEP R@1]{\includegraphics[width=0.33\linewidth]{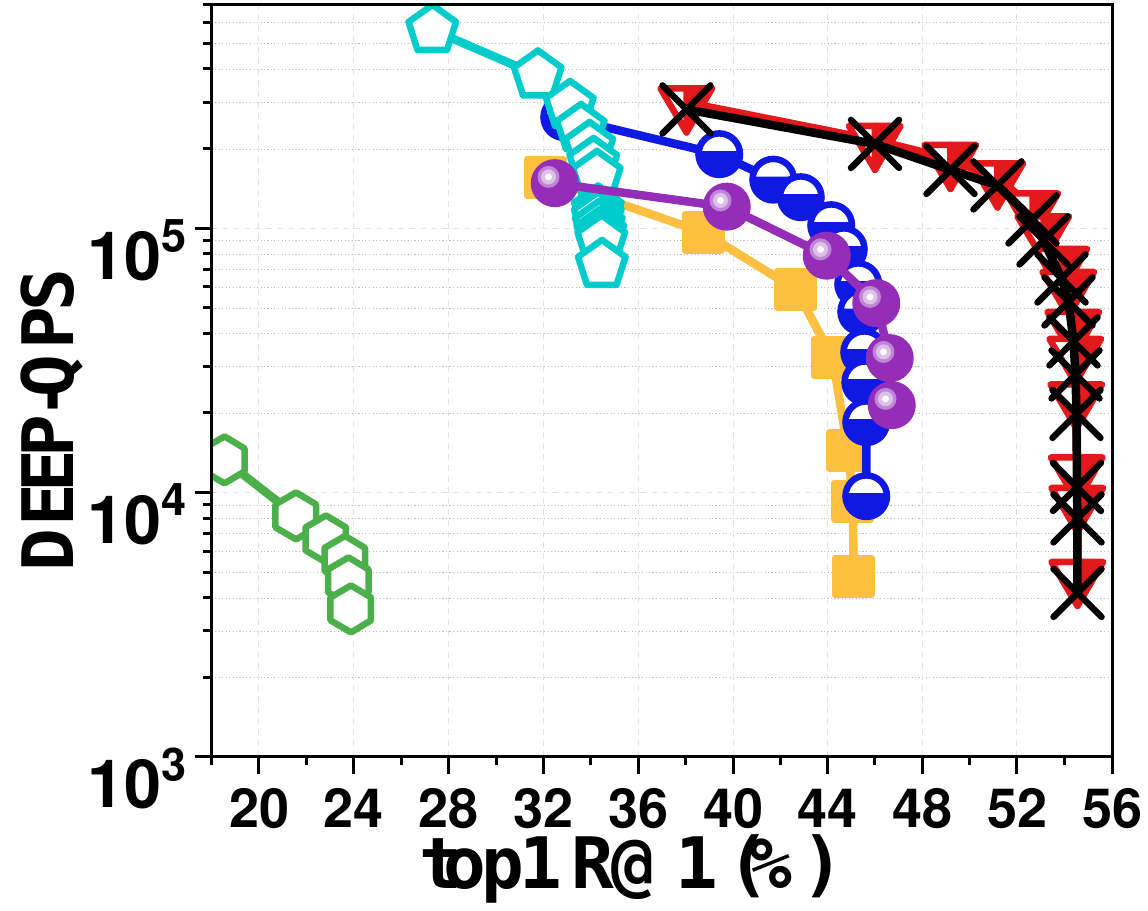}}
\subfloat[GloVe R@1]{\includegraphics[width=0.33\linewidth]{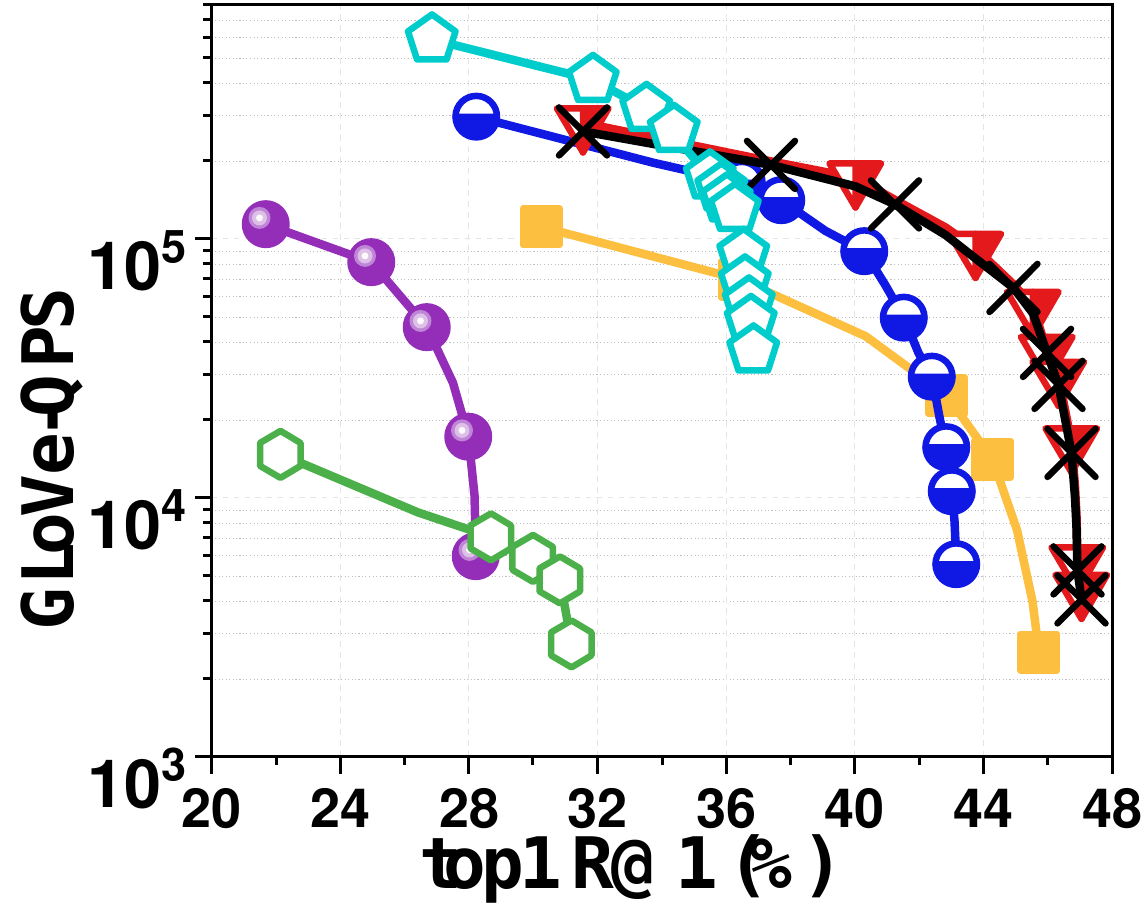}}
\\
\subfloat[BigANN R@1]{\includegraphics[width=0.33\linewidth]{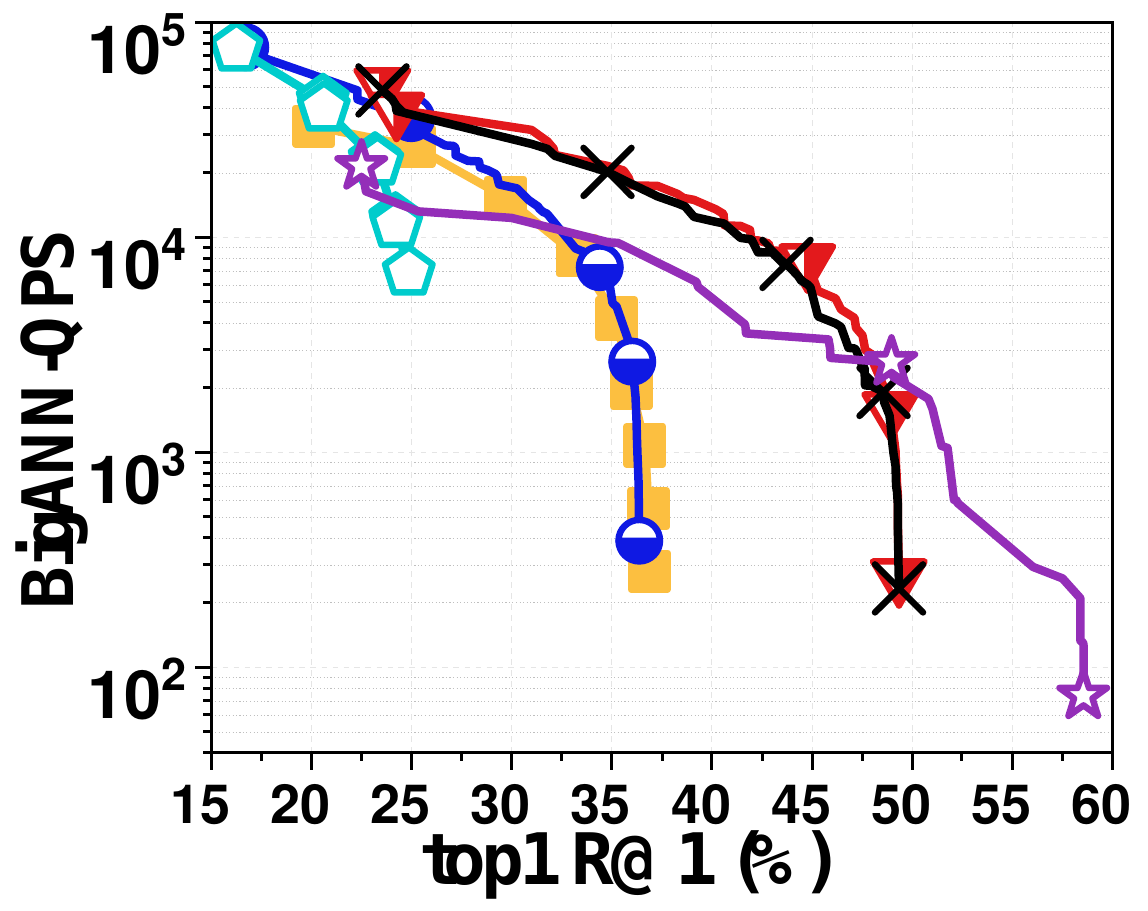}}
\subfloat[Reranked R@1]{\includegraphics[width=0.33\linewidth]{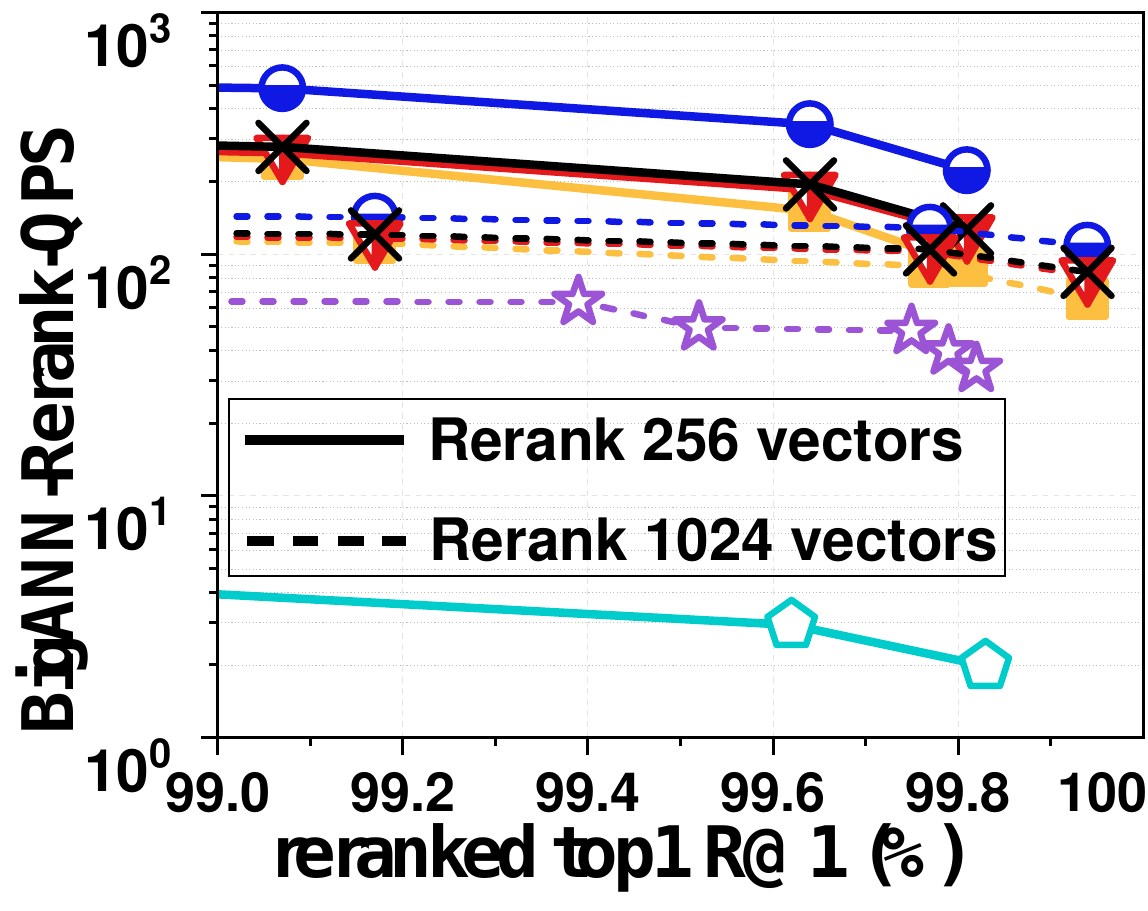}}
\subfloat[Reranked $100\mathcal{R}100$]{\includegraphics[width=0.33\linewidth]{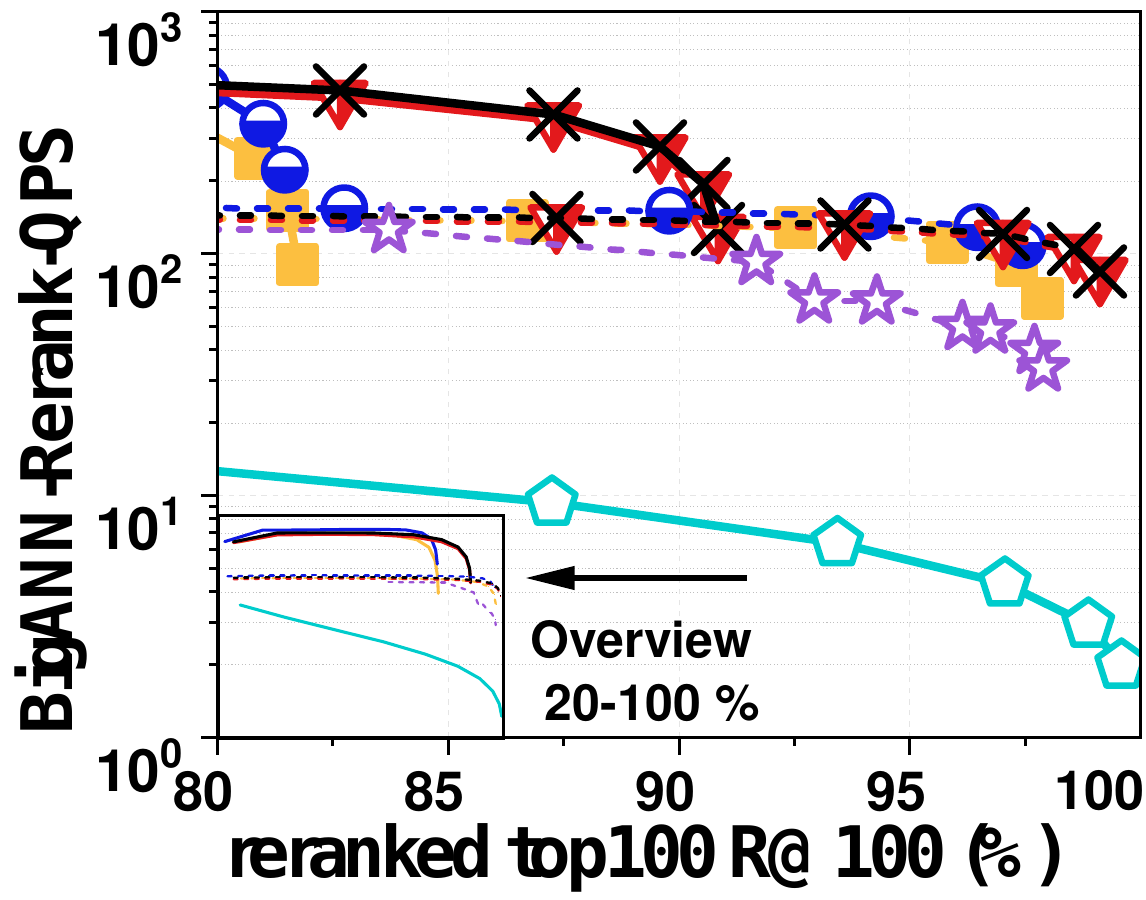}}
\caption{Comparison with dimension-wise methods and LOUDS scanning in STLQ++ under 32 threads. (e) and (f) are reranked results on BigANN.}
\label{fig_louds_dimension_wise}
\end{figure}

The directed forest in STLQ++ is compressed into LOUDS, which can be traversed directly without materializing parent arrays. Under 32 CPU threads, Figs.~\ref{fig_louds_dimension_wise} (a)--(d) compare STLQ++ using LOUDS scanning against its materialized version and dimension-wise methods without reranking. LOUDS scanning preserves similar recall-QPS curves while reducing parent IDs memory from 4 or 8 bytes to 2 bits, which benefits large-scale datasets. Moreover, STLQ++ requires only about 152 bits on million-scale datasets and 160 bits on BigANN, achieving higher recall than RaBitQ (200/208 bits), SAQ (232 bits), and JHQ (152 bits) at competitive QPS.

Figs.~\ref{fig_louds_dimension_wise} (e) and (f) evaluate reranking on BigANN under 44 GiB memory budget, Linux \texttt{O\_DIRECT}, Least Recently Used (LRU) strategy, and a 512 GB SSD (Plextor PX-512M9PeY). We test 256 and 1024 reranking vectors on shallow MCQ methods at 160 bits, while RaBitQ uses its native adaptive reranking at 240 bits. With 256 reranking vectors at around 99\% R@1, STLQ++ LOUDS, LSQ++, and OPQ require ($128,256,256$) probes to achieve QPS of ($277, 345, 248$), mean latencies of ($61.11, 65.99, 87.48$) ms, and p99 latencies of ($136.39, 115.19, 147.07$) ms, respectively. Saving 2.08 GiB memory of parent IDs also allows LOUDS scanning to outperform the materialized version. However, decompressing coefficients from Huffman coding makes STLQ++ consume more memory than LSQ++ (24.56 vs. 21.71 GiB), leaving a smaller LRU cache (19.44 vs. 22.29 GiB), and a lower page-hit rate (47.33\% vs. 58.34\%). RaBitQ is much slower because it reranks around 30k vectors for each query. Nevertheless, more recent RaBitQ-SSD \cite{xu2026rabitqssdsplitcodespipelined} alleviates this I/O bottleneck by using an asynchronous search pipeline and reducing I/O.

We further evaluate GPU-accelerated QINCo in Figs.~\ref{fig_louds_dimension_wise} (d)--(f) at 156 bits. Although QINCo achieves higher R@1 without reranking, it requires larger candidate sets to preserve true neighbors, incurring substantial neural decoding overhead. Consequently, its reranked recall saturates near LSQ++ and below STLQ++, with lower QPS at high recall.

For $100\mathcal{R}100$, STLQ++ benefits from its accurate candidate selection, achieving 98.55\% recall at 105 QPS, whereas LSQ++ and OPQ fail to reach 98\% within the tested budgets. Overall, STLQ++ targets efficient and accurate IVF retrieval, where its representation quality is especially beneficial for candidate pruning under constrained reranking budgets.

\begin{table}[htbp]
\centering
\caption{IVF256 cluster angular gaps ($\theta^\circ$), reconstruction angular errors ($\Delta \theta^\circ$), and R@1 calibration gains ($\Delta R\%$) on best RSD(2) result. The two middle rows: 88 bits; Bottom rows: 152 bits}
\label{tab_recon_angle_gain}
\begin{tabular}{@{}lccccccc@{}}
\toprule
& \multicolumn{4}{c}{\textbf{$\ell_2$ Datasets}}
& \multicolumn{3}{c}{\textbf{Angular Datasets}} \\
\cmidrule(lr){2-5}\cmidrule(lr){6-8}
& SIFT & DEEP & MSong & GIST
& GloVe & Con$\ldots$ & Open$\ldots$ \\
\midrule
$\theta$
& 25.21 & 24.04 & 14.96 & 6.89 &
11.03 & 4.52 & 6.15 \\
\midrule
$\Delta \theta$
& 12.79 & 21.62 & 8.03 & 16.97
& 32.39 & \textbf{48.18} & 18.01 \\
$\Delta R$
& +0.31 & +1.48 & -1.00 & +2.10
& +1.24 & \textbf{-2.87} & +1.02 \\
\midrule
$\Delta \theta$
& 9.44 & 15.69 & 6.56 & 14.65
& 22.30 & \textbf{43.11} & 15.65 \\
$\Delta R$
& +0.35 & +1.27 & +0.30 & +1.00
& +4.18 & \textbf{-2.29} & +1.39 \\
\bottomrule
\end{tabular}
\end{table}

\subsubsection{Recall Sensitivity}
\begin{figure}[htbp]
\centering
\subfloat[88 bits top-1 R@1]{\includegraphics[width=0.98\linewidth]{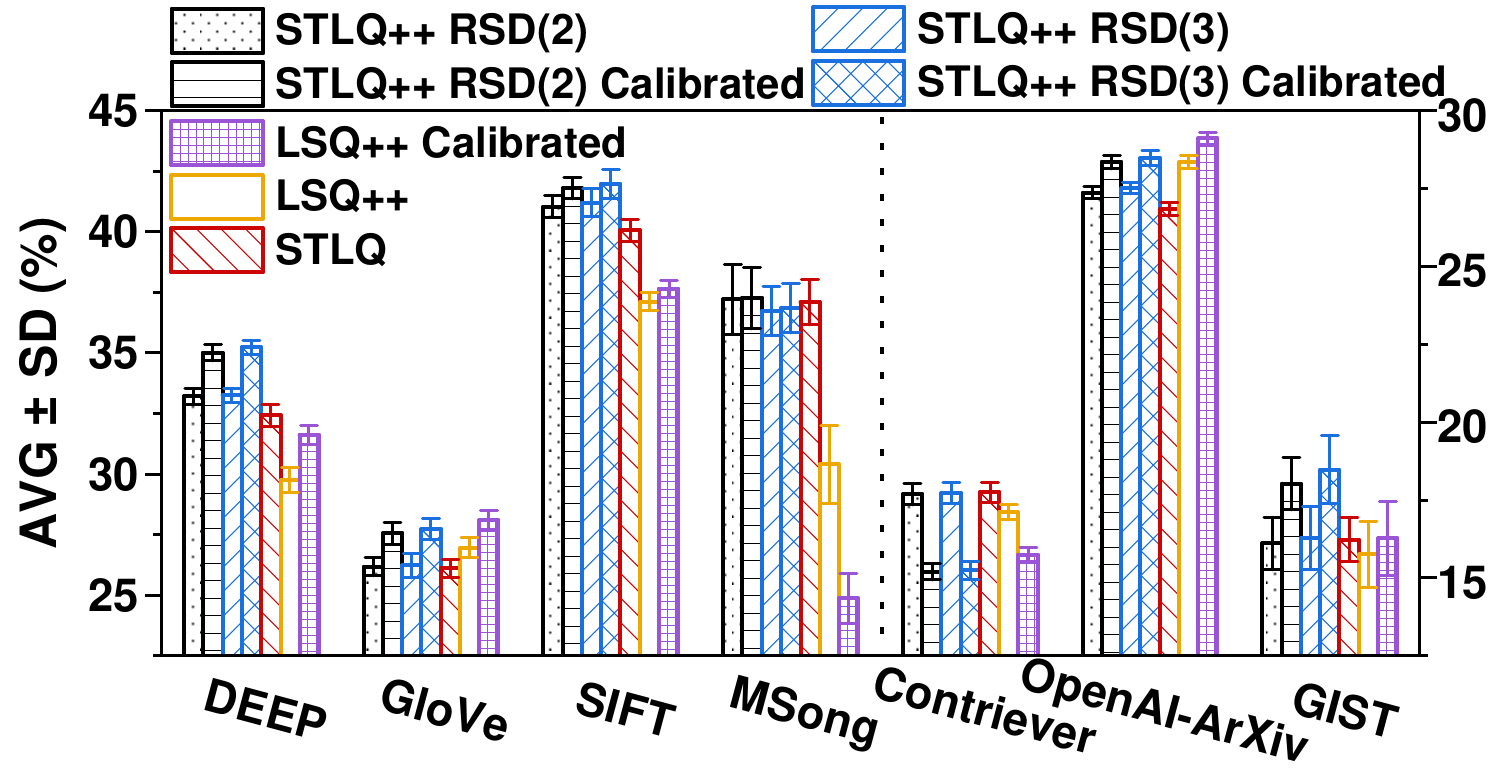}}\\
\subfloat[88 bits top-1 R@10]{\includegraphics[width=0.48\linewidth]{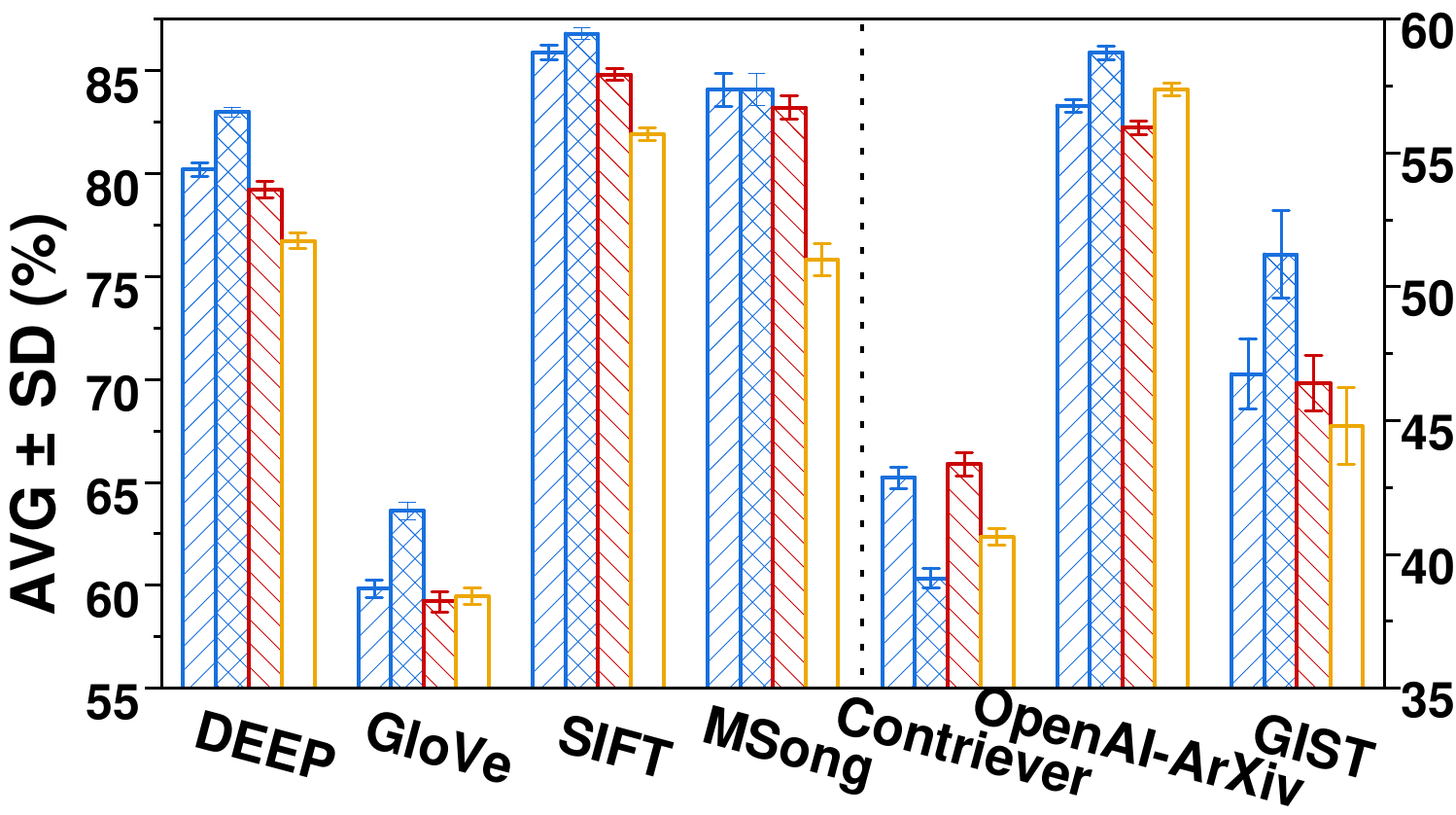}}
\subfloat[88 bits top-10 R@10]{\includegraphics[width=0.48\linewidth]{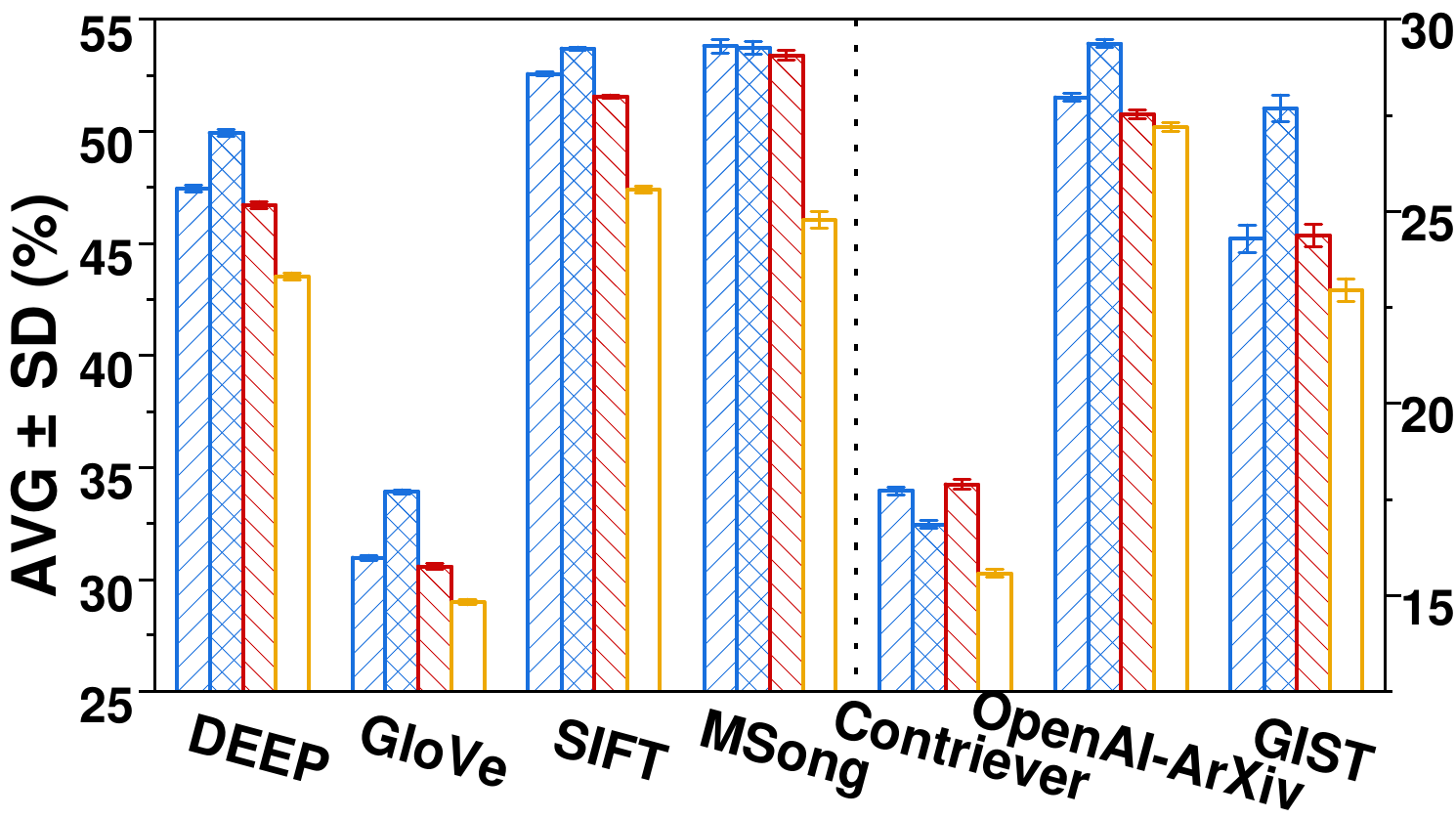}}

\subfloat[152 bits top-1 R@1]{\includegraphics[width=0.98\linewidth]{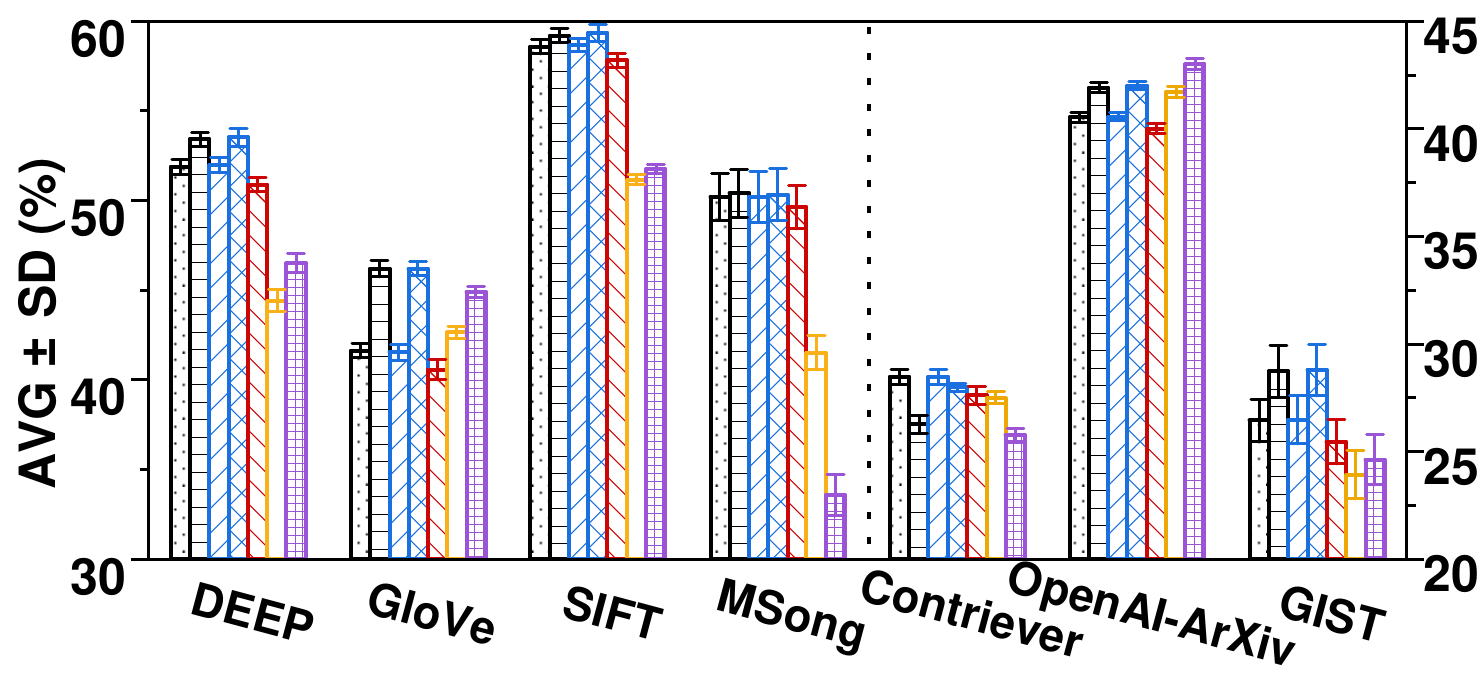}}\\
\subfloat[152 bits top-1 R@10]{\includegraphics[width=0.48\linewidth]{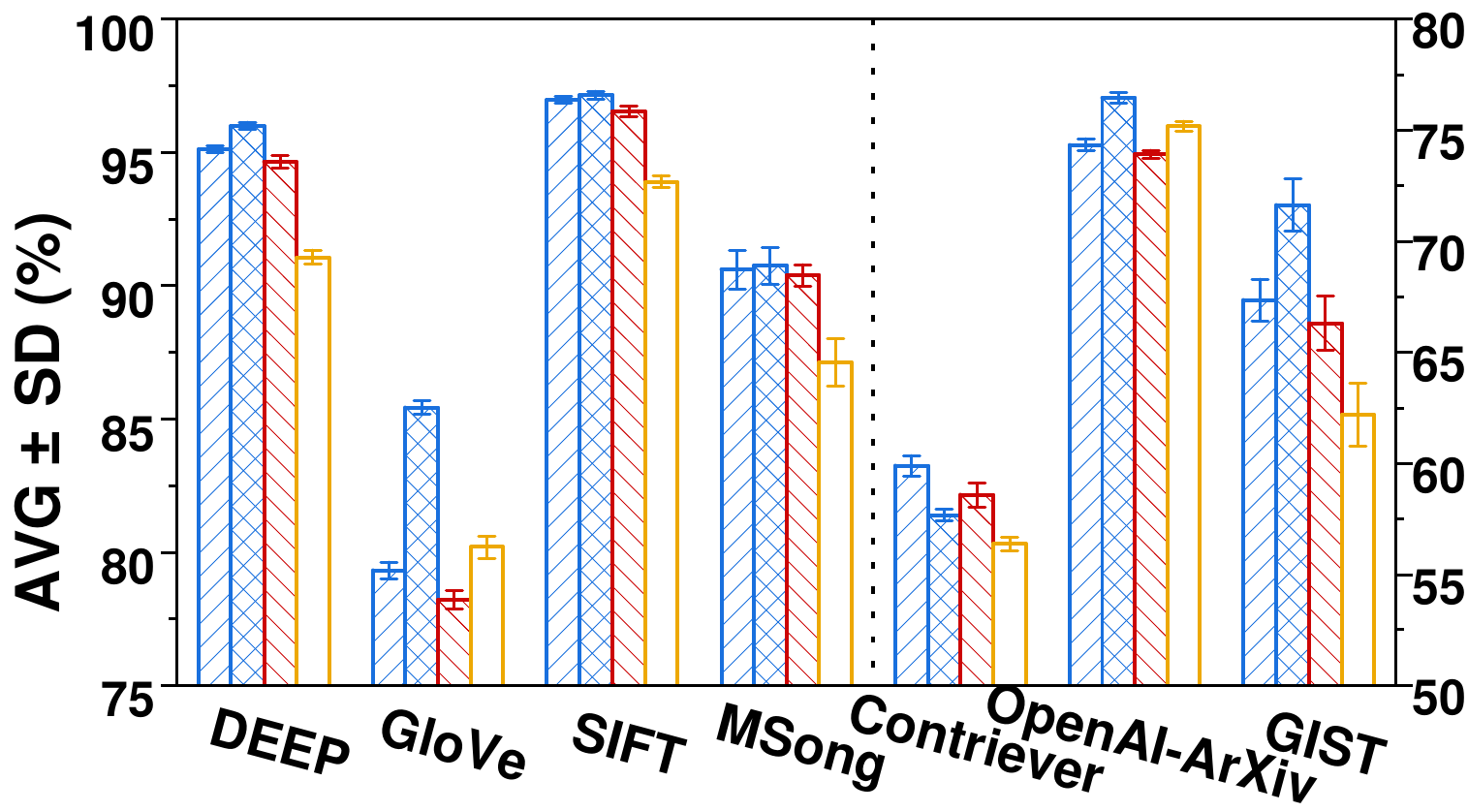}}
\subfloat[152 bits top-10 R@10]{\includegraphics[width=0.48\linewidth]{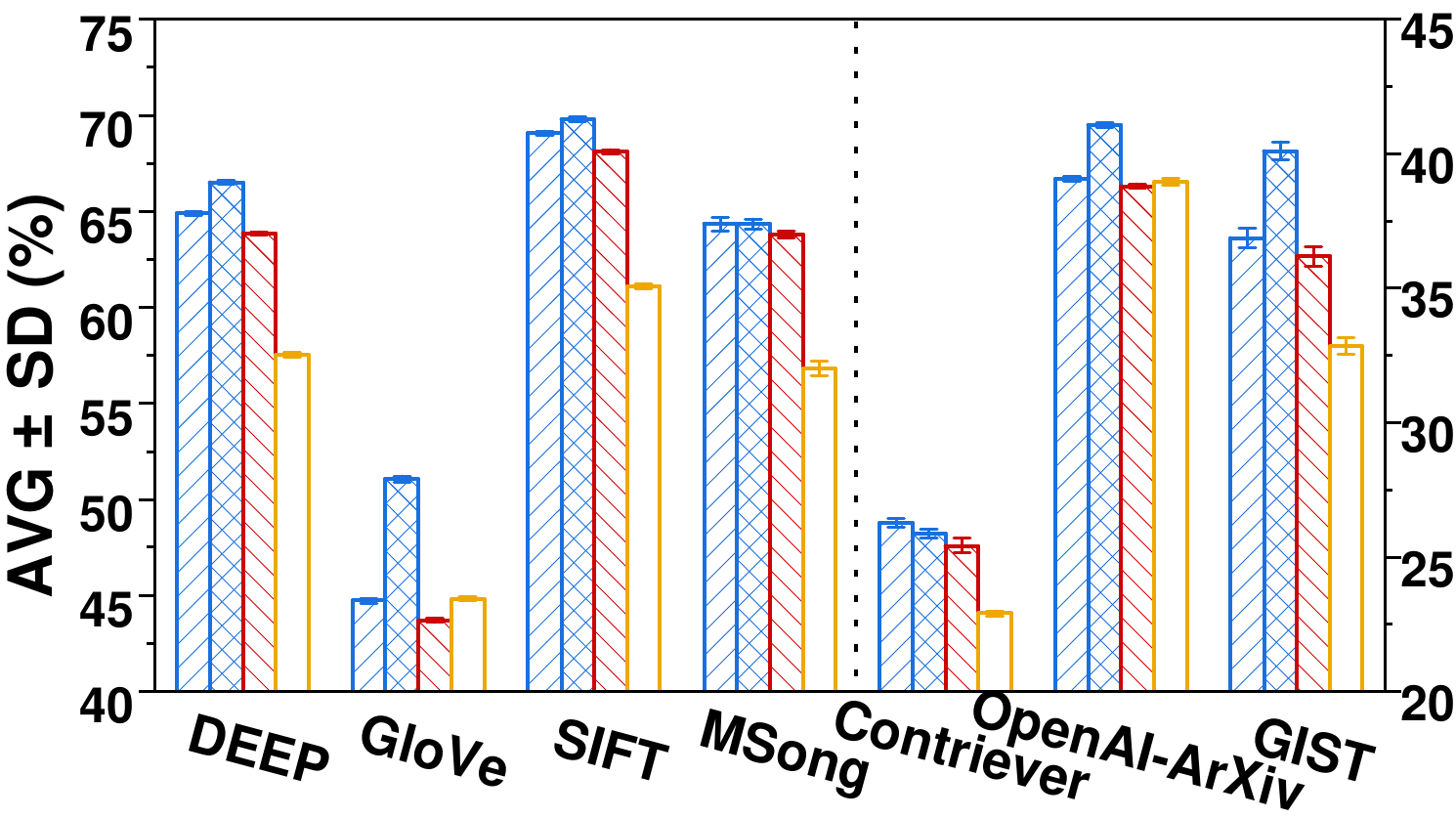}}
\caption{Sensitivity of top-$k'$ R@$k$ (\%) on million-scale datasets using IVF256. Contriever, OpenAI-ArXiv, and GIST use right y-axis.}
\label{fig_sensitivity}
\end{figure}

Fig.~\ref{fig_sensitivity} compares the average recall and standard deviation (SD) of STLQ++, STLQ, and LSQ++ over 20 random-seed end-to-end runs, and shows the effects of RSD($k$) and distance calibration. Increasing $k$ from 2 to 3 improves recall and reduces SD, although the gains are not significant. 
At 152 bits, STLQ++ improves recall over STLQ across all datasets, with the largest gains of about 1 percentage point on GloVe, DEEP, Contriever, and GIST.
As for LSQ++, STLQ++ with RSD(2) improves average recall by 3.07 and 4.54 percentage points without and with calibration, respectively. Although calibration generally benefits LSQ++, STLQ++ remains superior in most settings. Notably, calibration degrades both methods on Contriever. On MSong, LSQ++ calibration switches from residual to full-vector norm coding, amplifying one-byte quantization error and degrading recall.

Calibration generally improves the shown recall except on Contriever at both bit budgets, although the gains on MSong are negligible. For instance, at 88 bits, it increases top-1 R@10 by 2.83, 3.74, and 4.70 percentage points on DEEP, GloVe, and GIST, respectively. As shown in Table~\ref{tab_recon_angle_gain}, Contriever exhibits the largest angular errors between original vectors and reconstructed ones, correlating with its consistent R@1 drop after calibration. Despite this R@1 drop, the less strict top-100 R@100 still improves by around 2 percentage points after calibration. This suggests that the effectiveness of distance calibration depends on directional reconstruction accuracy.

\subsection{Ablation and Analysis}
The ablations of linked encoding has been evaluated in STLQ. Here, we focus on the improvements of STLQ++.

\subsubsection{Alternating Training and Convergence}
\begin{figure}[htbp]
  \centering
  \begin{minipage}[b]{1.0\linewidth}
  \subfloat[SIFT 88 bits]{\includegraphics[width=0.48\linewidth]{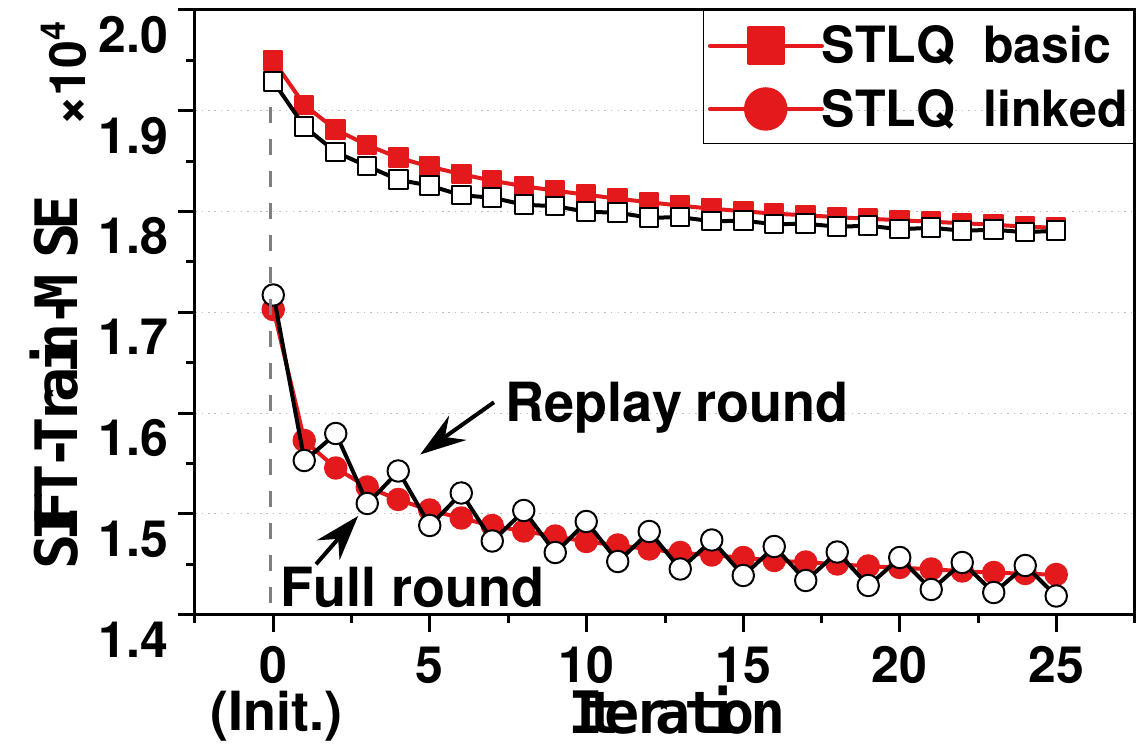}}
  \subfloat[DEEP 152 bits]{\includegraphics[width=0.48\linewidth]{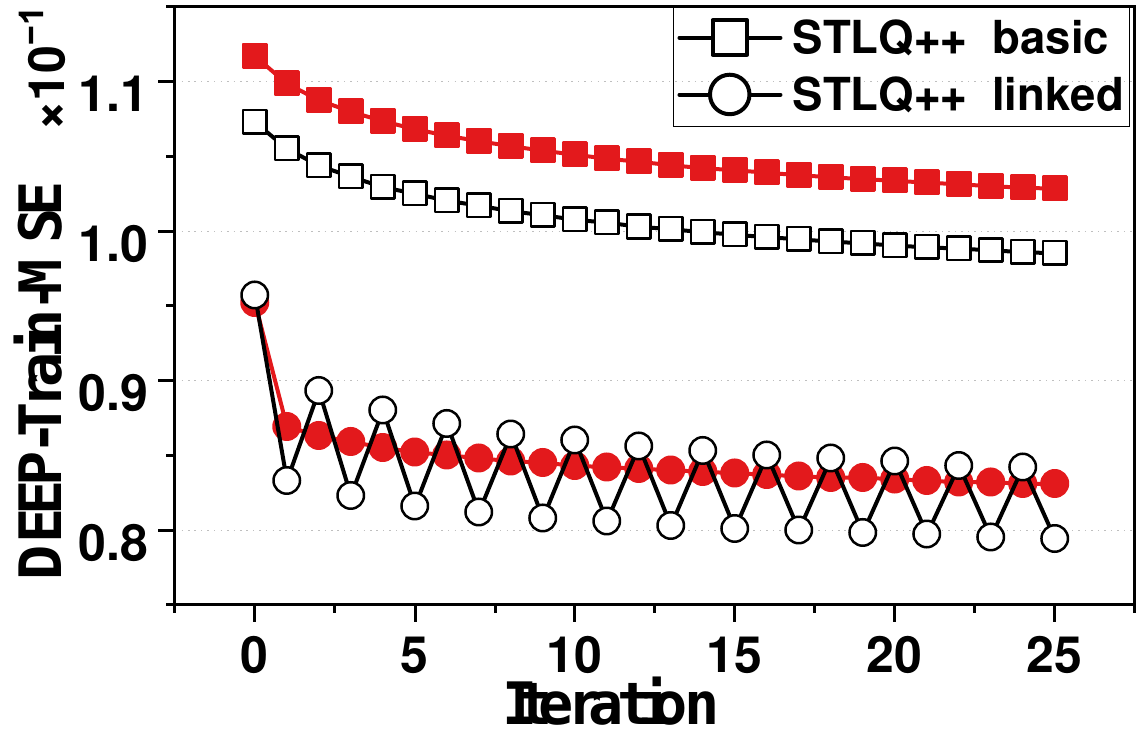}}
  \end{minipage}
  \caption{Train-set MSE on two encoding phases of STLQ and STLQ++.}
  \label{fig_train_convergency}
\end{figure}

Fig.~\ref{fig_train_convergency} shows training convergence on SIFT at 88 bits and DEEP at 152 bits. The alternating pipeline of STLQ++ produces a sawtooth trajectory in linked MSE. Although replay-rounds exhibit higher MSE than preceding full-rounds, the subsequent full-round still consistently decreases the MSE. Table~\ref{tab_train_round_time} summarizes some average running time of the two round types. By fixing the forest topology, replay-rounds achieve a 1.42--2.46x speedup over full-rounds, demonstrating that alternating pipeline provides a favorable efficiency-convergence trade-off.

\begin{table}[htbp]
\centering
\caption{Average time per training round on 20 end-to-end runs.}
\label{tab_train_round_time}
\begin{tabular}{lccc}
\toprule
\textbf{Dataset-}$\beta_t$ & \textbf{Full} (s) & \textbf{Replay} (s) & \textbf{Speedup} \\
\midrule
DEEP-152 bits         & 7.63  & 3.11  & 2.46x \\
GloVe-152 bits        & 7.78  & 3.30  & 2.36x \\
SIFT-88 bits          & 1.03  & 0.59  & 1.74x \\
MSong-152 bits        & 8.24  & 5.47  & 1.51x \\
Contriever-152 bits   & 26.57 & 17.79 & 1.49x \\
GIST-152 bits         & 28.86 & 20.30 & 1.42x \\
OpenAI-ArXiv-152 bits & 64.53 & 42.49 & 1.52x \\
\bottomrule
\end{tabular}
\end{table}

\subsubsection{Efficiency of RSD Encoder}
\begin{figure}[htbp]
\centering
\subfloat[Basic Encoding]{\includegraphics[width=0.49\linewidth]{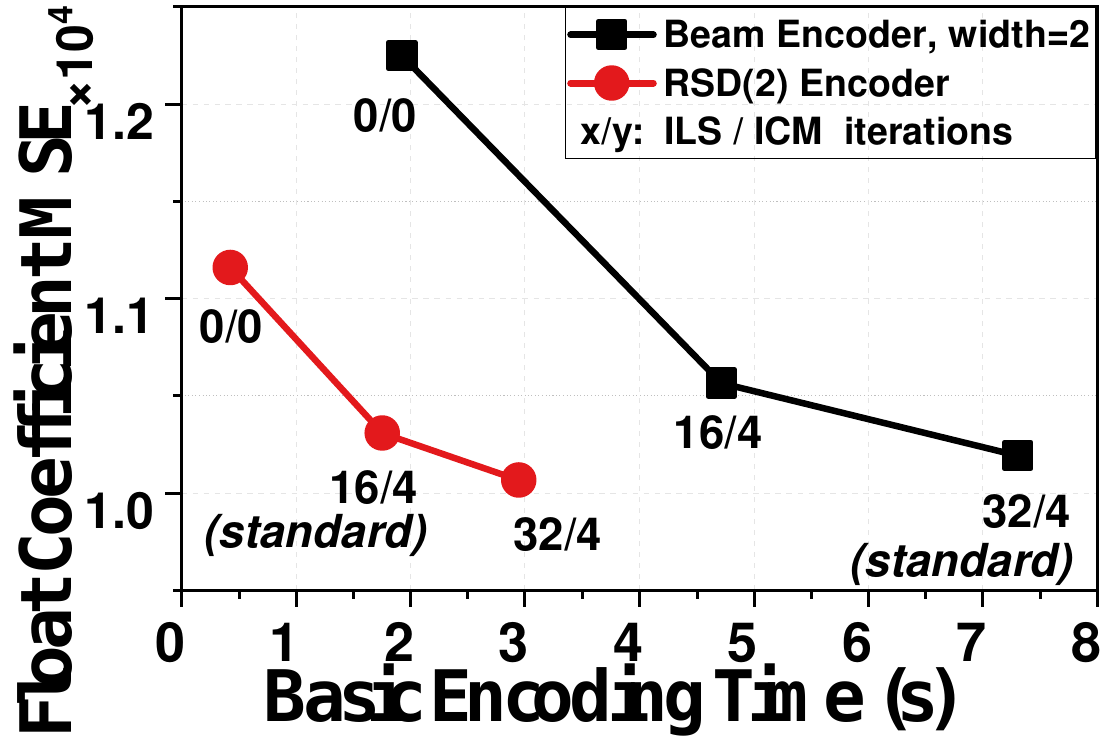}}
\subfloat[Linked Encoding]{\includegraphics[width=0.49\linewidth]{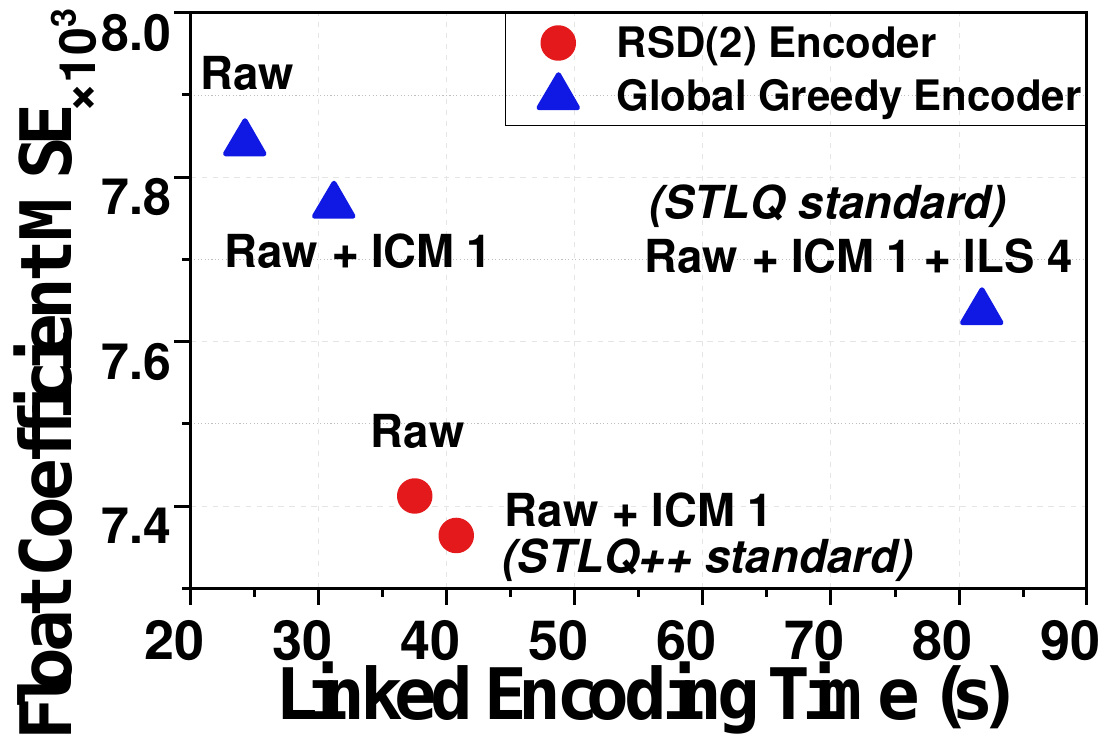}}
\caption{Comparison on SIFT with $M=10$: STLQ++ unified RSD(2) encoder vs. STLQ beam encoder (basic) and global greedy encoder (linked).}
\label{fig_rsd_ablation}
\end{figure}

Fig.~\ref{fig_rsd_ablation} reports ablation studies on SIFT with float coefficients, demonstrating the efficiency of RSD encoder in STLQ++. Encoding time, MSE, and recall are compared against STLQ.

For basic encoding, unrefined RSD(2) achieves a 4.59x speedup and an 8.90\% lower MSE than STLQ's beam encoder. With the same refinement budget (16 ILS, 4 ICM), RSD(2) remains 2.68x faster with 2.42\% lower MSE. After subsequent linked encoding, the beam encoder yields 0.30 percentage points higher R@1, while R@10 remains nearly identical. In summary, RSD(2) substantially reduces encoding overhead while maintaining competitive retrieval accuracy.

For linked encoding, we compare RSD(2) with the global greedy encoder in STLQ. Although raw RSD(2) requires more time than greedy encoder, it reduces the MSE by 5.48\%. More importantly, RSD(2) with a single ICM iteration achieves a 2.01x speedup over the standard STLQ configuration, while further reducing MSE by 3.57\% and slightly improved Recall, suggesting that RSD encoder achieves a better trade-off between quality and overhead with fewer refinement iterations.

\subsubsection{Construction and Search Efficiency}
We benchmark the building blocks of STLQ and STLQ++ at 152 bits to show the efficiency gains. First, alternating training yields speedup (Table~\ref{tab_train_round_time}) while maintaining comparable calibrated R@1 on SIFT (59.21\% for alternating vs. 59.19\% for full-only). For parent selection, structural exact kNN speeds up candidate generation by 11.75x on SIFT and 35.22x on GIST over HNSW, translating into 1.36x and 3.21x linked-encoding speedups, respectively. In particular, the heavy-tail effect of large clusters causes HNSW to degrade more severely on Contriever and OpenAI-ArXiv, explaining the larger time cost of STLQ observed in Fig.~\ref{fig_time_cost}. Finally, a cross-cluster GPU scheduler that aggregates fine-grained tasks further yields about a 5--10\% speedup, validating our optimizations for redundant computation and hardware parallelism.

\begin{figure}[htbp]
\centering
\subfloat[SIFT 152 bits]{\includegraphics[width=0.49\linewidth]{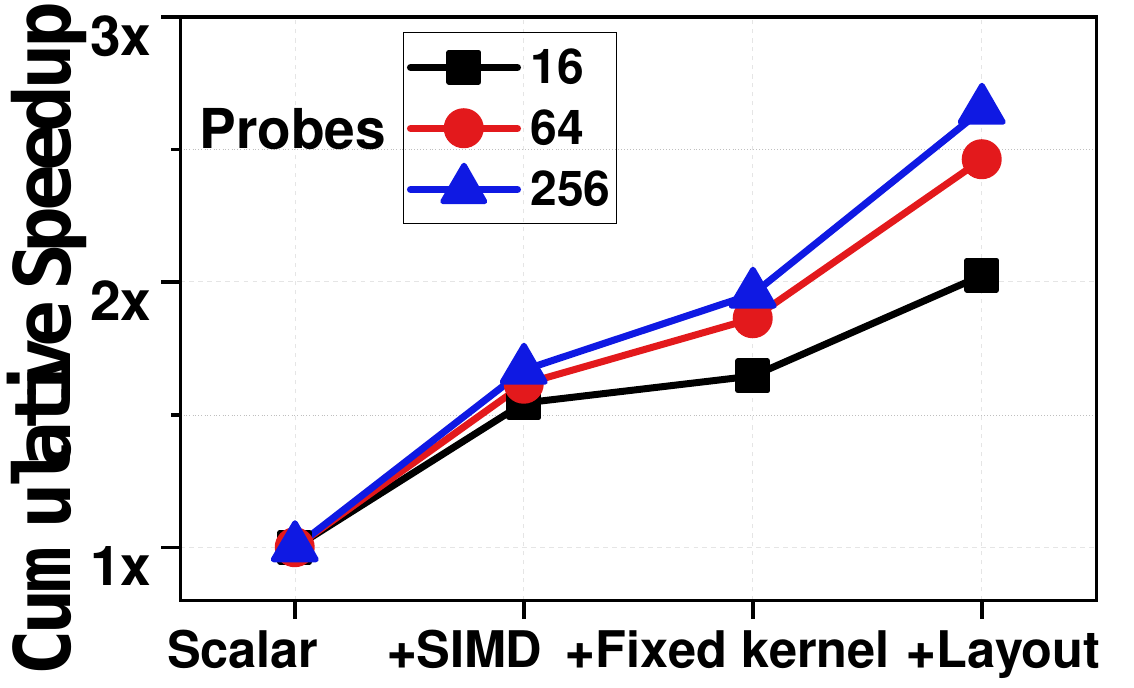}}
\subfloat[GIST 152 bits]{\includegraphics[width=0.49\linewidth]{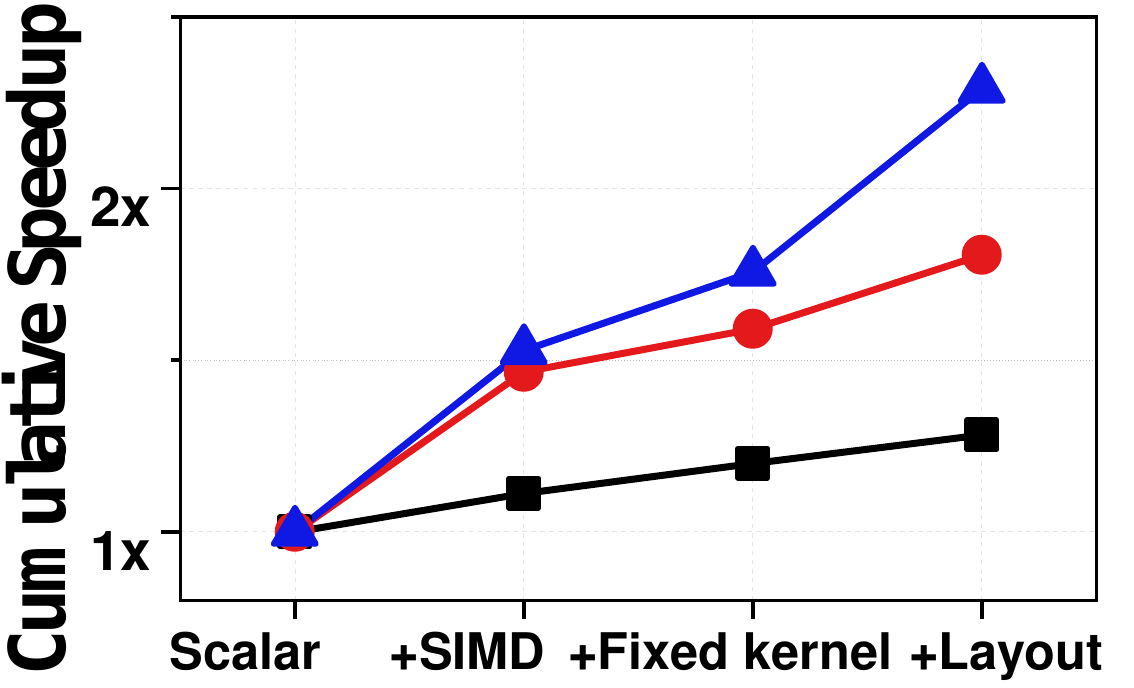}}
\caption{Cumulative QPS speedup by main improvement factors.}
\label{fig_search_speed_ablation}
\end{figure}

For search, Fig~\ref{fig_search_speed_ablation} illustrates the cumulative contributions of SIMD acceleration, fixed-$M$ scanning kernel, and memory layout optimization on SIFT and GIST. These optimizations yield larger benefits at larger probe counts. Compared with scalar scanning in STLQ, they jointly improve QPS by 2.65x on SIFT and 2.3x on GIST at 256 probes. To obtain the QPS reported in Fig.~\ref{fig_recall_qps}, we also apply other normal optimizations, such as pre-rotation codebooks and processing probes in near-to-far order to optimize the result-ranking heap structure.

\subsubsection{Impact of ADC Calibration on Ranking Accuracy}
\begin{figure}[htbp]
\centering
\subfloat[SIFT query perspective]{\includegraphics[width=0.49\linewidth]{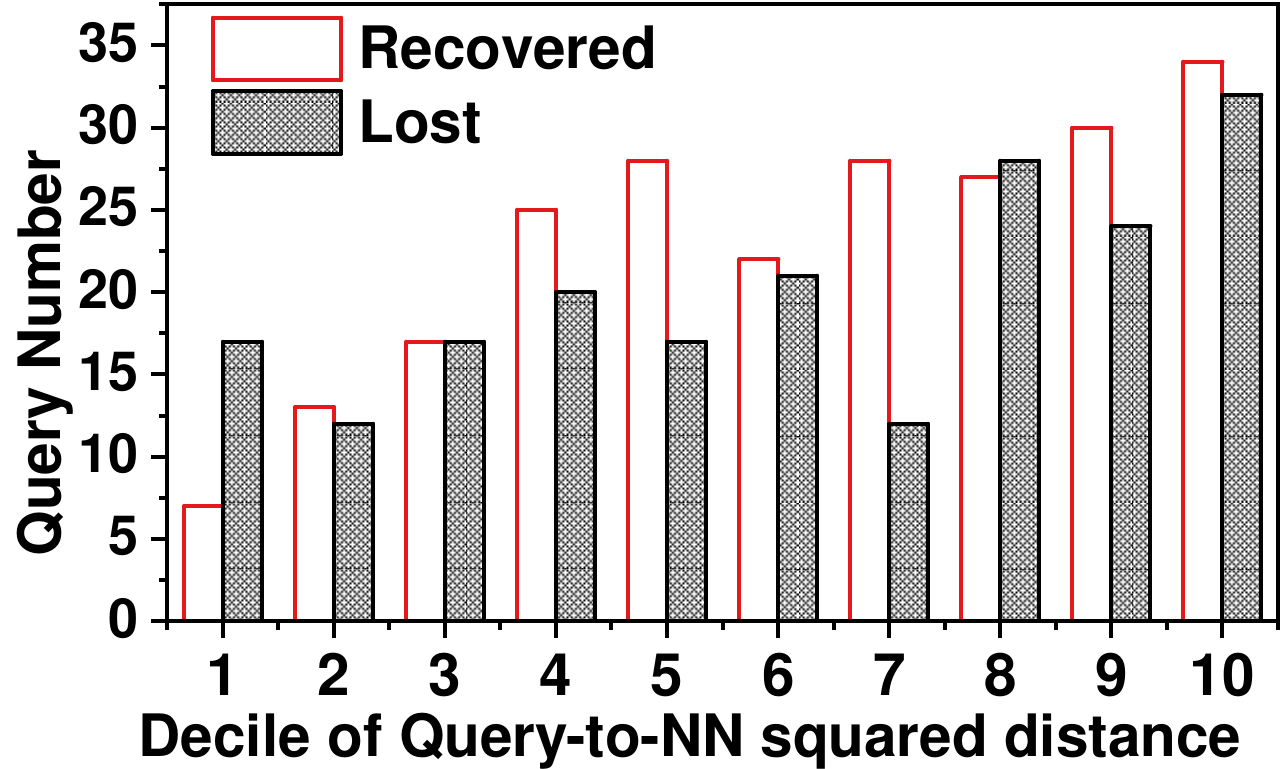}}
\subfloat[SIFT pair perspective]{\includegraphics[width=0.49\linewidth]{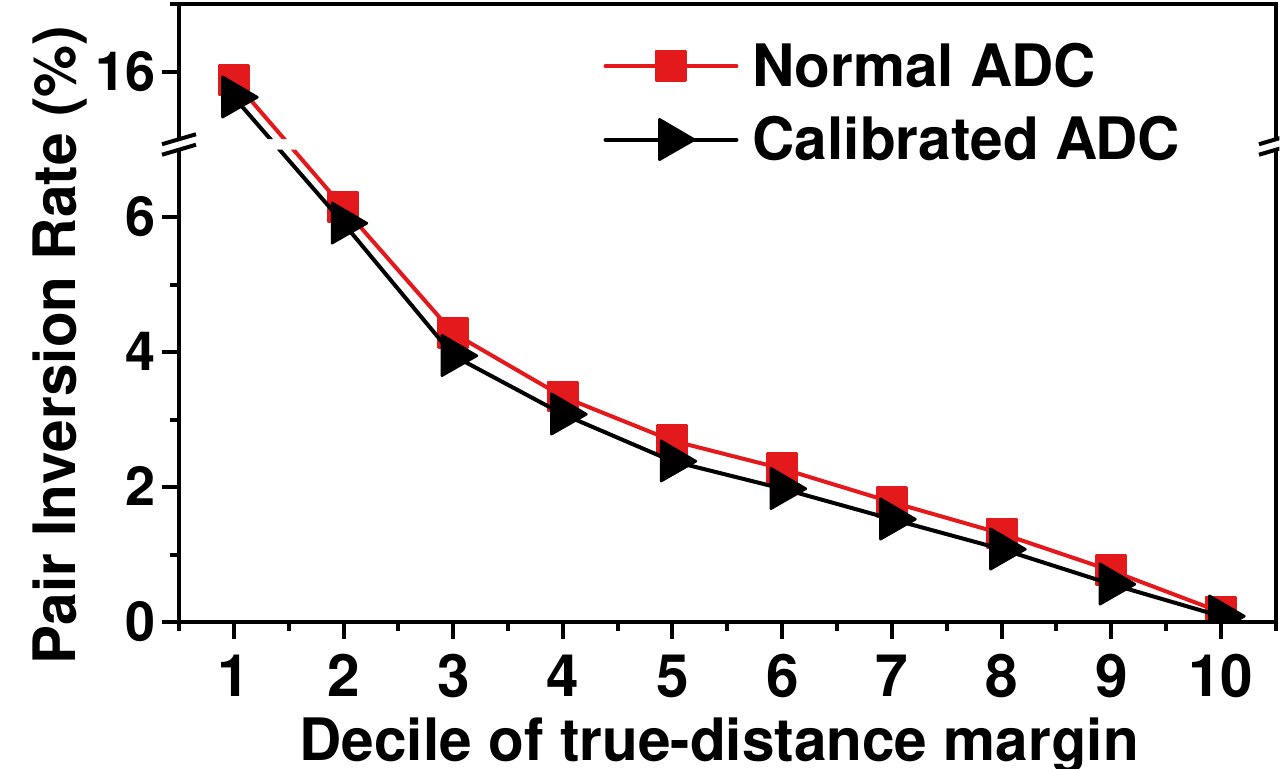}}
\\
\subfloat[Contriever query perspective]{\includegraphics[width=0.49\linewidth]{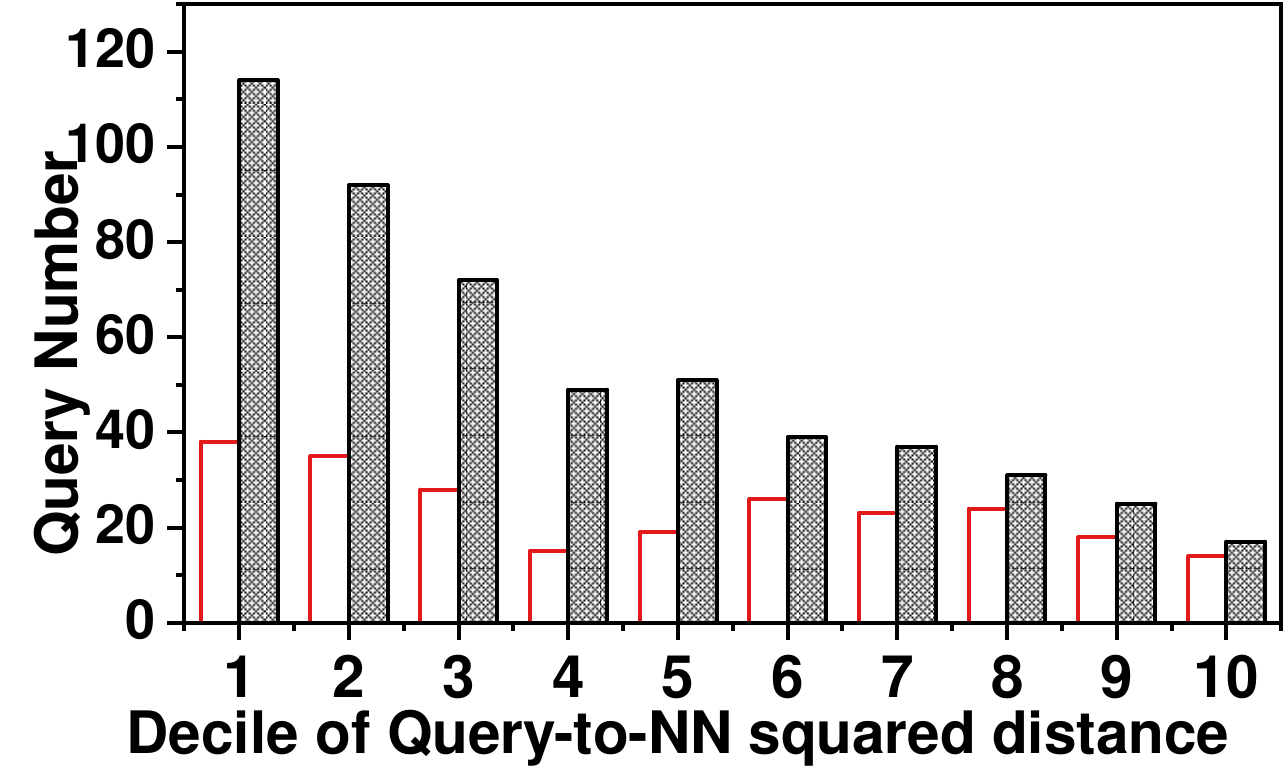}}
\subfloat[Contriever pair perspective]{\includegraphics[width=0.49\linewidth]{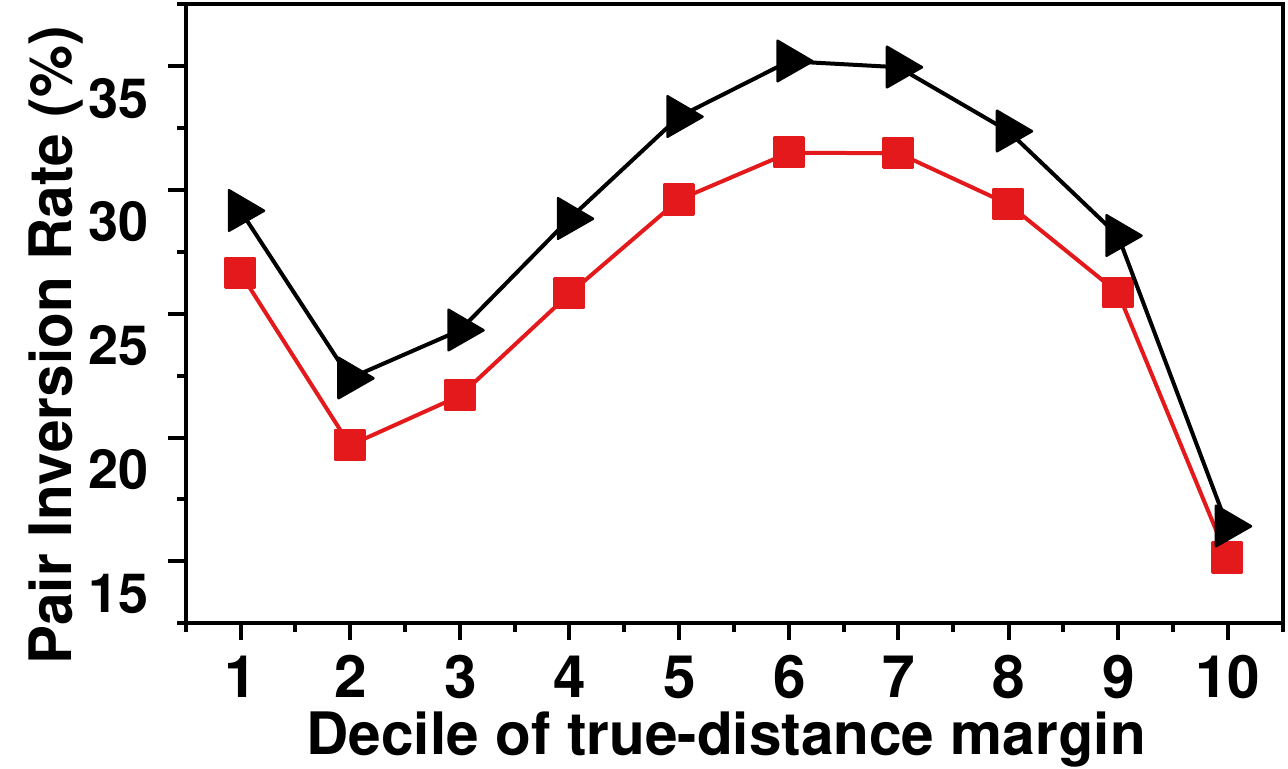}}
\caption{Calibration analysis from two perspectives on SIFT and Contriever.}
\label{fig_calibration_analysis}
\end{figure}

Fig.~\ref{fig_calibration_analysis} investigates the impact of ADC calibration on SIFT and Contriever at 88 bits from two perspectives. The first focuses on whether a query retrieves its nearest neighbor (NN). We group queries into deciles based on the $\ell_2$ distance between each query and its NN. On SIFT, calibration recovers 231 queries while losing 200, improving R@1 from 41.81\% to 42.12\%. In contrast, Contriever gains 240 recovered queries but loses 527.
The second perspective analyzes pairwise ranking inversions between NN and a competitor, with the margin defined as their $\ell_2$-distance difference to the query. When an inversion occurs, the ADC distance fails to rank the correct NN. Binning the margin into deciles, Figs.~\ref{fig_calibration_analysis} (b) and (d) show the inversion rate. Calibration reduces the average inversion rate from 3.86\% to 3.62\% on SIFT, but increases it from 25.68\% to 28.48\% on Contriever. 

Consistent with Table~\ref{tab_recon_angle_gain}, these results indicate that calibration can improve NN ranking, but its effectiveness depends on the directional reconstruction accuracy. Increasing $M$ to 24 for Contriever reduces the angular error to $36.6^\circ$. Although calibration still reduces R@1, top-1 R@10 starts to improve.

\subsubsection{Rate Allocation Analysis}
\begin{figure}[htbp]
\centering
\subfloat[Low rate-recall]{\includegraphics[width=0.49\linewidth]{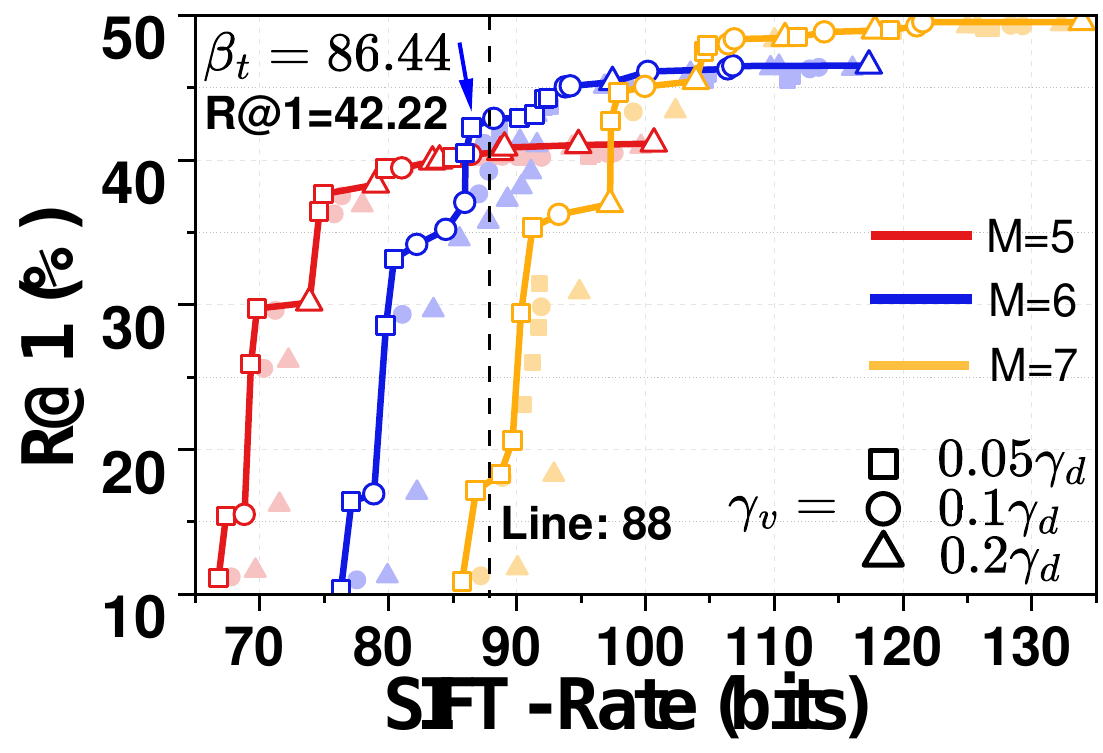}}
\subfloat[High rate-recall]{\includegraphics[width=0.49\linewidth]{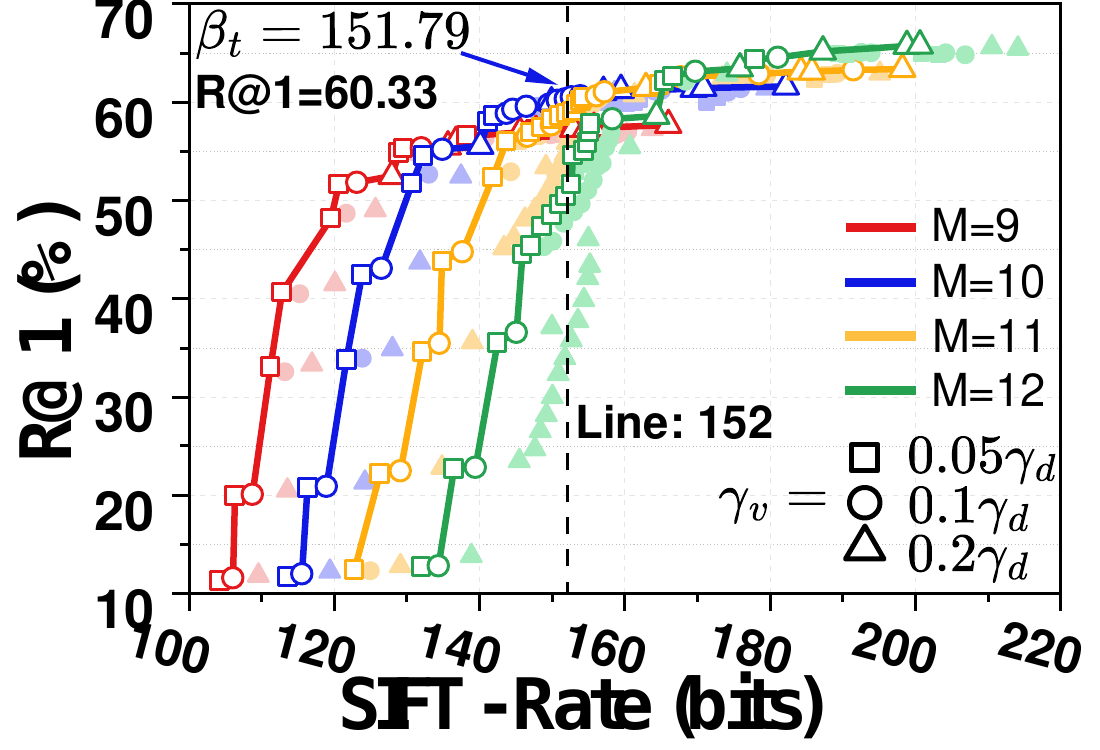}}
\caption{Rate allocation under $\beta_t$ (including forest-overhead, IVF-index, and norm-index bits) on SIFT with different $M$, $\lambda$, and $\gamma_v$. Three values of virtual-node ratio ($\gamma_v$) are used.}
\label{fig_rate_allocation}
\end{figure}

Under a fixed bit budget, we investigate the trade-off between code and coefficient bits on SIFT. As shown in Fig.~\ref{fig_rate_allocation}, while a larger $M$ yields higher maximum recall when the bit budget is abundant, the optimal recall under a specific budget can be achieved with a smaller $M$ by allocating more bits to coefficient bit width $\lambda$. These results highlight the importance of balancing codebook representation capacity and coefficient precision.
Intuitively, consistent with Table~\ref{tab_datasets}, angular datasets favor a larger $M$ to capture diverse directional patterns, whereas $\ell_2$ datasets favor a smaller $M$ for finer coefficient resolution.

\section{Conclusion}
We present STLQ++, a shallow multi-codebook quantization method that improves ANNS accuracy under constrained bit budgets. STLQ++ builds on STLQ's linked encoding and compact directed forest.
To reduce construction cost, we introduce the RSD encoder for efficient code assignment with fewer refinements, coupled with alternating full-replay training and structural exact kNN. 
For retrieval, SIMD-accelerated linked-ADC scanning with an optimized memory layout improves QPS despite forest dependencies. Lightweight ADC calibration further improves compressed-domain ranking on most datasets. Experiments on eight datasets demonstrate generally lower reconstruction errors and favorable recall-QPS trade-offs, with competitive SSD-based reranking on BigANN. Future work will improve calibration robustness and further optimize the trade-off between accuracy and construction cost.

\section*{Acknowledgments}
OpenAI ChatGPT was used to assist in generating the C++ and CUDA implementation of STLQ++. Only the wolf pack icon in Fig.~\ref{fig_where_is_stlqpp} was generated by ChatGPT, whereas all other figures and elements are drawn by authors or collected from public-domain.

\bibliographystyle{IEEEtran}
\bibliography{IEEEabrv,ref}


\end{document}